\pdfoutput=1
\documentclass[twocolumn,twocolappendix]{aastex7}

\begin{document}

\title[Merian photo-$z$]{The Merian Survey: Photometric Redshifts for Star-forming Dwarf Galaxies}

\author[0000-0001-7729-6629]{Yifei Luo}
\affiliation{Lawrence Berkeley National Laboratory, 1 Cyclotron Road, Berkeley, CA 94720, USA}
\email{yifeiluo@lbl.gov}

\author[0000-0002-3677-3617]{Alexie Leauthaud}
\affiliation{Department of Astronomy and Astrophysics, University of California, Santa Cruz, 1156 High Street, Santa Cruz, CA 95064, USA}
\email{alexie@ucsc.edu}

\author[0009-0002-9096-2299]{Yifan Li}
\affiliation{Leiden Observatory, Leiden University, Einsteinweg 55, 2333 CC Leiden, The Netherlands}
\email{yli@strw.leidenuniv.nl}

\author[0000-0002-7922-9726]{Yue Pan}
\affiliation{Department of Astrophysical Sciences, Princeton University, 4 Ivy Lane, Princeton, NJ 08544, USA}
\email{yue.pan@princeton.edu}

\author[0000-0002-1841-2252]{Shany Danieli}
\affiliation{School of Physics and Astronomy, Tel Aviv University, Tel Aviv 69978, Israel}
\email{sdanieli@tauex.tau.ac.il}

\author[0000-0002-2897-6326]{Conghao Zhou}
\affiliation{Department of Physics, University of California, Santa Cruz, CA 95064, USA}
\email{zhou.conghao@ucsc.edu}

\author[0000-0001-9592-4190]{Jiaxuan Li}
\affiliation{Department of Astrophysical Sciences, Princeton University, 4 Ivy Lane, Princeton, NJ 08544, USA}
\affiliation{Kavli Institute for Particle Astrophysics and Cosmology, Stanford University, Stanford, CA 94305, USA}
\email{jiaxuanl@stanford.edu}

\author[0000-0002-9816-9300]{Abby Mintz}
\affiliation{Department of Astrophysical Sciences, Princeton University, 4 Ivy Lane, Princeton, NJ 08544, USA}
\email{abby.mintz@princeton.edu}

\author[0000-0002-5612-3427]{Jenny Greene}
\affiliation{Department of Astrophysical Sciences, Princeton University, 4 Ivy Lane, Princeton, NJ 08544, USA}
\email{jgreene@astro.princeton.edu}

\author[0000-0002-8040-6785]{Annika H. G. Peter}
\affiliation{Department of Physics, The Ohio State University, Columbus, OH 43210, USA}
\email{peter.33@osu.edu}

\author{Diana Blanco}
\affiliation{Department of Astronomy and Astrophysics, University of California, Santa Cruz, 1156 High Street, Santa Cruz, CA 95064, USA}
\email{dcblanco@ucsc.edu}

\author[0000-0001-8467-6478]{Zheng Cai}
\affiliation{Department of Astronomy, Tsinghua University, Beijing 100084, China}
\email{zcai@tsinghua.edu.cn}

\author[0009-0005-0700-5271]{Xinjun Chen}
\affiliation{Department of Astronomy and Astrophysics, University of California, Santa Cruz, 1156 High Street, Santa Cruz, CA 95064, USA}
\email{xcgc6@umsystem.edu}

\author[0000-0003-1385-7591]{Song Huang}
\affiliation{Department of Astronomy, Tsinghua University, Beijing 100084, China}
\email{shuang@tsinghua.edu.cn}

\author[0000-0002-0332-177X]{Erin Kado-Fong}
\affiliation{Kavli Institute for Particle Astrophysics and Cosmology, Stanford University, Stanford, CA 94305, USA}
\email{kadofong@stanford.edu}

\author[0000-0001-9395-4759]{Lee S. Kelvin}
\affiliation{Department of Astrophysical Sciences, Princeton University, 4 Ivy Lane, Princeton, NJ 08544, USA}
\email{lkelvin@princeton.edu}

\author[0000-0002-1172-0754]{Dustin Lang}
\affiliation{Perimeter Institute for Theoretical Physics, 31 Caroline St. North, Waterloo, ON N2L 2Y5, Canada}
\email{dlang@perimeterinstitute.ca}

\author[0000-0001-6251-649X]{Mingyu Li}
\affiliation{Department of Astronomy, Tsinghua University, Beijing 100084, China}
\email{lmy22@mails.tsinghua.edu.cn}

\author[0000-0002-9110-6163]{Ting S. Li}
\affiliation{Department of Astronomy \& Astrophysics, University of Toronto, Toronto, ON M5S 3H4, Canada}
\email{ting.li@astro.utoronto.ca}

\author[0000-0001-6052-4234]{Xiaojing Lin}
\affiliation{Department of Astronomy, Tsinghua University, Beijing 100084, China}
\email{xiaojinglin.astro@gmail.com}

\author[0000-0001-9833-6183]{Joseph Wick}
\affiliation{Oden Institute for Computational Engineering and Sciences, The University of Texas at Austin, Austin, TX 78712, USA}
\email{JosephWick@utexas.edu}

\author[]{Xiaorui Yang}
\affiliation{Department of Astronomy, Tsinghua University, Beijing 100084, China}
\email{yang-xr24@mails.tsinghua.edu.cn}

\author[]{Jessica Nicole Aguilar}
\affiliation{Lawrence Berkeley National Laboratory, 1 Cyclotron Road, Berkeley, CA 94720, USA}
\email{jaguilar@lbl.gov}

\author[0000-0001-6098-7247]{Steven Ahlen}
\affiliation{Department of Physics, Boston University, 590 Commonwealth Avenue, Boston, MA 02215 USA}
\email{ahlen@bu.edu}

\author[0000-0003-0467-5438]{Florian Beutler}
\affiliation{Institute for Astronomy, University of Edinburgh, Royal Observatory, Blackford Hill, Edinburgh EH9 3HJ, UK}
\email{florian.beutler@ed.ac.uk}

\author[0000-0001-9712-0006]{Davide Bianchi}
\affiliation{INAF-Osservatorio Astronomico di Brera, Via Brera 28, 20122 Milano, Italy}
\email{davide.bianchi1@unimi.it}

\author[]{David Brooks}
\affiliation{Department of Physics \& Astronomy, University College London, Gower Street, London, WC1E 6BT, UK}
\email{david.brooks@ucl.ac.uk}

\author[0000-0001-8996-4874]{Edmond Chaussidon}
\affiliation{Lawrence Berkeley National Laboratory, 1 Cyclotron Road, Berkeley, CA 94720, USA}
\email{echaussidon@lbl.gov}

\author[]{Todd Claybaugh}
\affiliation{Lawrence Berkeley National Laboratory, 1 Cyclotron Road, Berkeley, CA 94720, USA}
\email{tmclaybaugh@lbl.gov}

\author[0000-0002-2169-0595]{Andrei Cuceu}
\affiliation{Lawrence Berkeley National Laboratory, 1 Cyclotron Road, Berkeley, CA 94720, USA}
\email{acuceu@lbl.gov}

\author[0000-0002-1769-1640]{Axel de la Macorra}
\affiliation{Instituto de F\'{\i}sica, Universidad Nacional Aut\'{o}noma de M\'{e}xico, Circuito de la Investigaci\'{o}n Cient\'{\i}fica, Ciudad Universitaria, Cd. de M\'{e}xico C.~P.~04510, M\'{e}xico}
\email{macorra@fisica.unam.mx}

\author[0000-0002-5665-7912]{Biprateep Dey}
\affiliation{Department of Astronomy \& Astrophysics, University of Toronto, Toronto, ON M5S 3H4, Canada}
\email{b.dey@utoronto.ca}

\author[]{Peter Doel}
\affiliation{Department of Physics \& Astronomy, University College London, Gower Street, London, WC1E 6BT, UK}
\email{apd@star.ucl.ac.uk}

\author[0000-0003-4992-7854]{Simone Ferraro}
\affiliation{Lawrence Berkeley National Laboratory, 1 Cyclotron Road, Berkeley, CA 94720, USA}
\email{sferraro@lbl.gov}

\author[0000-0002-2890-3725]{Jaime E. Forero-Romero}
\affiliation{Observatorio Astron\'omico, Universidad de los Andes, Cra. 1 No. 18A-10, Edificio H, CP 111711 Bogot\'a, Colombia}
\email{je.forero@uniandes.edu.co}

\author[0000-0001-9632-0815]{Enrique Gaztañaga}
\affiliation{Institute of Cosmology and Gravitation, University of Portsmouth, Dennis Sciama Building, Portsmouth, PO1 3FX, UK}
\affiliation{Institut d'Estudis Espacials de Catalunya (IEEC), c/ Esteve Terradas 1, Edifici RDIT, Campus PMT-UPC, 08860 Castelldefels, Spain}
\email{gaztanaga@gmail.com}

\author[0000-0003-3142-233X]{Satya~{Gontcho A Gontcho}}
\affiliation{University of Virginia, Department of Astronomy, Charlottesville, VA 22904, USA}
\email{satya@virginia.edu}

\author[0000-0001-9822-6793]{Julien Guy}
\affiliation{Lawrence Berkeley National Laboratory, 1 Cyclotron Road, Berkeley, CA 94720, USA}
\email{jguy@lbl.gov}

\author[0000-0003-1197-0902]{ChangHoon Hahn}
\affiliation{Department of Astronomy, University of Texas at Austin, 2515 Speedway, TX 78712, USA}
\email{changhoon.hahn@utexas.edu}

\author[0000-0002-0000-2394]{Stephanie Juneau}
\affiliation{NSF NOIRLab, 950 N. Cherry Ave., Tucson, AZ 85719, USA}
\email{stephanie.juneau@noirlab.edu}

\author[0000-0001-6356-7424]{Anthony Kremin}
\affiliation{Lawrence Berkeley National Laboratory, 1 Cyclotron Road, Berkeley, CA 94720, USA}
\email{akremin@lbl.gov}

\author[0000-0002-1134-9035]{Ofer Lahav}
\affiliation{Department of Physics \& Astronomy, University College London, Gower Street, London, WC1E 6BT, UK}
\email{o.lahav@ucl.ac.uk}

\author[0000-0003-1838-8528]{Martin Landriau}
\affiliation{Lawrence Berkeley National Laboratory, 1 Cyclotron Road, Berkeley, CA 94720, USA}
\email{mlandriau@lbl.gov}

\author[0000-0001-7178-8868]{Laurent Le Guillou}
\affiliation{Sorbonne Universit\'{e}, CNRS/IN2P3, Laboratoire de Physique Nucl\'{e}aire et de Hautes Energies (LPNHE), FR-75005 Paris, France}
\email{llg@lpnhe.in2p3.fr}

\author[0000-0003-4962-8934]{Marc Manera}
\affiliation{Institut de F\'{i}sica d’Altes Energies (IFAE), The Barcelona Institute of Science and Technology, Edifici Cn, Campus UAB, 08193 Bellaterra (Barcelona), Spain}
\affiliation{Departament de F\'{i}sica, Serra H\'{u}nter, Universitat Aut\`{o}noma de Barcelona, 08193 Bellaterra (Barcelona), Spain}
\email{mmanera@ifae.es}

\author[0000-0002-1125-7384]{Aaron Meisner}
\affiliation{NSF NOIRLab, 950 N. Cherry Ave., Tucson, AZ 85719, USA}
\email{aaron.meisner@noirlab.edu}

\author[0000-0002-6610-4836]{Ramon Miquel}
\affiliation{Instituci\'{o} Catalana de Recerca i Estudis Avan\c{c}ats, Passeig de Llu\'{\i}s Companys, 23, 08010 Barcelona, Spain}
\email{rmiquel@ifae.es}

\author[0000-0002-2733-4559]{John Moustakas}
\affiliation{Department of Physics and Astronomy, Siena University, 515 Loudon Road, Loudonville, NY 12211, USA}
\email{jmoustakas@siena.edu}

\author[0009-0003-5805-6816]{Adam Myers}
\affiliation{Department of Physics \& Astronomy, University of Wyoming, 1000 E. University, Dept.~3905, Laramie, WY 82071, USA}
\email{amyers14@uwyo.edu}

\author[0000-0002-4637-2868]{Enrique Paillas}
\affiliation{Instituto de Estudios Astrof\'isicos, Facultad de Ingenier\'ia y Ciencias, Universidad Diego Portales, Av. Ej\'ercito Libertador 441, Santiago, Chile}
\email{enrique.paillas@udp.cl}

\author[0000-0002-0644-5727]{Will Percival}
\affiliation{Department of Physics and Astronomy, University of Waterloo, 200 University Ave W, Waterloo, ON N2L 3G1, Canada}
\affiliation{Perimeter Institute for Theoretical Physics, 31 Caroline St. North, Waterloo, ON N2L 2Y5, Canada}
\affiliation{Waterloo Centre for Astrophysics, University of Waterloo, 200 University Ave W, Waterloo, ON N2L 3G1, Canada}
\email{will.percival@uwaterloo.ca}

\author[0000-0001-7145-8674]{Francisco Prada}
\affiliation{Instituto de Astrof\'{i}sica de Andaluc\'{i}a (CSIC), Glorieta de la Astronom\'{i}a, s/n, E-18008 Granada, Spain}
\email{fprada@iaa.es}

\author[0000-0001-6979-0125]{Ignasi P\'erez-R\`afols}
\affiliation{Departament de F\'isica, EEBE, Universitat Polit\`ecnica de Catalunya, c/Eduard Maristany 10, 08930 Barcelona, Spain}
\email{ignasi.perez.rafols@upc.edu}

\author[0000-0002-3500-6635]{Corentin Ravoux}
\affiliation{Universit\'{e} Clermont-Auvergne, CNRS, LPCA, 63000 Clermont-Ferrand, France}
\email{corentin.ravoux@clermont.in2p3.fr}

\author[]{Graziano Rossi}
\affiliation{Department of Physics and Astronomy, Sejong University, 209 Neungdong-ro, Gwangjin-gu, Seoul 05006, Republic of Korea}
\email{graziano@sejong.ac.kr}

\author[0000-0002-0394-0896]{Rossana Ruggeri}
\affiliation{Queensland University of Technology, School of Chemistry \& Physics, George St, Brisbane 4001, Australia}
\email{rossana.ruggeri@qut.edu.au}

\author[0000-0002-1609-5687]{Lado Samushia}
\affiliation{Department of Physics, Kansas State University, 116 Cardwell Hall, Manhattan, KS 66506, USA}
\affiliation{Abastumani Astrophysical Observatory, Tbilisi, GE-0179, Georgia}
\email{lado@phys.ksu.edu}

\author[0000-0002-9646-8198]{Eusebio Sanchez}
\affiliation{CIEMAT, Avenida Complutense 40, E-28040 Madrid, Spain}
\email{eusebio.sanchez@ciemat.es}

\author[0000-0002-0408-5633]{Christoph Saulder}
\affiliation{Max Planck Institute for Extraterrestrial Physics, Gie\ss enbachstra\ss e 1, 85748 Garching, Germany}
\email{csaulder@mpe.mpg.de}

\author[0000-0002-5042-5088]{David Schlegel}
\affiliation{Lawrence Berkeley National Laboratory, 1 Cyclotron Road, Berkeley, CA 94720, USA}
\email{djschlegel@lbl.gov}

\author[0000-0002-2949-2155]{Małgorzata Siudek}
\affiliation{Instituto de Astrof\'{\i}sica de Canarias, C/ V\'{\i}a L\'{a}ctea, s/n, E-38205 La Laguna, Tenerife, Spain}
\email{msiudek@iac.es}

\author[0000-0003-1704-0781]{Gregory Tarl\'{e}}
\affiliation{University of Michigan, 500 S. State Street, Ann Arbor, MI 48109, USA}
\email{gtarle@umich.edu}

\author[]{Benjamin Alan Weaver}
\affiliation{NSF NOIRLab, 950 N. Cherry Ave., Tucson, AZ 85719, USA}
\email{benjamin.weaver@noirlab.edu}

\author[0000-0001-5381-4372]{Rongpu Zhou}
\affiliation{Lawrence Berkeley National Laboratory, 1 Cyclotron Road, Berkeley, CA 94720, USA}
\email{rongpuzhou@lbl.gov}

\author[0000-0002-6684-3997]{Hu Zou}
\affiliation{National Astronomical Observatories, Chinese Academy of Sciences, A20 Datun Road, Chaoyang District, Beijing, 100101, P.~R.~China}
\email{zouhu@nao.cas.cn}

\correspondingauthor{Yifei Luo (\href{mailto:yifeiluo@lbl.gov}{yifeiluo@lbl.gov})}

\begin{abstract}

We present the photometric redshift catalog for the first data release of the Merian Survey. The Merian Survey is designed to identify $z\sim 0.08$ star-forming dwarf galaxies using two medium-band filters, N708 and N540, which probe $\rm H\alpha$ and $\rm [OIII]$ at $0.06<z<0.1$. We combine the two Merian bands with five broad bands ($grizy$) from Subaru Hyper Suprime-Cam. We derive photometric redshifts using the template-fitting code \textsc{EAZY} with templates optimized for Merian. Our photo-$z$'s are validated using the  COSMOS2020 30-band photo-$z$'s and a spectroscopic subsample of 22,875 galaxies. In our target mass range of $8<\log(M_*/M_\odot)<9$ we achieve a photo-$z$ precision of $\sigma_{\Delta z/(1+z)}=0.011$, a completeness of $C=78.8\%$, and a purity of $P=80.6\%$ using the full calibration sample. The performance is stable for all galaxies brighter than $i\sim22$ mag with an average photo-$z$ precision of $\sigma_{\Delta z/(1+z)}\sim0.01$-0.02. The photo-$z$ performance depends on galaxy magnitude and $\rm H\alpha$ strength, as expected for a selection driven by medium-band detections of nebular emission lines. We provide integrated probability selections, public spectroscopic redshifts, and quality flags and cuts that identify high-redshift QSOs, shredded objects near bright galaxies, and objects with uncertain photo-$z$'s. We combine these cuts into a fiducial sample of $\sim$54,000 galaxies selected at $0.06<z<0.1$ over 208.8 deg$^2$, $\sim$41,000 of which have $\log(M_*/M_\odot)<9$. Finally, we measure the $r$-band luminosity function and show that the Merian DR1 photo-$z$ catalog occupies a complementary regime between deep pencil-beam photometric surveys and wide-area spectroscopic surveys.
\end{abstract}


\section{Introduction}
\setcounter{footnote}{0}

Dwarf galaxies occupy a unique and fundamental place in our understanding of galaxy formation and cosmology. As the most numerous galaxies in the Universe, they trace the faint end of the galaxy luminosity and stellar-mass functions, providing critical tests of hierarchical structure formation within the $\Lambda$CDM paradigm \citep[e.g.,][]{Bullock:2017}. Their shallow gravitational potentials make them especially sensitive to baryonic processes such as stellar feedback and environmental quenching, which can strongly reshape their structure, kinematics, and star-formation histories \citep[e.g.,][]{Governato:2010,Pontzen:2012,Chan:2015,El-Badry:2016,Hopkins:2020}. Dwarf galaxies also serve as key laboratories for studying the interplay between dark matter and baryonic physics, with important implications for the origin of dark-matter cores, the efficiency of star formation in low-mass halos, and the physical mechanisms that drive galaxy diversity on small scales \citep[e.g.,][]{Pontzen:2012,Read:2016,Sales:2022}.

Over the past two decades, wide-field imaging and spectroscopic surveys have revolutionized our understanding of dwarf galaxies across diverse environments. Large statistical studies of the low-mass population first became possible with the Sloan Digital Sky Survey (SDSS) and the Galaxy And Mass Assembly survey (GAMA), which constrained the stellar masses, colors, and environments of nearby dwarfs \citep[e.g.,][]{Geha:2012, Driver:2011}. Targeted satellite censuses around Milky Way-like hosts followed from dedicated programs such as the Exploration of Local VolumE Satellites (ELVES; \citealt{Carlsten:2022}) and the Satellites Around Galactic Analogs (SAGA; \citealt{Mao:2021, Mao:2024}) surveys, reaching out to tens of megaparsecs. Deep, wide-field imaging from the Hyper Suprime-Cam Subaru Strategic Program \citep[HSC-SSP,][]{Aihara:2018} and the Dark Energy Survey \citep[DES,][]{DES:2016} has since detected large numbers of faint and low-surface-brightness dwarfs over wide areas \citep{Greco2018,Tanoglidis2021}. Most recently, spectroscopic surveys such as the Dark Energy Spectroscopic Instrument \citep[DESI,][]{desi:2016a, desi:2016b, DESI:2022} have begun to obtain redshifts for statistically significant samples of low-mass galaxies over thousands of square degrees, including dedicated programs targeting and characterizing dwarf galaxies (\citealt{Darragh-Ford:2022, Scholte:2024}; Manwadkar et al., in prep). 

Despite these remarkable advances, obtaining accurate distances and redshifts for dwarf galaxies, which is essential for converting observables into physical quantities such as luminosities, stellar masses, and star-formation rates, remains challenging beyond the immediate Local Volume. Spectroscopic coverage is incomplete at the low-luminosity end, while broad-band photometric redshifts are often too uncertain to identify dwarf galaxies within narrow redshift ranges. Photometric redshifts (photo-$z$'s) remain an efficient way to estimate redshifts for large imaging samples by fitting galaxy spectral energy distributions to multi-band photometry \citep[e.g.,][]{Brammer:2008,Salvato:2019}. In particular, medium- and narrow-band photometry can provide strong redshift constraints by sampling spectral breaks and emission-line features more finely, as demonstrated by surveys such as COSMOS 30-band, NMBS, PAUS, and J-PAS \citep{Ilbert:2009,Weaver:2022,Whitaker:2011,Marti:2014,Benitez:2014}.

The Merian Survey \citep{Luo:2024, Danieli:2024} is designed to overcome these limitations by combining wide-field coverage with accurate photometric redshifts for low-mass galaxies at low redshifts. The survey is carried out with the Dark Energy Camera (DECam) on the Blanco 4-m telescope at Cerro Tololo Inter-American Observatory (CTIO), covering $\sim$750 deg$^2$ within the HSC-SSP footprint, and employs two custom-built medium-band filters, N708 and N540 \citep{Luo:2024}, optimized to capture $\rm H\alpha$ and $\rm [OIII]$ emission from galaxies at $0.06<z<0.1$. This design enables the robust identification of star-forming dwarf galaxies and accurate redshift estimates across a cosmologically representative volume. Over this redshift range, Merian aims to detect galaxies with stellar masses in the range $\rm 8<\log(M_*/M_\odot)<9$ with completeness above 80\% \citep{Luo:2024}. With a large, statistically significant sample of dwarfs, Merian enables high signal-to-noise weak lensing measurements that constrain the dark matter halos of low-mass galaxies out to their virial radii. This unprecedented dataset also provides critical insights into dwarf morphologies \citep[e.g.,][]{Mintz:2024,Mintz:2026}, satellite statistics \citep[e.g.,][]{Pan:2026, MandacaruGuerra:2026}, and the role of massive black holes in shaping the evolution of dwarf galaxies (Kimbro et al., in prep).

One of the key goals of the Merian Survey is to select a large sample of dwarf galaxies with robust redshift estimates. Characterizing the performance of the Merian photo-$z$ estimates, including their precision, outlier fraction, and failure modes, is essential for understanding the resulting selection function. In addition to redshift estimates, the photo-$z$ fitting procedure also provides physical properties such as luminosities, stellar masses, and star-formation rates. These properties are essential for studying the luminosity function, stellar mass function, and star-forming main sequence of low-mass galaxies.

This paper presents the photo-$z$ catalog of the first Merian data release (DR1). The catalog will be released together with the other Merian data products through the Merian Survey website.\footnote{\url{https://meriansurvey.github.io}}

The paper is organized as follows. In Section~\ref{imagingdata}, we describe the photometric data used to derive the Merian photo-$z$'s. In Section~\ref{calibration}, we describe the calibration sample with high-precision reference redshifts, including COSMOS 30-band photo-$z$'s and spectroscopic redshifts from public surveys and obtained by the Merian team. In Section~\ref{sec:photoz}, we describe the methodology and templates used to derive the Merian photo-$z$'s. In Section~\ref{sec:performance}, we characterize the Merian photo-$z$ performance, including its dependence on magnitude, stellar mass, redshift, and emission-line strength. In Section~\ref{sec:pz}, we discuss the use of the full redshift PDF and describe additional catalog products, including integrated redshift probabilities and public spectroscopic redshift matches. In Section~\ref{sec:failures}, we describe the quality flags and cuts for the Merian dwarf-galaxy selection, which identify high-redshift QSOs, shredded objects near bright galaxies, and objects with uncertain photo-$z$'s. In Section~\ref{sec:LF}, we present an initial measurement of the $r$-band luminosity function using the Merian DR1 photo-$z$ catalog. Finally, we summarize our results and conclusions in Section~\ref{conclusions}.

We adopt a flat $\Lambda$CDM cosmology with $H_0$ = 70 km $\rm s^{-1}\ Mpc^{-1}$, $\Omega_m$ = 0.3 and $\Omega_\Lambda$ = 0.7. All magnitudes are in the AB system \citep{Oke1983}.

\begin{figure*}
\begin{center}
\includegraphics[width=2.1\columnwidth]{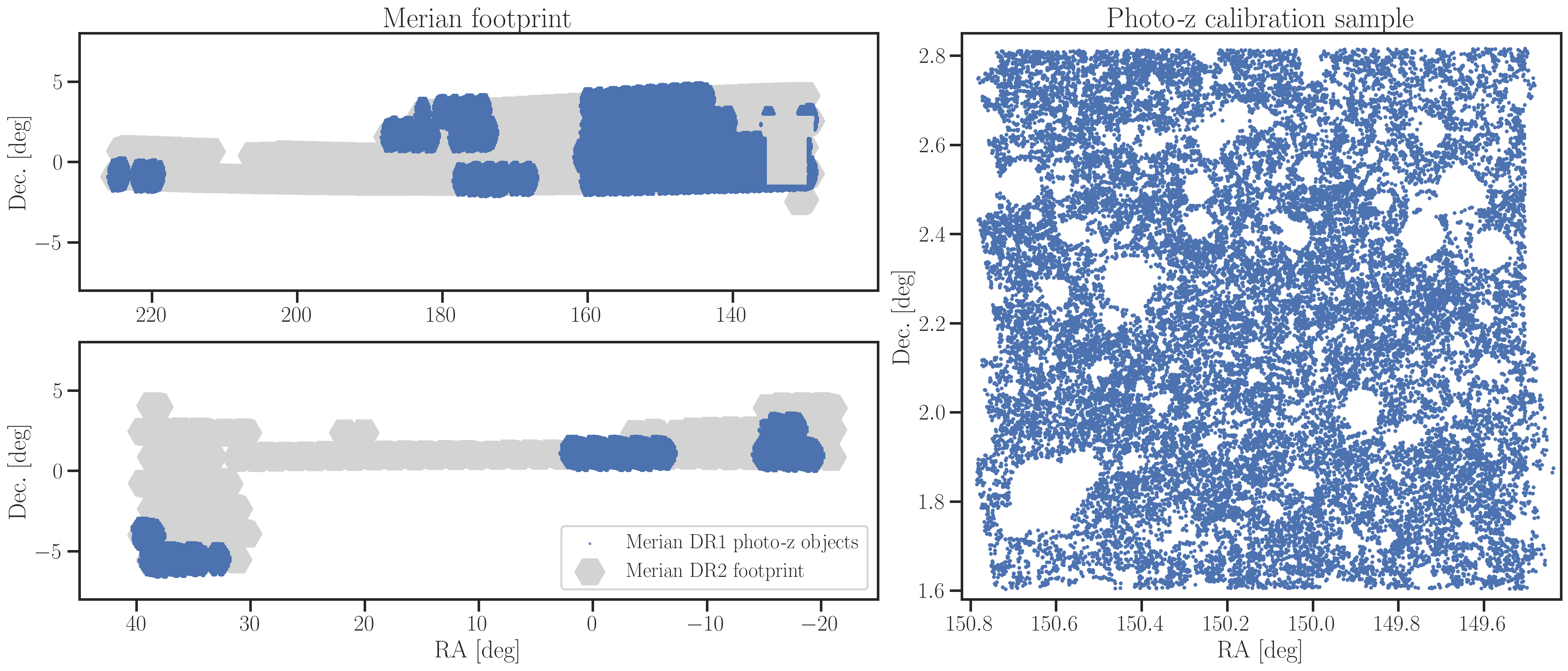}
\caption{Left: Merian Spring (top) and Fall (bottom) footprints. Blue regions show objects included in the Merian DR1 photo-$z$ catalog. The final Merian footprint, which will be presented in the next data release (Merian DR2), is shown as gray shaded regions. Right: calibration sample in the COSMOS field used for characterizing the Merian photo-$z$ performance in this work.}
\label{footprint}
\end{center}
\end{figure*}

\section{Photometric Data}\label{imagingdata}
We derive the Merian photo-$z$'s by combining photometry in the two Merian medium-bands, N708 and N540, with the five HSC broad-bands $grizy$. The photometry is taken from the Merian DR1 photometric catalog \citep{Danieli:2024}. The left panels of Figure~\ref{footprint} show the footprint of the Merian DR1 photo-$z$ catalog in blue, compared to the final Merian footprint in gray, which will be presented in the next Merian data release (DR2). Here we briefly summarize the photometric data used in the photo-$z$ analysis and additional details can be found in \citet{Danieli:2024}.

\begin{figure}
\includegraphics[width=\columnwidth]{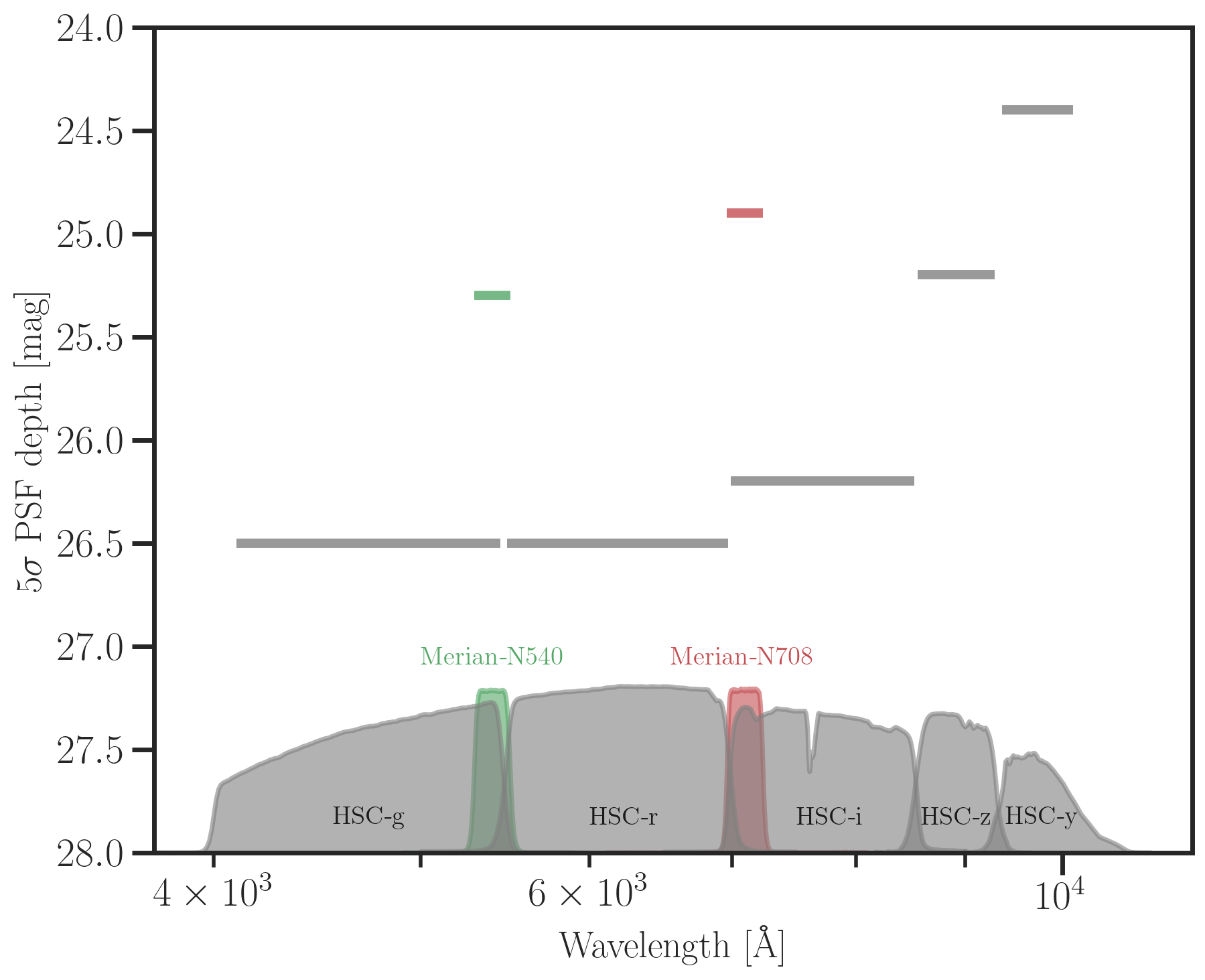}
\caption{5$\sigma$ depth of the photometric data used to derive Merian DR1 photo-$z$'s. Gray horizontal bars indicate the HSC broad-bands $grizy$, while the colored bars show the Merian medium-bands N540 (green) and N708 (red). Depths correspond to the median values over the full Merian DR1 footprint and the HSC-Wide layer. Shaded areas in the lower part of this figure show the relative transmission curves of the Merian and HSC filters.} 
\label{filter_depth}
\end{figure}

\subsection{Photometry}

The Merian DR1 photometric catalog contains data from the first-year Merian observations, taken between March 2021 and March 2022 \citep{Danieli:2024}. The N708 and N540 data were reduced with a customized version of the LSST Science Pipelines \citep{Bosch:2019}. Source detection and deblending were performed on the N708 coadds when available, and otherwise on the N540 coadds. We then combined the Merian medium-band imaging with the HSC broad-band coadds from HSC-SSP PDR3 \citep{Aihara:2022}, which were reduced using the HSC pipelines \citep{Bosch:2018}. Using the centroids determined from the Merian N708 images, forced photometry was performed in the two Merian medium bands and the five HSC broad bands.

Accurate galaxy colors are essential for deriving reliable photo-$z$'s. We therefore use the ``Gaussian-Aperture-and-PSF'' (GAaP) photometry \citep{Kuijken:2008} from the Merian DR1 photometric catalog. GAaP photometry is optimized for multi-band galaxy surveys with images taken under different PSF conditions by performing aperture photometry on PSF-Gaussianized images. It has been extensively tested and used for photo-$z$ measurements in the Kilo-Degree Survey \citep[KiDS;][]{Hildebrandt:2017,Hildebrandt:2020}. For Merian, the medium-band and broad-band data are taken with two different instruments (DECam and HSC, respectively) and therefore have different PSFs and seeing conditions. GAaP photometry therefore provides us the most accurate color measurements for deriving photo-$z$'s. We use the GAaP fluxes measured with a 1.0 arcsec aperture, \texttt{gaap1p0Flux}. The median seeing of the Merian medium-band images is $\sim$1.0 arcsec, and the HSC broad-band images have better seeing, so this aperture gives accurate colors with less noise from the sky than larger apertures. 

In this paper, we use the cModel photometry (\texttt{cModelFlux}), which fits each object with the best-fit linear combination of an exponential and a de Vaucouleurs profile \citep{Bosch:2018}, as an integrated flux measurement. The typical depths of the Merian and HSC imaging are shown in Figure~\ref{filter_depth}. The HSC-SSP PDR3 broad-band imaging reaches $5\sigma$ PSF depths of 26.5 mag in $g$ and $r$, 26.2 mag in $i$, 25.2 mag in $z$, and 24.4 mag in $y$ \citep{Aihara:2022}, while the Merian medium-band imaging in the DR1 photometric catalog \citep{Danieli:2024} reaches 25.3 mag in N540 and 24.9 mag in N708. The depths of the Merian medium bands are designed to be deep enough to capture the critical spectral information around $\rm [OIII]$ and $\rm H\alpha$ at $0.06<z<0.1$ for galaxies with stellar masses in the range $\rm 8<\log(M_*/M_\odot)<9$ with completeness above 80\% \citep{Luo:2024}.

\subsection{Photometric Quality Flags}

To ensure reliable photometry for the photo-$z$ analysis, we apply a set of quality flags provided in the Merian DR1 photometric catalog. We require objects to satisfy the following criteria:
\begin{enumerate}
\item are unique sources (\texttt{detect\_isPrimary\_Merian = 1}); \\
\vspace{-0.5cm}
\item have S/N$>$5 in both \texttt{N708\_gaap1p5Flux} and \texttt{N540\_gaap1p5Flux};\\ 
\vspace{-0.5cm}
\item are not affected by bright stars according to the HSC-SSP S20A/21A bright star mask (\texttt{IsMask\_Merian = 0}); \\
\vspace{-0.5cm}
\item are within the Merian full color area;  \\
\vspace{-0.5cm}
\item are classified as extended sources (star-galaxy separation) based on the HSC $i$-band extendedness value (\texttt{i\_extendedness\_value\_HSCS20A = 1}); \\
\vspace{-0.5cm}
\item do not have problematic photometry in Merian medium-bands (N708 and N540) according to LSST Science Pipelines (\texttt{cModel\_flag\_Merian=0}, \texttt{pixelFlags\_edge\_Merian=0}, \texttt{interpolatedCenter\_Merian=0}, \texttt{centroid\_flag\_Merian=0}).
\end{enumerate}

The S/N criterion follows the Merian DR1 science catalog \citep{Danieli:2024}, which uses the 1.5 arcsec GAaP fluxes as a conservative choice. In addition to the quality cuts above, we exclude objects fainter than $i=23$ mag in the $i$-band cModel magnitude when deriving photo-$z$'s, since our primary science targets are brighter than this limit. We discuss this criterion further in Section~\ref{truth_table}.

\section{Calibration Sample}\label{calibration}

The Merian DR1 photo-$z$ catalog includes photometric objects over $\sim$280 deg$^2$, shown as the blue shaded regions in the left panels of Figure~\ref{footprint}. To characterize the Merian photo-$z$ performance, we use a smaller region in the COSMOS field (centered at R.A.\ $=150.12^\circ$, decl.\ $=+2.21^\circ$; $\sim$1.6 deg$^2$; \citealt{Scoville:2007}), where the density of reference redshifts is highest (Figure~\ref{footprint}).

\begin{figure}
\includegraphics[width=\columnwidth]{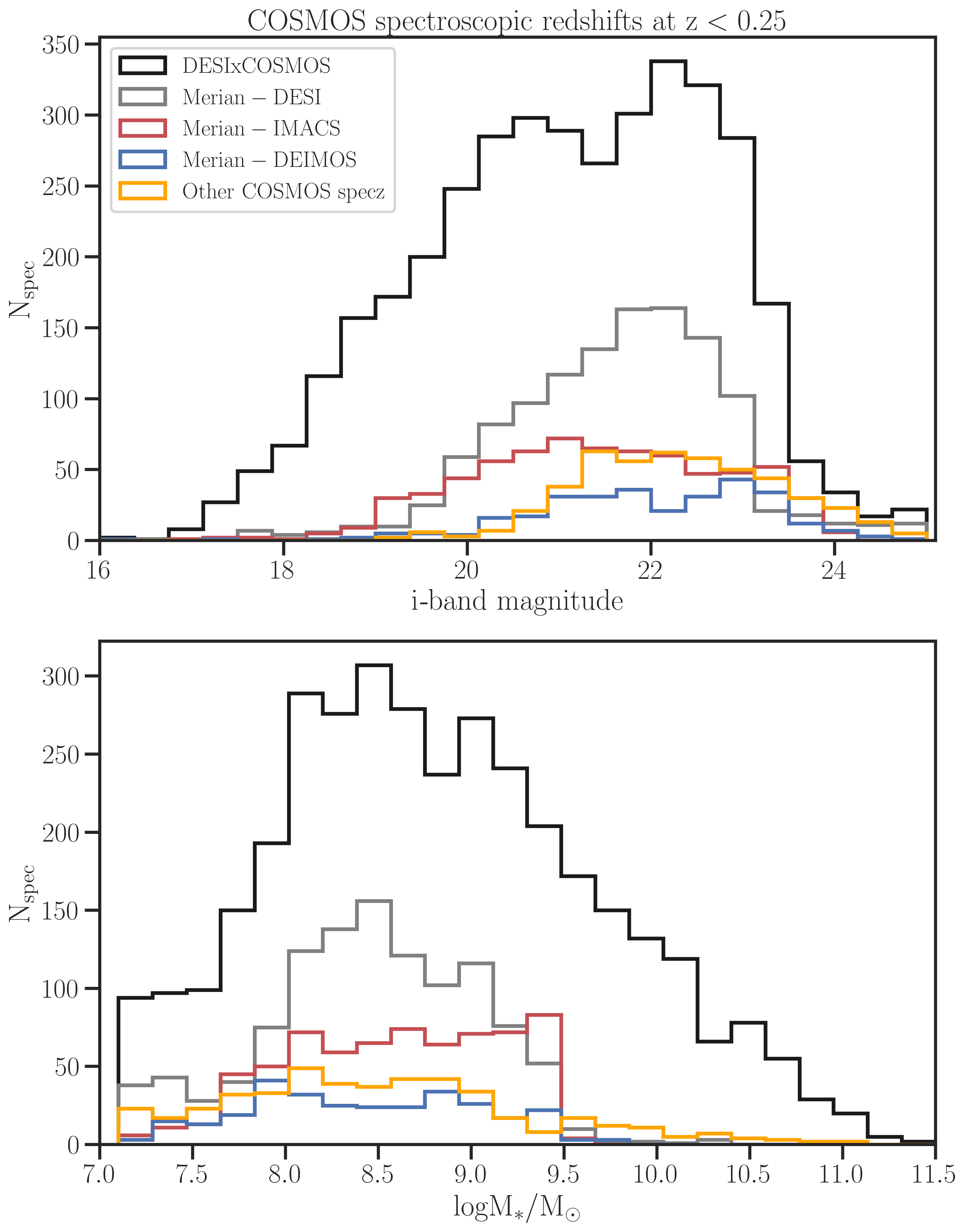}
\caption{Histograms of $i$-band magnitude (top) and stellar masses (bottom) for five spec-$z$ calibration samples at $z<0.25$: DESI spec-$z$'s in COSMOS (black), DESIxMerian ancillary program (gray), Magellan/IMACS Merian program (red), Keck/DEIMOS Merian program (blue), other existing spec-$z$'s in COSMOS (orange).}
\label{merian_spec}
\end{figure}

We compile all publicly available redshifts in the COSMOS field, including both spectroscopic redshifts and high-precision 30-band photo-$z$'s. In addition, the Merian team has collected spectroscopic data for Merian target galaxies in the COSMOS field through several observational programs. The goal of these observations is to increase the size of the spectroscopic calibration sample for Merian target galaxies, allowing us to better characterize the Merian photo-$z$ performance and understand the Merian dwarf galaxy population. We summarize the reference redshifts and spectroscopic observations used in this paper below and in Table~\ref{sample_table}, and show the $i$-band magnitude and stellar-mass distributions of the spectroscopic samples in Figure~\ref{merian_spec}.

\subsection{COSMOS2020 High-Precision Photo-\texorpdfstring{$z$}{z}'s}\label{sec:cosmos2020}

Ideally, a calibration sample would include as many spectroscopic redshifts as possible. However, for the Merian Survey, our primary science targets are low-redshift dwarf galaxies, which can be as faint as $i\sim 23$ mag. Existing spectroscopic surveys are either much shallower than $i\sim 23$ mag, or reach this depth with complicated selection functions, such as color-color selections targeting high-redshift galaxies. A purely spec-$z$-based calibration sample would therefore be biased, which would affect the characterization of the Merian photo-$z$ performance.

A deep photometric sample, on the other hand, can include a much more complete set of Merian targets. The COSMOS2020 catalog \citep{Weaver:2022} provides deep 30-band photometry over the COSMOS field. The 30-band photo-$z$'s provided in COSMOS2020 can therefore be used as reference redshifts. Although these photo-$z$'s are not as accurate as spectroscopic redshifts, their precision is expected to be better than that of the Merian seven-band photo-$z$'s, since COSMOS2020 is substantially deeper and includes many more photometric bands. Therefore, to minimize selection biases in the calibration sample, we start from the deep photometric catalog in the COSMOS field.

The COSMOS2020 catalog combines photometric data in the UV \citep[GALEX;][]{Zamojski:2007}, optical \citep[CFHT/MegaCam, Subaru COSMOS-20, Hyper Suprime-Cam, and HST/ACS;][]{Leauthaud:2007,Taniguchi:2007,Taniguchi:2015,Miyazaki:2018}, near-IR \citep[UltraVISTA;][]{McCracken:2012}, and mid-IR \citep[Spitzer/IRAC;][]{Weaver:2022}. COSMOS2020 provides four photo-$z$ measurements based on different photometric catalogs and photo-$z$ methods: \texttt{Classic/LePhare}, \texttt{Classic/EAZY}, \texttt{Farmer/LePhare}, and \texttt{Farmer/EAZY}. We use the \texttt{Classic/LePhare} photo-$z$'s because they have slightly better photo-$z$ performance than the other measurements and because this photometry/photo-$z$ framework is closest to that used in the previous COSMOS2015 catalog \citep{Laigle:2016}, which has been extensively tested.

The COSMOS2020 \texttt{Classic/LePhare} photo-$z$'s achieve a photo-$z$ precision of $\sigma_{\Delta z/(1+z)}\sim 0.008$ and an outlier fraction of $\eta=0.6\%$ for objects at $17<i<22.5$, and $\sigma_{\Delta z/(1+z)}\sim 0.015$ and $\eta=3.2\%$ for objects at $22.5<i<24.0$, where outliers are defined as objects with $|\Delta z|>0.15(1+z_{\rm spec})$ \citep{Weaver:2022}. The photo-$z$'s are derived with the spectral energy distribution (SED) template-fitting code \texttt{LePhare} \citep{Arnouts:2002,Ilbert:2006}. We use \texttt{lp\_zPDF} in the COSMOS2020 catalog as the reference high-precision photometric redshift. To select objects with reliable photometric redshifts, we only include objects classified as galaxies according to the SED fitting (\texttt{lp\_type = 0}) and with good photometric quality (\texttt{FLAG\_COMBINED = 0}). We also apply the star-galaxy separation classifier (\texttt{ACS\_MU\_CLASS = 1}) based on the HST/ACS F814W high-resolution imaging data from \citet{Leauthaud:2007}. After these cuts, the COSMOS2020 reference sample contains 530,241 galaxies (Table~\ref{sample_table}).

\subsection{COSMOS Spectroscopic Redshift Compilation}

We include spectroscopic redshifts from the COSMOS Spectroscopic Redshift Compilation (orange in Figure~\ref{merian_spec}; \citealt{Khostovan:2025}). This catalog combines redshifts from several spectroscopic surveys in the COSMOS field, including the $z$COSMOS survey \citep{Lilly:2007}, the VIMOS Ultra Deep Survey \citep[VUDS;][]{LeFevre:2015}, the Complete Calibration of the Color-Redshift Relation Survey \citep[C3R2;][]{Masters:2019}, the DEIMOS 10K Spectroscopic Survey \citep{Hasinger:2018}, and the FMOS-COSMOS Survey \citep{Kashino:2019}. We only include spec-$z$'s with high confidence levels, i.e., quality flags $Q_f=3$ or 4 (95\% and 97\% confidence) and $Q_f=13$ or 14 (the same confidence levels for sources with broad emission lines), as defined by \citet{Khostovan:2025}. After matching this compilation to the COSMOS2020 reference sample (Section~\ref{sec:cosmos2020}), approximately 30\% of galaxies at $z<0.2$ and $\rm \log M_*/M_\odot>8$ have spectroscopic redshift measurements. In total, 23,567 galaxies in the COSMOS2020 reference sample have spec-$z$'s from this compilation (Table~\ref{sample_table}), with a mean $i$-band magnitude of 22.18 mag.

\subsection{Magellan Spectroscopy}

We obtained spectroscopic data with the Inamori-Magellan Areal Camera and Spectrograph \citep[IMACS;][]{Dressler:2006} on the Magellan Baade Telescope between January 2020 and February 2022 (red in Figure~\ref{merian_spec}). Magellan/IMACS is a wide-field multi-slit spectrograph. We used the f/2 camera to maximize the field of view, together with the 200 line mm$^{-1}$ grism and the GG495 blocking filter, providing wavelength coverage from 5000 to 9000~\AA. We used a slit width of 1.0 arcsec and obtained $\sim$3 hours of exposure per mask.

We observed 1,723 targets with eight slit masks on IMACS. Targets were selected based on the COSMOS2015 catalog \citep{Laigle:2016}. The high-priority targets were low-mass galaxies with $7.2<\log(M_*/M_\odot)<9.5$ at $0<z<0.25$. The low-priority targets were galaxies with $8<\log(M_*/M_\odot)<9.5$ at $0.31<z<0.64$. This range includes the main low-redshift interlopers of the Merian selection. At $z\sim0.4$-0.5, $\rm [OIII]$ and $\rm H\beta$ fall in N708 while $\rm [OII]$ falls in N540, mimicking the $\rm H\alpha$ and $\rm [OIII]$ excesses of galaxies in the target range. The targets have a mean $i$-band magnitude of 21.84 mag.

We reduced the IMACS data with the Carnegie Observatories System for MultiObject Spectroscopy \citep{Dressler:2011,Oemler:2017}, which performs the bias subtraction, flat fielding, wavelength calibration, sky subtraction, and extraction of the spectra. We visually inspected all reduced one-dimensional spectra from IMACS and assigned spectroscopic-redshift quality flags. We required at least one strong spectral feature to be detected for a secure spectroscopic redshift. From the IMACS observations, we obtained 1,422 successful spec-$z$ measurements. The successful spec-$z$'s have a median redshift of $z=0.21$, which is consistent with the target selection. About 70\% lie within $z<0.25$. The mean $i$-band magnitude of the successful spec-$z$ sample is 21.68 mag.

\subsection{Keck Spectroscopy}

We also obtained spectroscopic data with the Deep Extragalactic Imaging Multi-Object Spectrograph \citep[DEIMOS;][]{Faber:2003} on the Keck II telescope between February 2022 and March 2023 (blue in Figure~\ref{merian_spec}). Two different gratings were used for our Keck/DEIMOS programs. The 600ZD grating provides broad wavelength coverage from 4500 to 9600~\AA\ with a spectral resolution of $R\sim2000$. The 1200G grating covers wavelengths from 5700 to 8300~\AA\ with a higher spectral resolution of $R\sim4000$.

We selected a total of 1,437 targets for the DEIMOS observations in the COSMOS field based on the COSMOS2020 catalog \citep{Weaver:2022}. The main high-priority targets were low-mass galaxies with $7.2<\log(M_*/M_\odot)<9.5$ at $0<z<0.25$. We also selected low-priority secondary targets that are brighter in the Merian N708 or N540 filters than expected from the broad-band photometry. These objects are higher-redshift candidates, such as Ly$\alpha$ emitters. Those at $z\sim3.4$ are bright in N540 while those at $z\sim4.8$ are bright in N708. The mean $i$-band magnitude of all targets is 23.25 mag.

We observed 13 slit masks with the 1200G grating and 12 slit masks with the 600ZD grating. Each slit mask was observed for one hour with a slit width of 1.0 arcsec. We reduced the DEIMOS data with \textsc{PypeIt} \citep{Prochaska:2020}. We visually inspected all reduced one-dimensional spectra from DEIMOS and assigned spectroscopic-redshift quality flags following the same scheme used for the IMACS spectra. We required at least one strong spectral feature to be detected for a secure spectroscopic redshift. From the DEIMOS observations, we obtained 728 successful spec-$z$ measurements. This success rate of 51\%, compared with 83\% for IMACS, reflects the fainter DEIMOS targets and the shorter one-hour exposures despite the larger telescope. The successful spec-$z$'s have a median redshift of $z=0.22$. About 55\% lie within $z<0.25$, while about 10\% are at $z>3$ (Ly$\alpha$ emitters). The mean $i$-band magnitude of the successful spec-$z$ sample is 22.71 mag. A subset of the 1200G spectra was used to study the gas kinematics of low-mass galaxies in \citet{Luo:2026}.

\subsection{DESI-COSMOS Catalog}

We also include spectroscopic redshifts from the recently released DESI-COSMOS catalog (black in Figure~\ref{merian_spec}; \citealt{Ratajczak:2025}). DESI is a Stage-IV dark energy experiment \citep{desi:2016a,desi:2016b} that uses a robotic, fiber-fed, wide-field spectrograph on the Mayall 4-m Telescope at Kitt Peak National Observatory, obtaining up to 5,000 spectra simultaneously over 3600-9800~\AA\ \citep{DESI:2022, Silber:2023, Miller:2024, Poppett:2024}. The targets are selected from the DESI Legacy Imaging Surveys \citep{Dey:2019,Myers:2023}, and the spectra are processed with the DESI spectroscopic pipeline \citep{Guy:2023}. The survey program was validated in \citet{DESI:2024sv}, the first public data appeared in the Early Data Release \citep{DESI:2024edr}, and the main survey operations are described by \citet{Schlafly:2023}. DESI has completed its originally planned five-year survey, collecting spectroscopic observations for more than 47 million galaxies and quasars and more than 20 million Milky Way stars.

The DESI-COSMOS catalog compiles DESI spectroscopic redshifts in the COSMOS field from the first four years of DESI observations, including targets from the main survey programs, such as the Bright Galaxy Survey \citep[BGS;][]{Hahn:2023} and the Emission Line Galaxy sample \citep[ELG;][]{Raichoor:2023}, as well as special programs in COSMOS, such as the DESI-Merian ancillary program described below. This catalog contains many more DESI redshifts in the COSMOS field than the DESI DR1 catalog presented in \citet{DESI:2026}, which includes only the first year of data in the DESI footprint.

To ensure the reliability of the DESI spec-$z$'s, we select unique spectroscopic redshift measurements with \texttt{QUALITY\_Z = True}, following the quality criteria recommended by \citet{Ratajczak:2025}. In total, 18,518 galaxies in the COSMOS2020 reference sample have reliable DESI-COSMOS spec-$z$'s (Table~\ref{sample_table}), with a mean $i$-band magnitude of 21.72 mag.

\begin{figure}
\includegraphics[width=\columnwidth]{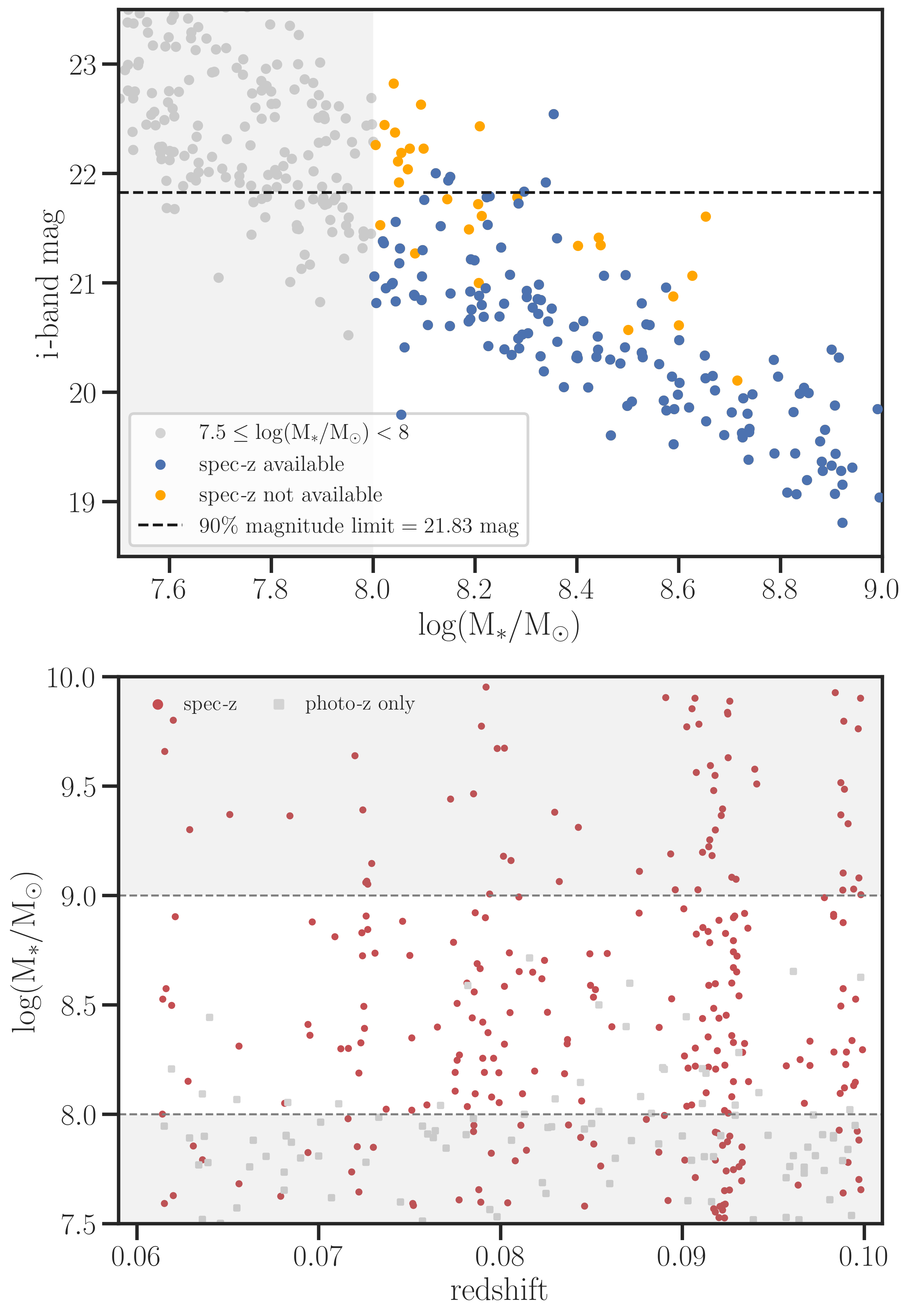}
\caption{Galaxies in the Merian target redshift range from COSMOS2020 with $0.06<z<0.1$. The upper panel shows $i$-band magnitude versus stellar mass for all COSMOS2020 photometrically detected galaxies with $8<\log(M_*/M_\odot)<9$ (the primary Merian dwarf mass range). Blue points show galaxies with spectroscopic redshifts and orange points show those that only have a COSMOS 30-band photo-$z$. Gray points show galaxies with $7.5\leq\log(M_*/M_\odot)<8$ for context. Overall 83\% have spectroscopic confirmation. The dashed line indicates the 90th percentile in $i$-band magnitude (21.8 mag) for this sample. The lower panel shows the stellar mass versus redshift for all galaxies in the calibration sample (COSMOS2020 galaxies with $i<23$) with $7.5<\log(M_*/M_\odot)<10$. Red circles show objects with spectroscopic redshifts and gray squares show objects that only have a COSMOS 30-band photo-$z$ reference redshift. The unshaded region indicates the primary Merian dwarf mass range, $8<\log(M_*/M_\odot)<9$.}
\label{fig:truth_specz}
\end{figure}

\subsection{DESI-Merian Ancillary Program}

Separately, we collected spectroscopic data in the COSMOS field ($149.4<{\rm RA}<150.8$ and $1.6<{\rm Dec.}<2.8$) through an ancillary program with DESI in April 2023 (gray in Figure~\ref{merian_spec}). This program included three target selections:
\begin{itemize}
    \item Merian sample 1 (MS1): galaxies with COSMOS2020 30-band photo-$z$'s of $z_{\rm COSMOS}<0.25$, stellar masses of $7.75<\log(M_*/M_\odot)<9.5$ from 30-band SED fitting, and $19.5<i<23$.

    \item Merian sample 2 (MS2): objects with early Merian photo-$z$ estimates of $z_{\rm Merian}<0.12$.

    \item Merian sample 3 (MS3): Lyman-$\alpha$ emitter candidates at $3.35<z<3.53$, selected based on Merian N540 color excess and HSC broad-band colors:
    $gr-\mathrm{N540}>0.4$, $g-r>0.1$, $gr-\mathrm{N540}>(gr-\mathrm{N540})_{3\sigma}$, and $\mathrm{N540}<\mathrm{N540}_{5\sigma}$, where $gr$ is the magnitude corresponding to the average of the $g$- and $r$-band fluxes, $(gr-\mathrm{N540})_{3\sigma}$ is the $3\sigma$ uncertainty of the $gr-\mathrm{N540}$ color, and $\mathrm{N540}_{5\sigma}$ is the $5\sigma$ limiting magnitude of the N540 image used for the selection.
\end{itemize}

We divided the program into 22 observations, each with a nominal effective exposure time of 1000 s, using a dithered tile pattern to mitigate the effects of instrumental artifacts. The median exposure times of the MS1/MS2 and MS3 targets are 2.2 and 3.1 hours, or 1.5 and 2.3 hours of effective exposure time in nominal dark conditions \citep{Guy:2023}. We observed 2,178 galaxies selected by MS1 and MS2, with a mean $i$-band magnitude of 22.38 mag. We additionally observed 855 MS3 candidates. Since MS3 was designed to test the selection of Lyman-$\alpha$ emitters at high redshift, most MS3 targets are much fainter than $i\sim23$.

We followed the DESI visual inspection procedure \citep{Lan:2023, Alexander:2023, Ratajczak:2025} and assigned spec-$z$ quality flags. Each object was visually inspected by at least two people. We required at least one strong spectral feature to be detected for a secure spectroscopic redshift. In total, we obtained 1,427 successful spec-$z$ measurements from the MS1/MS2 samples, with a mean $i$-band magnitude of 21.92 mag. The success rate is 91\% for targets brighter than $i=22$ and 67\% at $22<i<23$. Most of the failures are MS2 candidates fainter than $i=23$, for which the success rate is 40\%. The successful spec-$z$ objects have a median redshift of $z=0.19$, which is consistent with the MS1/MS2 selections. About 80\% lie within $z<0.25$. For the MS3 sample, we obtained 690 successful spec-$z$ measurements. Consistent with the Ly$\alpha$ emitter selection, $\sim$90\% of these are at $z>3$, with a median redshift of $z=3.43$. The mean $i$-band magnitude of the successful MS3 spec-$z$ sample is 25.73 mag. Altogether, the program yields 2,117 successful spec-$z$'s (Table~\ref{sample_table}).

\begin{table*}
\centering
 \caption{Reference redshifts in the COSMOS field used in this paper. ``All'' gives the number of COSMOS2020 objects in each catalog, or the number of observed targets for our follow-up programs, and ``Selected'' the number passing the quality selection.}
 \noindent\begin{tabular}{p{4.7cm}rp{8.0cm}r}
  \hline
  Sample & All & Quality Selection & Selected \\
  \hline
  COSMOS2020 30-band photo-$z$'s & 1,720,700 & \texttt{FLAG\_COMBINED} = 0, \texttt{ACS\_MU\_CLASS} = 1, \texttt{lp\_type} = 0 & 530,241 \\
  COSMOS spec-$z$ compilation & 86,057 & $Q_f\in\{3,4,13,14\}$, in the COSMOS2020 selection above & 23,567 \\
  DESI-COSMOS spec-$z$'s & 76,198 & \texttt{QUALITY\_Z} = True, in the COSMOS2020 selection above & 18,518 \\
  DESIxMerian spec-$z$'s & 3,033 & successful spec-$z$'s & 2,117 \\
  Magellan/IMACS spec-$z$'s & 1,723 & successful spec-$z$'s & 1,422 \\
  Keck/DEIMOS spec-$z$'s & 1,437 & successful spec-$z$'s & 728 \\
  \hline
  Full calibration sample & -- & unique reference redshifts with COSMOS2020 $i<23$ mag & 40,013 \\
  Spec-$z$ sample & -- & unique spec-$z$'s with COSMOS2020 $i<23$ mag & 22,875 \\
  \hline
 \end{tabular}
\label{sample_table}
\end{table*}

\subsection{Photo-\texorpdfstring{$z$}{z} Validation Sample}\label{truth_table}

We now have a calibration sample based on the COSMOS2020 photometric catalog that is both deep and includes a large amount of spectroscopic data. The calibration datasets are summarized in Table~\ref{sample_table}. With this calibration sample, we can characterize the expected brightness of the Merian target dwarf galaxies. This sets the magnitude range over which the Merian photo-$z$'s need to be validated, and motivates the $i<23$ mag limit we apply when deriving photo-$z$'s.

The upper panel of Figure~\ref{fig:truth_specz} shows the COSMOS2020 $i$-band magnitude (HSC \texttt{MAG\_AUTO}) versus the stellar mass for all COSMOS2020 galaxies with reference redshifts $0.06<z<0.1$ and $8<\log(M_*/M_\odot)<9$, the primary Merian dwarf mass range. The reference redshift is the spec-$z$ when available and the COSMOS2020 30-band photo-$z$ otherwise. We use the COSMOS2020 \texttt{LePhare} stellar masses, which are computed at the 30-band photo-$z$. For spectroscopic galaxies whose photo-$z$ differs from the spec-$z$ by more than 0.1, we instead estimate the mass from the $g-r$ color and $g$-band luminosity at the spec-$z$ with the low-mass calibration of \citet{delosReyes:2025} and shift it to match the \texttt{LePhare} mass scale. Blue points show galaxies with spectroscopic redshifts, while orange points show galaxies with only COSMOS 30-band photo-$z$'s. In this sample, 144 galaxies have spectroscopic redshifts and 29 galaxies have only COSMOS 30-band photo-$z$'s. Overall, 83\% have spectroscopic confirmation. The dashed line indicates the 90th percentile of the $i$-band magnitude distribution, $i=21.8$ mag. The faintest object in this sample has $i=22.8$ mag. Galaxies at $7.5<\log(M_*/M_\odot)<8$ extend to $i>23$ mag, so the $i<23$ mag limit of the catalog excludes part of this lower mass range.

Based on this calibration dwarf sample, the faintest Merian dwarf galaxies are expected to have $i\sim23$ mag, with about 90\% being brighter than $i\sim22$ mag. Therefore, when evaluating the Merian photo-$z$ performance, we only consider objects brighter than $i=23$ mag. The results for $i<22$ mag are the most representative of the Merian dwarf sample, although we present the performance down to $i=23$ mag.

For the remainder of this work, we use the calibration sample summarized in Table~\ref{sample_table}. It contains 40,013 unique COSMOS2020 galaxies with $i<23$ mag, which we refer to as the full calibration sample. Their reference redshifts are the spec-$z$'s where available and the COSMOS2020 30-band photo-$z$'s otherwise. When a galaxy has several spec-$z$'s, we adopt, in order of priority, the redshift from our own follow-up programs, from DESI-COSMOS, and from the COSMOS spectroscopic redshift compilation. The 22,875 galaxies with spec-$z$'s form the spec-$z$ sample.

The lower panel of Figure~\ref{fig:truth_specz} shows the spectroscopic coverage of the calibration sample in the Merian redshift range. Spectroscopic redshifts are available for a large fraction of these galaxies, especially in the primary dwarf mass range $8<\log(M_*/M_\odot)<9$, where 144 of the 173 galaxies (83\%) have spectroscopic redshifts, compared with 65 of 139 (47\%) at $7.5<\log(M_*/M_\odot)<8$. All 64 galaxies at $9<\log(M_*/M_\odot)<10$ have spectroscopic redshifts. However, the lowest-mass systems still rely more heavily on COSMOS 30-band photo-$z$ reference redshifts. This motivates our use of both the full calibration sample and the spec-$z$ sample when characterizing the Merian photo-$z$ performance. The full calibration sample provides better coverage of the low-mass and faint population, while the spec-$z$ sample provides a cleaner assessment of the photo-$z$ precision when the reference redshifts are secure.

\begin{figure}
\includegraphics[width=1\columnwidth]{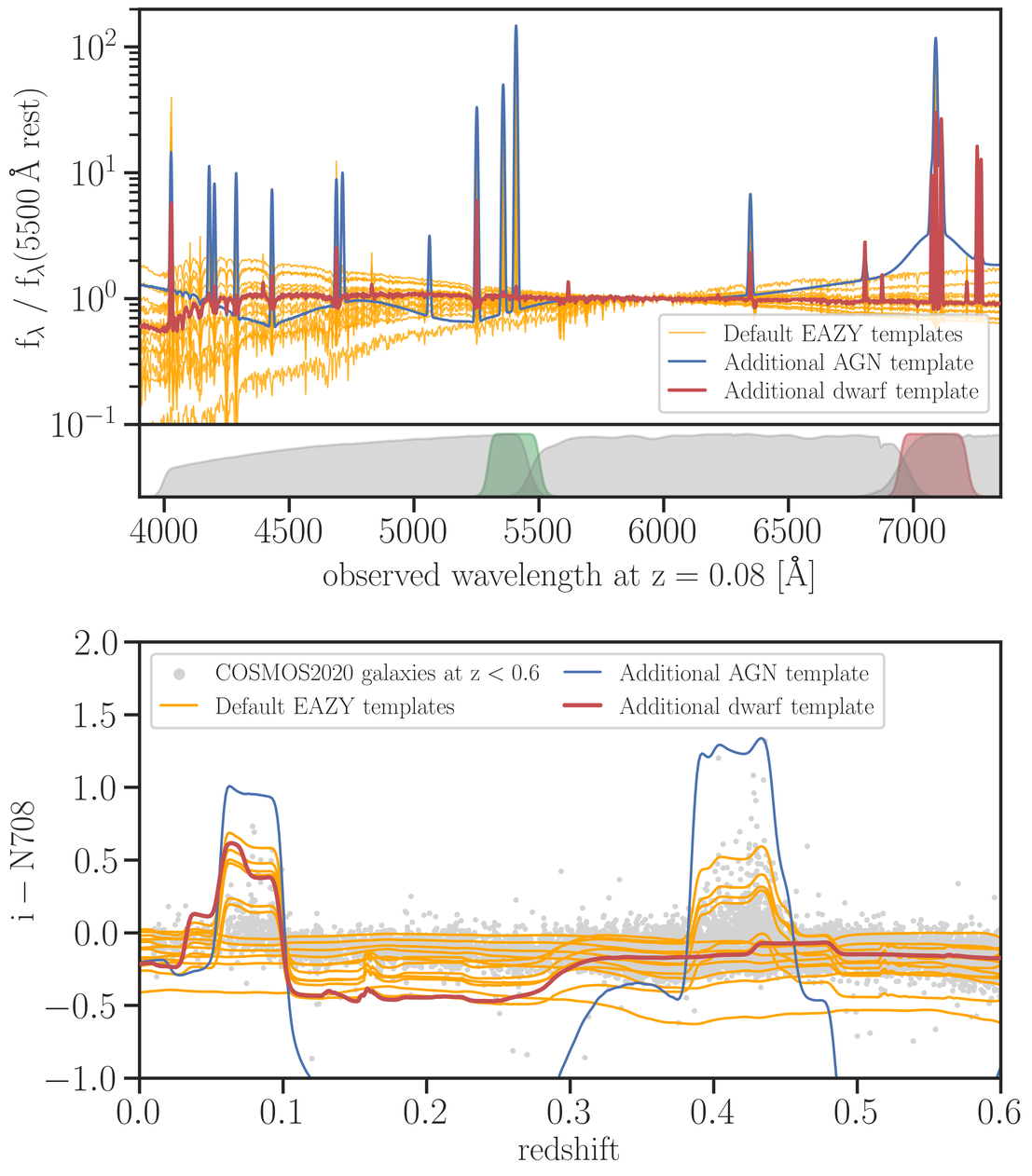}
\caption{Top: All templates used for deriving the Merian DR1 photo-$z$'s, including the default \textsc{EAZY} templates (orange) and the additional dwarf (red) and AGN (blue) templates, shown at $z=0.08$ and normalized at rest-frame 5500\,\AA. Shaded curves show the HSC-$g$, Merian-N540, HSC-$r$, Merian-N708, and HSC-$i$ transmission curves. Bottom: Model $i-\mathrm{N708}$ color as a function of redshift for the default \textsc{EAZY} templates (orange), the additional dwarf template (red), and the AGN template (blue). Gray points show COSMOS2020 galaxies with $i<23$ at $z<0.6$.}
\label{new_temp}
\end{figure}

\begin{figure*}
\begin{center}
\includegraphics[width=2\columnwidth]{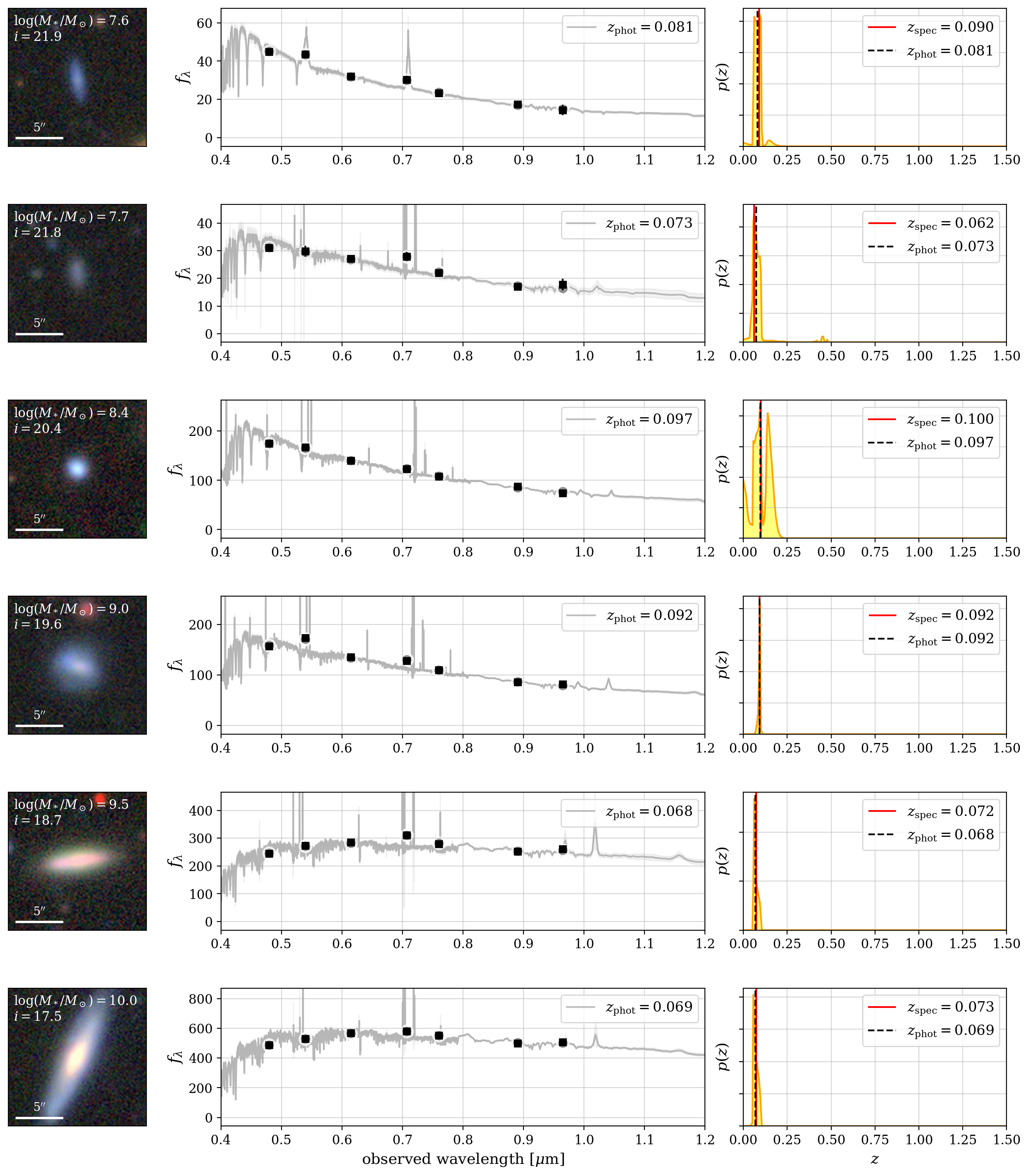}
\caption{Six Merian galaxies with spectroscopic redshifts in the target redshift range, spanning the stellar-mass range of the catalog. Left: HSC-SSP PDR3 color images \citep{Aihara:2022} from the Legacy Surveys viewer \citep{Dey:2019}, 15 arcsec on a side, labeled with the stellar mass and the $i$-band cModel magnitude. Middle: the input Merian GAaP photometry (black squares) in $g$, N540, $r$, N708, $i$, $z$, and $y$, from left to right, in units of $10^{-19}$ erg s$^{-1}$ cm$^{-2}$ \AA$^{-1}$, with the best-fit \textsc{EAZY} model at $z_{\rm phot}$ in gray and its model photometry as gray circles. Right: the redshift PDF, with the spectroscopic redshift in red and $z_{\rm phot}$ as the dashed line.}
\label{eazy_pz}
\end{center}
\end{figure*}

\section{Merian DR1 Photometric Redshifts}\label{sec:photoz}

\subsection{Photometric Redshift Code and Input Photometry}

We derive the Merian DR1 photometric redshifts using the Python version of the template-fitting photo-$z$ code \textsc{EAZY} \citep{Brammer:2008}. \textsc{EAZY} fits non-negative linear combinations of galaxy SED templates to the observed flux densities and uncertainties. \textsc{EAZY} has been extensively tested and widely used in deep multi-band surveys, including the medium-band surveys NMBS \citep{Whitaker:2011} and ZFOURGE \citep{Straatman:2016}, 3D-HST \citep{Skelton:2014}, and COSMOS2020 \citep{Weaver:2022}.

For each object, we fit the 7-band Merian+HSC photometry using a redshift grid with spacing $\Delta z=0.005$ over $0<z<1.5$. As described in Section~\ref{imagingdata}, we use the Merian GAaP photometry measured with a 1.0 arcsec Gaussian aperture, \texttt{gaap1p0Flux}, as the input photometry for \textsc{EAZY}. We adopt the 1.0 arcsec aperture because it matches the average seeing of the Merian medium-band imaging (${\sim}1$ arcsec). These fluxes provide robust color measurements across the seven bands. We also derive iterative multiplicative corrections for the seven photometric bands using our spectroscopic calibration sample in \textsc{EAZY}, in order to account for residual photometric offsets among different filters.

\subsection{Template Library}

The choice of template library is important for the Merian photo-$z$ analysis because the redshift constraints are driven primarily by emission-line flux excess in the N708 and N540 medium bands. We start with the default set of 12 \textsc{EAZY} templates derived from the Flexible Stellar Population Synthesis models \citep[FSPS;][]{Conroy:2009}. These templates span a wide range of stellar ages and dust attenuation, and include emission lines needed to model the flux excesses produced when strong lines enter the Merian medium-band filters.

In addition to the default templates, we add a dwarf galaxy template optimized for the Merian low-redshift dwarf galaxy sample. To construct this template, we start from a sample of $\sim$2000 dwarf galaxies in the COSMOS field at $z<0.2$ and fit their COSMOS 30-band photometry with \textsc{Prospector} \citep{Johnson:2021}, following the procedure described in Section~2.4 of \citet{Luo:2024}. We then use FSPS to generate mock spectra of these galaxies from their best-fit stellar population parameters. Each mock spectrum is added individually to the default \textsc{EAZY} template set, and the Merian photo-$z$ performance is re-evaluated using the calibration sample. We compute the photo-$z$ precision, $\sigma_{\Delta z/(1+z)}$ (Section~\ref{sec:metrics}), for each template combination and select the template that gives the best photo-$z$ precision.

Figure~\ref{new_temp} illustrates the template library used in this work. The lower panel shows the predicted $i-\mathrm{N708}$ color as a function of redshift for the default \textsc{EAZY} templates, the additional dwarf galaxy template, and the AGN template, compared to COSMOS2020 galaxies with $i<23$ at $z<0.6$. The additional dwarf template occupies a different region of this color-redshift space from the default templates. In particular, it produces a strong $i-\mathrm{N708}$ flux excess at $0.06<z<0.1$, where $\rm H\alpha$ falls into N708, but only a weak excess at $z\sim0.4$, where $\rm H\beta$ and $\rm [OIII]$ enter N708. This behavior reflects a different set of emission-line ratios among $\rm H\alpha$, $\rm H\beta$, and $\rm [OIII]$, likely corresponding to different dust attenuation and/or gas phase metallicity in low-mass star-forming galaxies. Including this template extends the coverage of the Merian color space toward galaxies with such line ratios and optimizes the resulting photo-$z$ precision for the target dwarf galaxy sample by slightly improving the precision $\sigma_{\Delta z/(1+z)}$ by $\sim$0.003.

We also add an AGN template to the \textsc{EAZY} template library. This template is included to better identify high-redshift quasars and AGN, which can have blue optical SEDs and strong emission-line features that may otherwise contaminate the low-redshift star-forming dwarf galaxy selection. Without the AGN template, the purity of the selection $0.06<z_{\rm phot}<0.1$ is lower by 5\% at $18<i<23$ and by 3\% at $8<\log(M_*/M_\odot)<9$, with nearly the same completeness. The upper panel of Figure~\ref{new_temp} shows the full template set used in this paper, together with the Merian medium-band and HSC broad-band filter curves.

\subsection{Photo-\texorpdfstring{$z$}{z} Estimates and Output Quantities}

For each object, \textsc{EAZY} returns the best-fitting template combination as a function of redshift and the corresponding redshift probability density function (PDF), computed from the $\chi^2$ distribution. The photo-$z$ point estimate used in this paper, hereafter $z_{\rm phot}$, is defined as the median of the redshift PDF ($z_{\rm 500}$ in the \textsc{EAZY} output). This follows COSMOS2015 and COSMOS2020, which adopt the median of the likelihood distribution as their photo-$z$ \citep{Laigle:2016,Weaver:2022}. We also report the lower and upper 1$\sigma$ and 2$\sigma$ intervals of the redshift PDF. The width of the PDF provides an estimate of the photo-$z$ uncertainty \citep[e.g.,][]{Laigle:2016,Weaver:2022}. We also store the full redshift PDF for every object, allowing future analyses to use the full redshift information instead of a single point estimate.

In addition to redshift estimates, we use the best-fitting template combinations to derive physical properties. Each \textsc{EAZY} template is a stellar population synthesis model with a known stellar mass, star-formation rate, and luminosity per unit normalization, so the non-negative coefficients of the best-fitting combination directly give the stellar mass and star-formation rate of each galaxy. Rest-frame luminosities and absolute magnitudes are obtained by integrating the best-fitting rest-frame SED through the corresponding rest-frame filters. Because the fits use 1.0 arcsec GAaP fluxes, which capture only part of the light of extended galaxies, we scale the stellar masses and luminosities to the total $i$-band cModel flux, assuming no color gradients.

Figure~\ref{eazy_pz} shows example \textsc{EAZY} fits for six Merian galaxies with spectroscopic redshifts, from $\log(M_*/M_\odot)=7.6$ to 10.0. In each row, the left panel shows the HSC color image, the middle panel shows the observed seven-band photometry with the best-fitting SED template, and the right panel shows the redshift PDF with the spectroscopic redshift as the red line. For most of these galaxies the medium bands give a narrow peak close to the spectroscopic redshift. The PDF of the $\log(M_*/M_\odot)=8.4$ galaxy is broader, with a second peak at higher redshift.

\begin{figure*}
\begin{center}
\includegraphics[width=2\columnwidth]{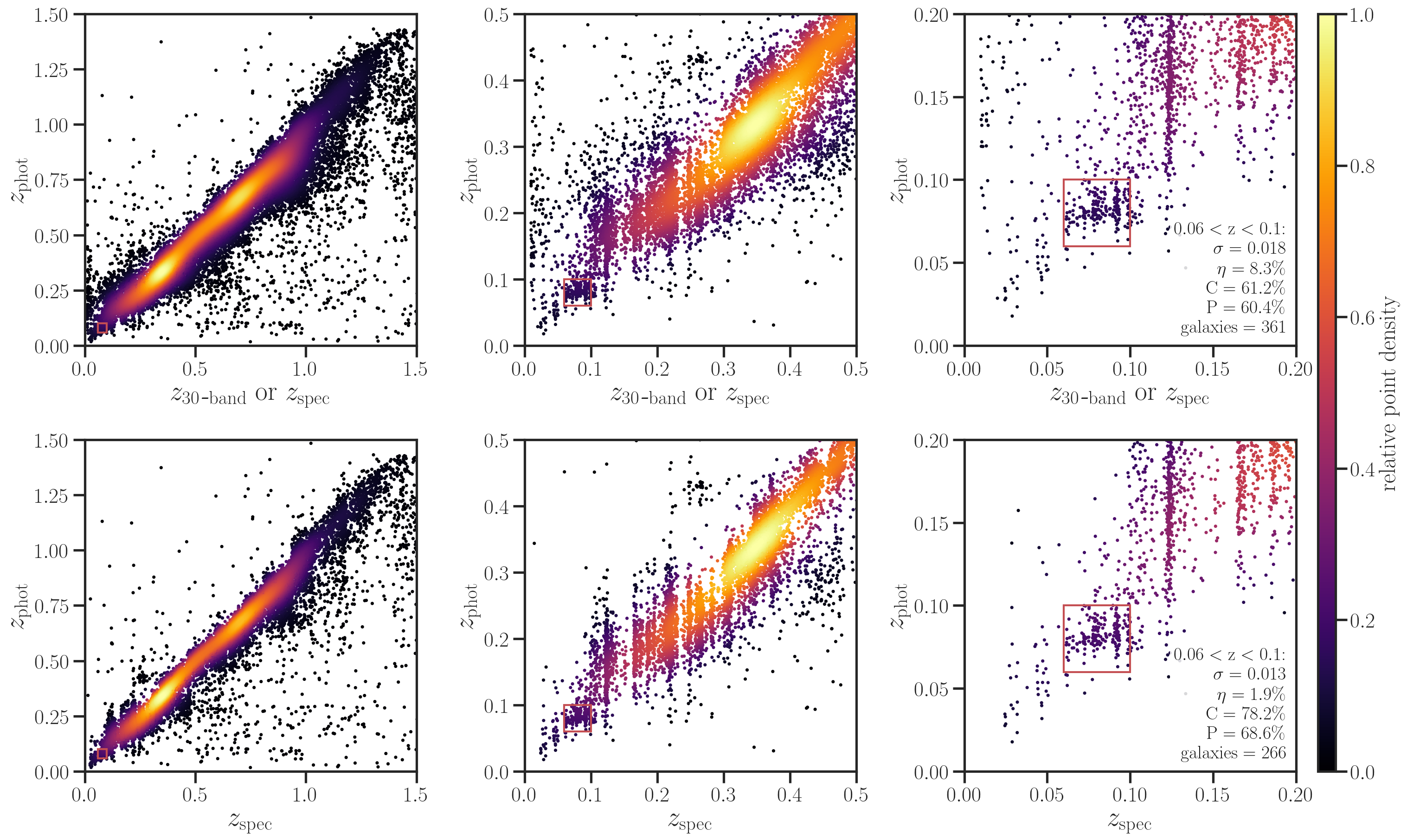}
\caption{Merian photo-$z$ estimates compared to reference redshifts in the COSMOS calibration sample at $18<i<23$. The top row shows the full calibration sample, where the reference redshift is either a spectroscopic redshift or, when no spec-$z$ is available, a COSMOS 30-band photo-$z$. The bottom row shows the subset with spectroscopic redshifts only. From left to right, panels show progressively narrower redshift ranges. The red box marks the Merian target redshift range, $0.06<z<0.1$. The quoted values in the right panels show the photo-$z$ precision, outlier fraction, completeness, purity, and number of galaxies in this target redshift range. Colors show the point density, normalized to its maximum in each row.}
\label{fig:photoz_global}
\end{center}
\end{figure*}

\begin{figure*}
\begin{center}
\includegraphics[width=2\columnwidth]{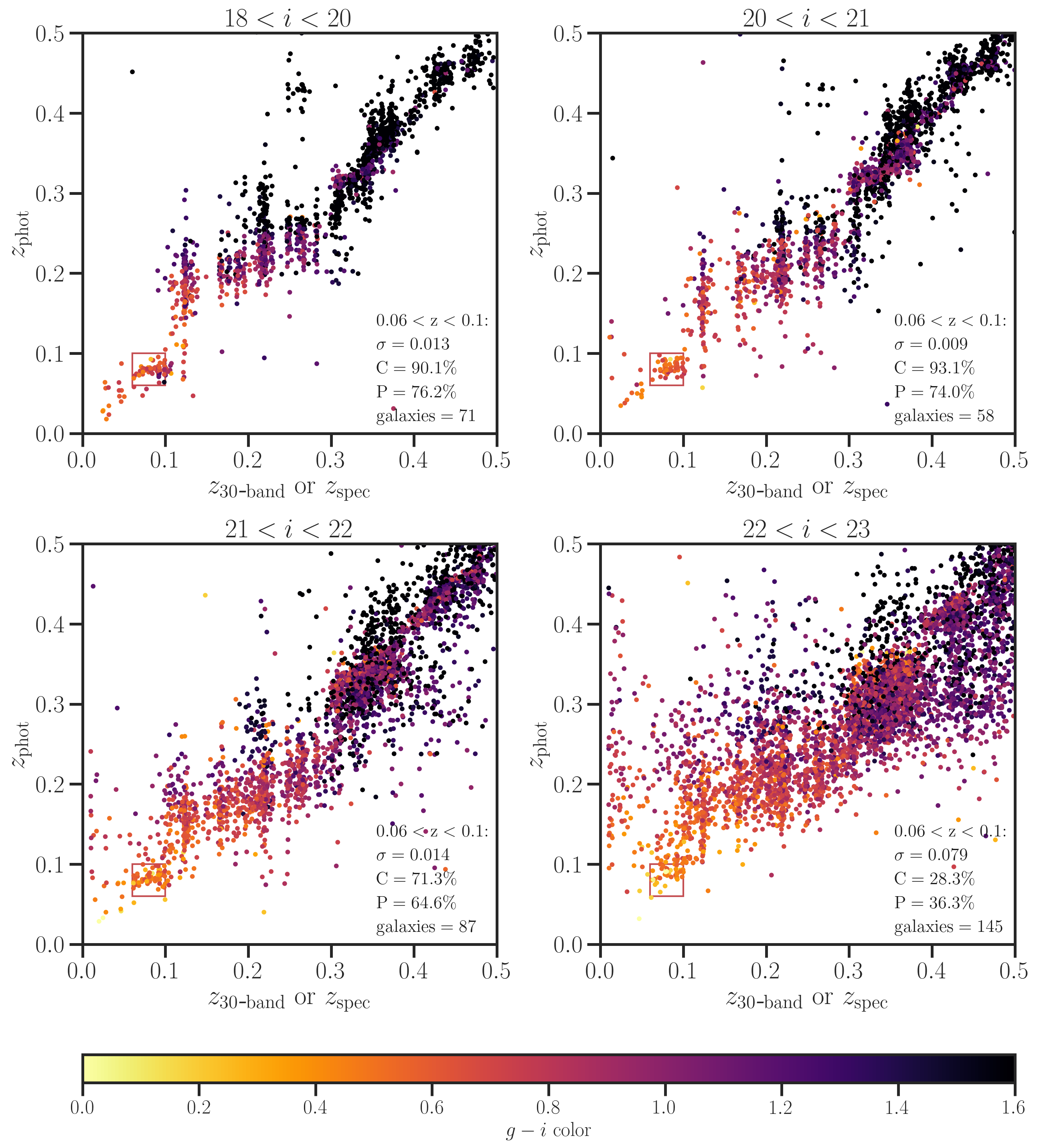}
\caption{Merian photo-$z$ estimates compared to reference redshifts for the full COSMOS calibration sample, split into four bins of $i$-band cModel magnitude. Points are color-coded by $g-i$ color. The red box marks the Merian target redshift range, $0.06<z<0.1$. The text in each panel gives the photo-$z$ precision, completeness, purity, and number of galaxies in this redshift range.}
\label{fig:photoz_imag_all}
\end{center}
\end{figure*}

\section{Characterization of the Merian Photo-\texorpdfstring{$z$}{z} Performance}
\label{sec:performance}

\subsection{Metrics}\label{sec:metrics}

We characterize the Merian photo-$z$ performance using four quantities: 
the photo-$z$ precision, $\sigma_{\Delta z/(1+z)}$, the outlier fraction, $\eta$, 
the completeness of the Merian redshift selection, $C$, and the purity of the 
selected sample, $P$. For each galaxy, we compute the photo-$z$ residual as
\begin{equation}
    \Delta z = z_{\rm phot} - z_{\rm ref},
\end{equation}
where $z_{\rm phot}$ is the Merian photo-$z$ point estimate and $z_{\rm ref}$ is the reference redshift from the calibration sample. Following \citet{Laigle:2016}, we measure the photo-$z$ precision, which describes the scatter of the photo-$z$ residuals, using the normalized median absolute deviation \citep{Hoaglin:1983},
\begin{equation}
    \sigma_{\Delta z/(1+z)}
    =
    1.48 \times {\rm median}
    \left(
    \frac{|\Delta z|}{1+z_{\rm ref}}
    \right).
\end{equation}
Unless otherwise specified, the precision values quoted in this section are measured for galaxies in the Merian target redshift range, $0.06<z_{\rm ref}<0.1$.

The outlier fraction, $\eta$, is the fraction of galaxies with
\begin{equation}
    \frac{|\Delta z|}{1+z_{\rm ref}} > 0.15 .
\end{equation}
This definition is consistent with the convention used for the COSMOS2020 photo-$z$ validation \citep{Weaver:2022}.

We also quantify the completeness and purity of the Merian photo-$z$ selection. 
The completeness, $C$, is defined as the fraction of galaxies truly in the Merian 
target redshift range that are selected by the Merian photo-$z$ cut,
\begin{equation}
    C =
    \frac{
    N(0.06<z_{\rm ref}<0.1 \ \mathrm{and}\ 0.06<z_{\rm phot}<0.1)
    }{
    N(0.06<z_{\rm ref}<0.1)
    } .
\end{equation}
The purity, $P$, is defined as the fraction of galaxies selected by the Merian 
photo-$z$ cut that are truly in the Merian target redshift range,
\begin{equation}
    P =
    \frac{
    N(0.06<z_{\rm ref}<0.1 \ \mathrm{and}\ 0.06<z_{\rm phot}<0.1)
    }{
    N(0.06<z_{\rm phot}<0.1)
    } .
\end{equation}
Throughout this section, we define the Merian photo-$z$ selection using 
$0.06<z_{\rm phot}<0.1$.

As described in Section~\ref{truth_table}, we present results for both the full calibration sample and the spec-$z$ sample. The full calibration sample is deeper and less affected by spectroscopic targeting incompleteness, while the spec-$z$ sample has more precise reference redshifts but is affected by spectroscopic selection effects. We therefore use the comparison between the two samples to assess the robustness of the inferred Merian photo-$z$ performance.

\subsection{Photo-\texorpdfstring{$z$}{z} Performance}

\begin{figure*}
\begin{center}
\includegraphics[width=2\columnwidth]{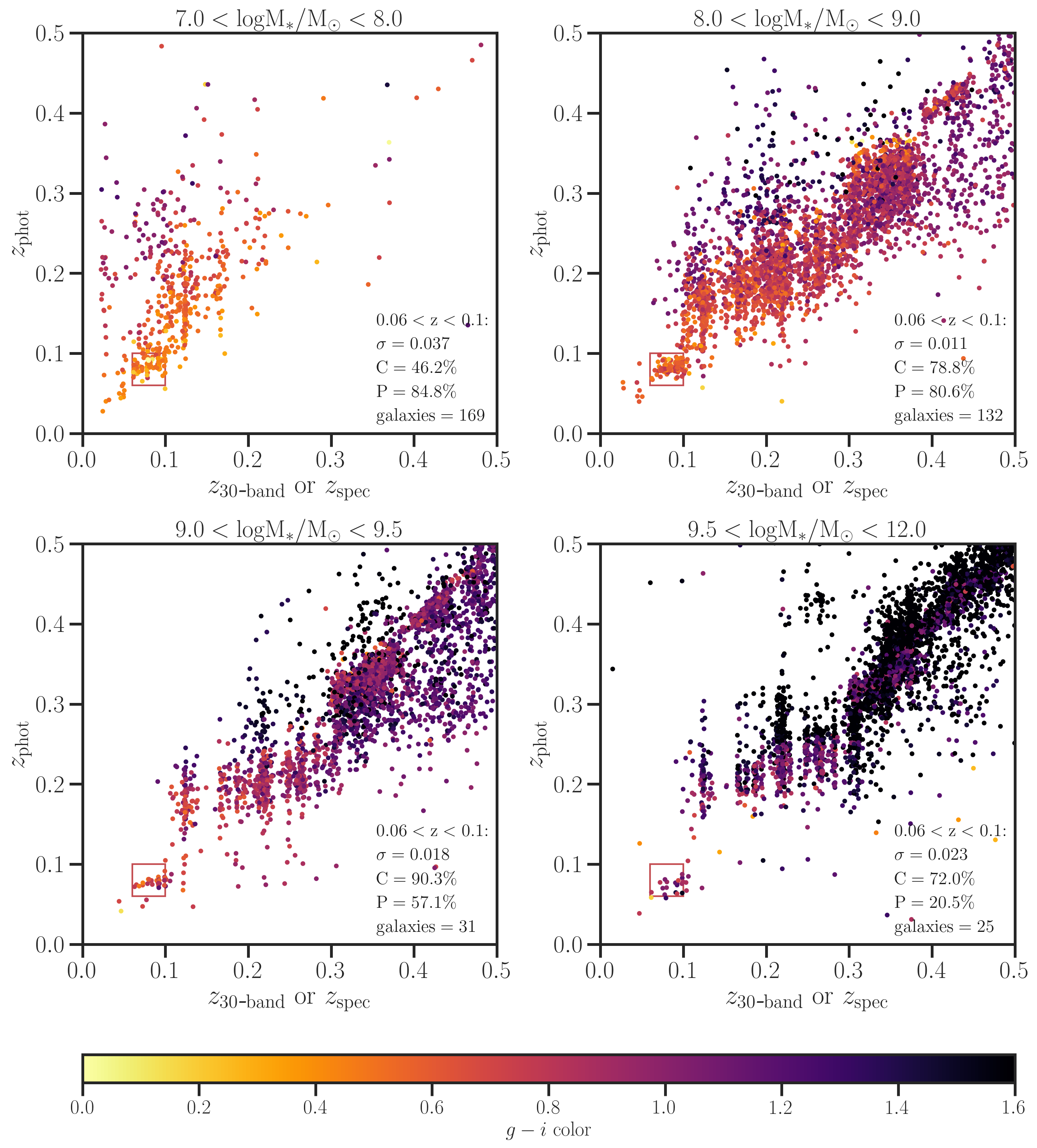}
\caption{Merian photo-$z$ estimates compared to reference redshifts for the full COSMOS calibration sample, split into stellar-mass bins. Points are color-coded by $g-i$ color. The red box marks the Merian target redshift range, $0.06<z<0.1$. Stellar masses are from the COSMOS2020 30-band SED fits and are independent of the Merian photo-$z$'s.}
\label{fig:photoz_mass_all}
\end{center}
\end{figure*}

\begin{figure}
\includegraphics[width=\columnwidth]{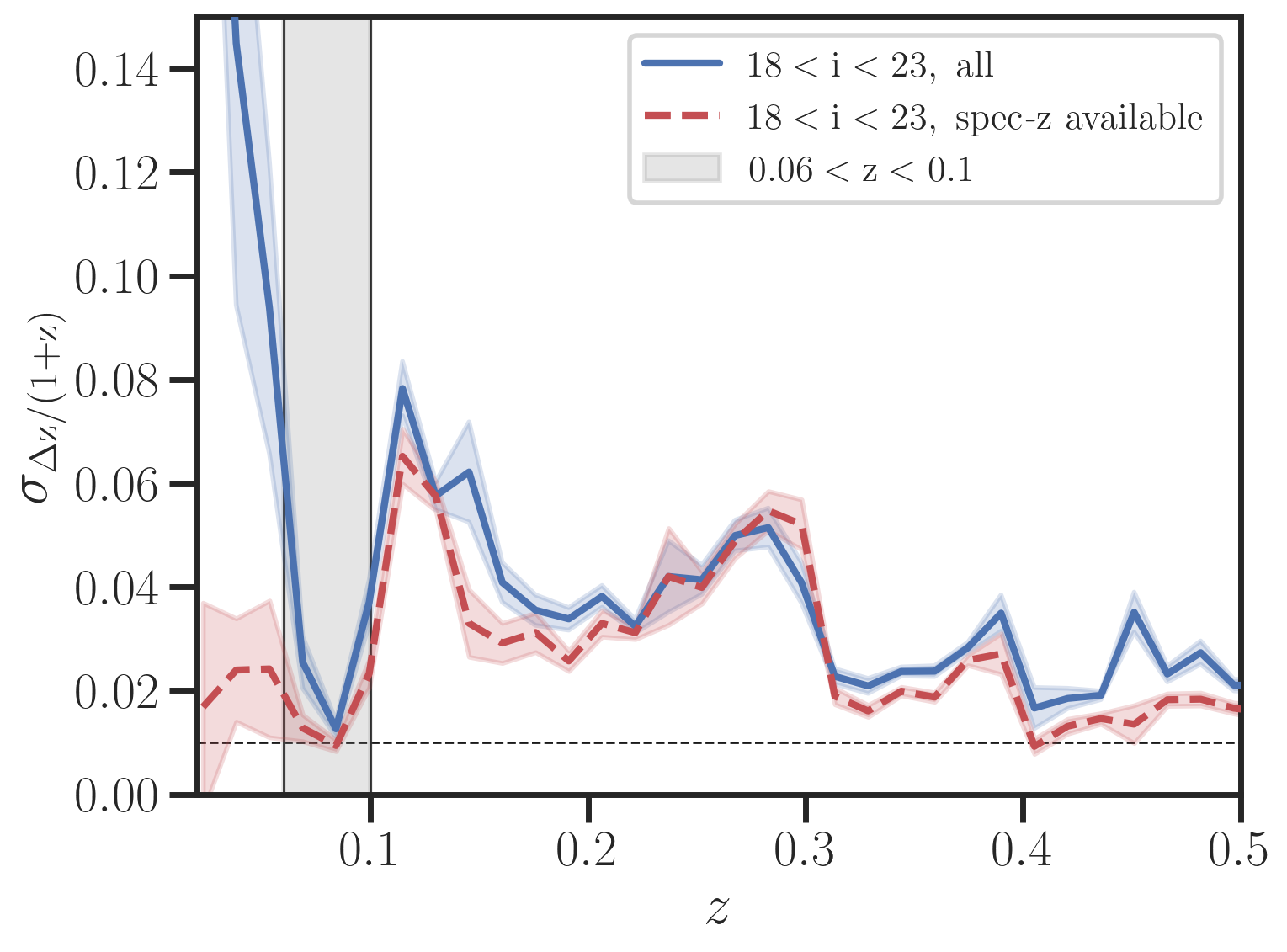}
\caption{Photo-$z$ precision as a function of reference redshift for galaxies with $18<i<23$. The solid blue curve shows the result for the full calibration sample, while the dashed red curve shows the result for the spec-$z$ sample. Shaded regions show the uncertainties estimated from resampling. The gray band marks the Merian target redshift range, $0.06<z<0.1$.}
\label{fig:sigma_z}
\end{figure}

\begin{figure}
\includegraphics[width=\columnwidth]{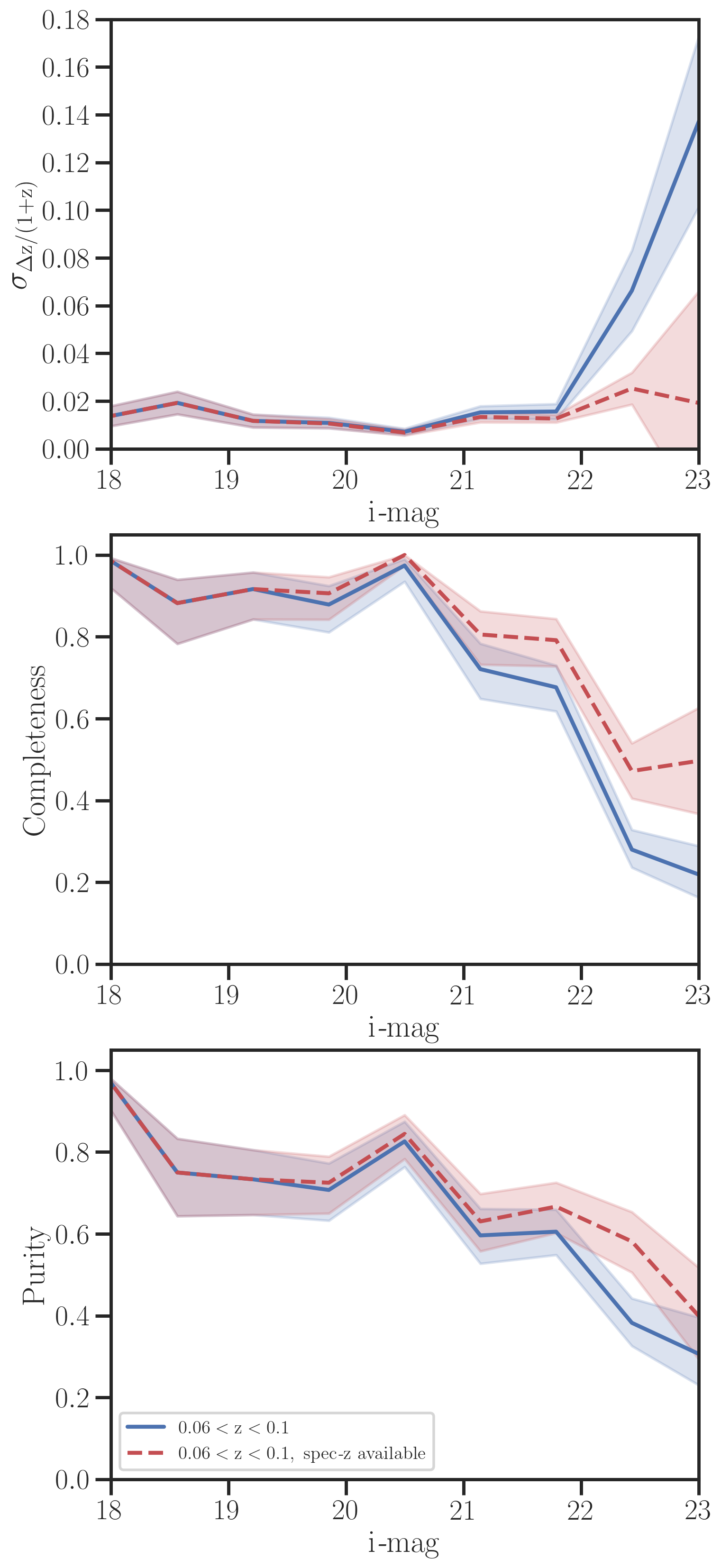}
\caption{Photo-$z$ precision, completeness, and purity for galaxies in the Merian target redshift range as a function of $i$-band magnitude. The solid blue curves show the full calibration sample, while the dashed red curves show the spec-$z$ sample. Shaded regions show the uncertainties estimated from resampling.}
\label{fig:sigma_imag}
\end{figure}

\begin{figure*}
\begin{center}
\includegraphics[width=2\columnwidth]{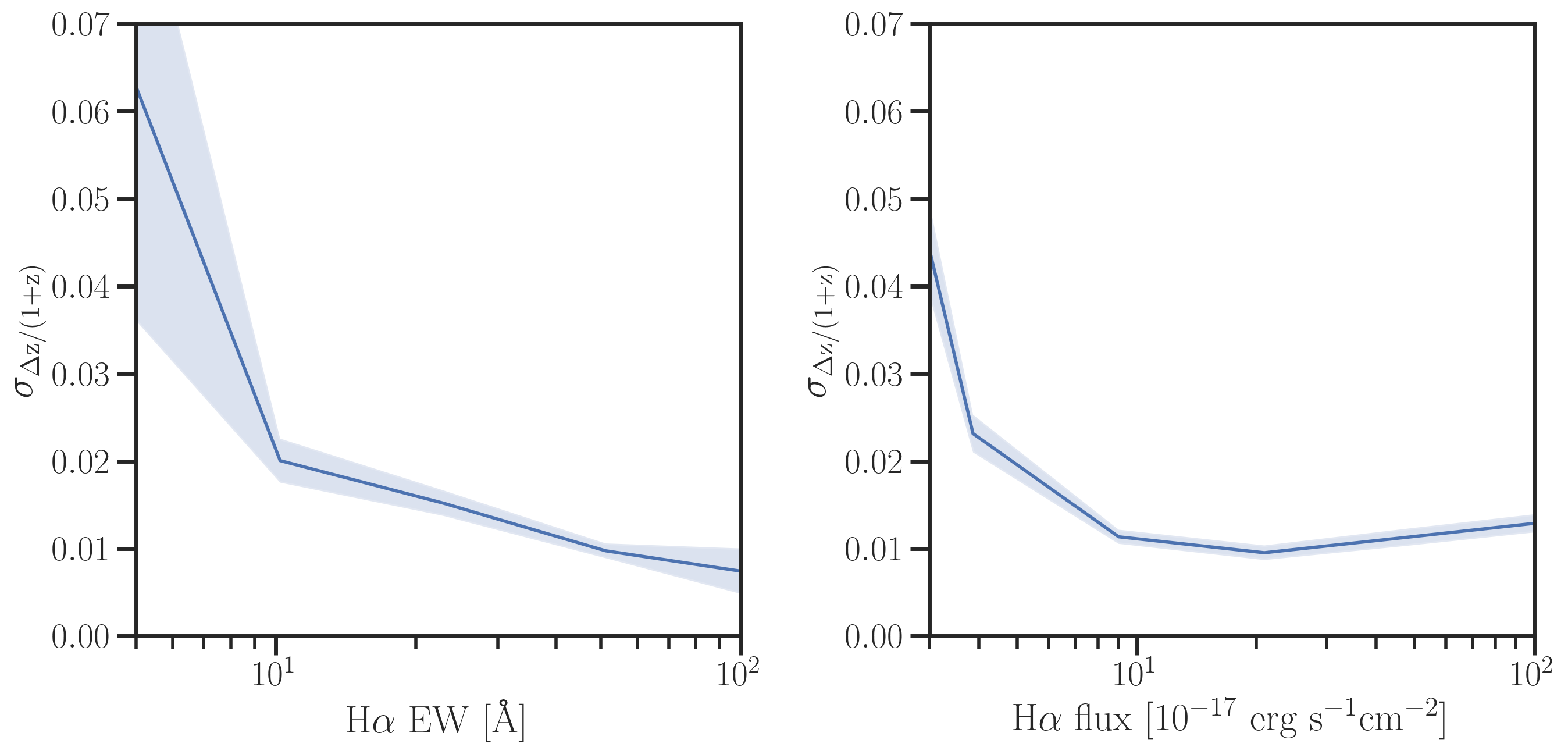}
\caption{Photo-$z$ precision as a function of $\rm H\alpha$ equivalent width and $\rm H\alpha$ flux for galaxies in the Merian target redshift range that have spectroscopic redshifts and $\rm H\alpha$ measurements from the spectra. The shaded regions show the bootstrap uncertainties. The Merian photo-$z$ precision improves for galaxies with stronger $\rm H\alpha$ emission, demonstrating that the redshift constraints are driven by the emission-line information captured by the medium-band filter set.}
\label{fig:sigmaz_ha}
\end{center}
\end{figure*}

\begin{table*}
\centering
\caption{Photo-$z$ performance in the COSMOS calibration sample for the selection $0.06<z_{\rm phot}<0.1$. $N$ is the number of galaxies with reference redshifts in the target range, $\sigma$ and $\eta$ are the precision $\sigma_{\Delta z/(1+z)}$ and the outlier fraction of these galaxies, and $C$ and $P$ are the completeness and purity of the selection (Section~\ref{sec:metrics}). The magnitude rows use galaxies with $18<i<23$, as in Figures~\ref{fig:photoz_imag_all} and \ref{fig:photoz_imag_specz}, and the stellar-mass rows use all catalog galaxies, as in Figures~\ref{fig:photoz_mass_all} and \ref{fig:photoz_mass_specz}.}
\label{table:performance}
\begin{tabular*}{\textwidth}{@{\extracolsep{\fill}}lrcccccrcccc}
\hline
 & \multicolumn{5}{c}{Full calibration sample} & & \multicolumn{5}{c}{Spec-$z$ sample} \\
\cline{2-6} \cline{8-12}
Subsample & $N$ & $\sigma$ & $\eta$ (\%) & $C$ (\%) & $P$ (\%) & & $N$ & $\sigma$ & $\eta$ (\%) & $C$ (\%) & $P$ (\%) \\
\hline
$18<i<23$ & 361 & 0.018 & 8.3 & 61.2 & 60.4 & & 266 & 0.013 & 1.9 & 78.2 & 68.6 \\
$18<i<20$ & 71 & 0.013 & 1.4 & 90.1 & 76.2 & & 71 & 0.013 & 1.4 & 90.1 & 77.1 \\
$20<i<21$ & 58 & 0.009 & 1.7 & 93.1 & 74.0 & & 55 & 0.009 & 1.8 & 98.2 & 75.0 \\
$21<i<22$ & 87 & 0.014 & 0.0 & 71.3 & 64.6 & & 66 & 0.012 & 0.0 & 81.8 & 69.2 \\
$22<i<23$ & 145 & 0.079 & 19.3 & 28.3 & 36.3 & & 74 & 0.022 & 4.1 & 48.6 & 51.4 \\
\hline
$7<\log(M_*/M_\odot)<8$ & 169 & 0.037 & 14.8 & 46.2 & 84.8 & & 95 & 0.014 & 1.1 & 72.6 & 87.3 \\
$8<\log(M_*/M_\odot)<9$ & 132 & 0.011 & 0.8 & 78.8 & 80.6 & & 114 & 0.010 & 0.9 & 89.5 & 85.0 \\
$9<\log(M_*/M_\odot)<9.5$ & 31 & 0.018 & 0.0 & 90.3 & 57.1 & & 31 & 0.018 & 0.0 & 90.3 & 59.6 \\
$\log(M_*/M_\odot)>9.5$ & 25 & 0.023 & 8.0 & 72.0 & 20.5 & & 25 & 0.023 & 8.0 & 72.0 & 31.6 \\
\hline
\vspace{0.01cm}
\end{tabular*}
\end{table*}

\begin{figure*}
\begin{center}
\includegraphics[width=2\columnwidth]{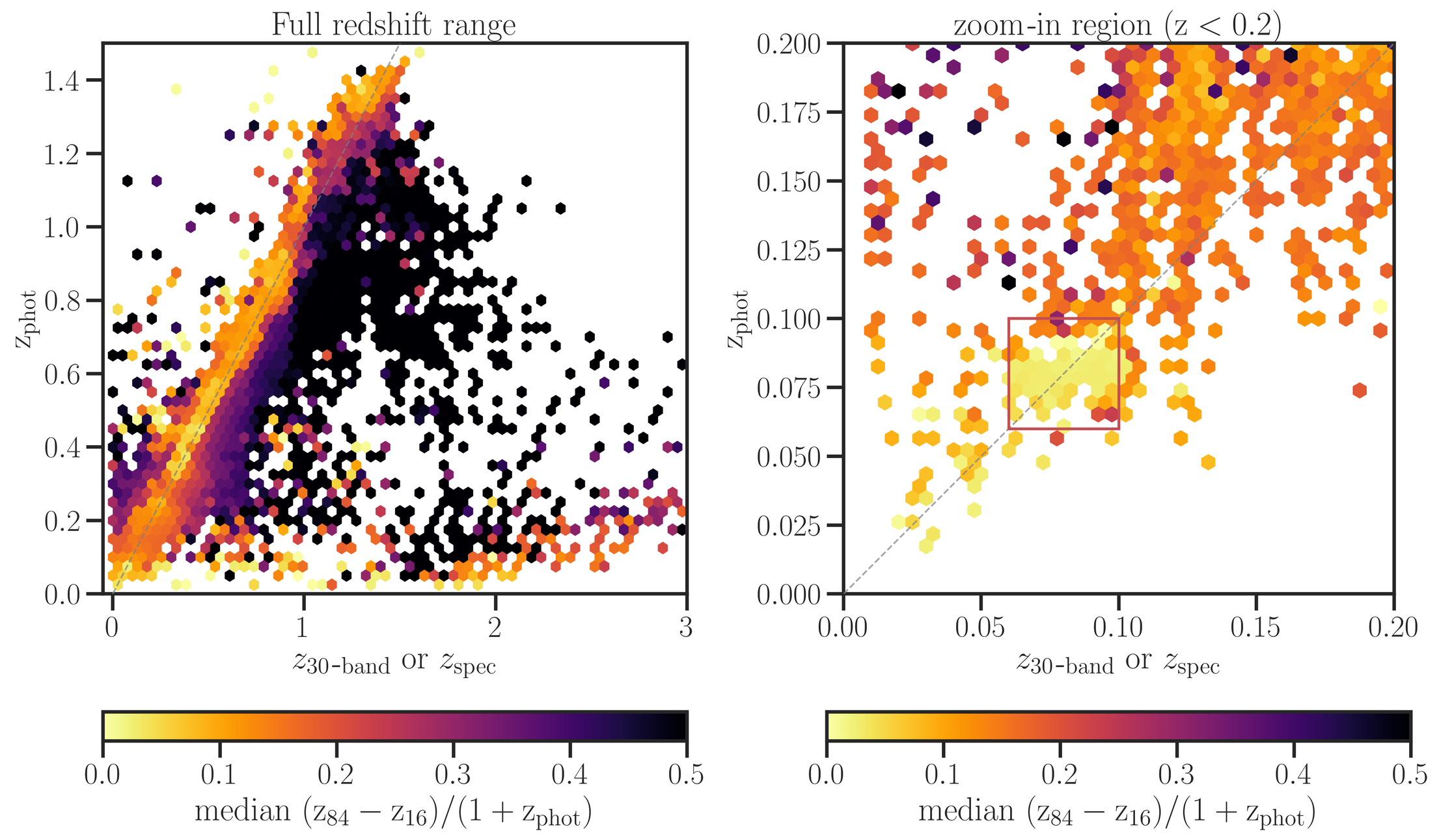}
\caption{Merian photo-$z$ estimates compared to reference redshifts. Each hexagonal bin is colored by the median normalized 68\% PDF width ($(z_{84}-z_{16})/(1+z_{\rm phot})$) of the objects in the bin. The left panel shows the full redshift range used in the \textsc{EAZY} fitting, while the right panel zooms in on $z<0.2$. The dashed line marks $z_{\rm phot}=z_{\rm ref}$, and the red box marks the Merian target redshift range. Objects with narrow PDFs generally have better constrained photo-$z$ estimates, while objects with broad PDFs are more likely to have ambiguous or catastrophic redshift solutions.}
\label{eazy_width}
\end{center}
\end{figure*}

Figure~\ref{fig:photoz_global} shows the overall comparison between the photo-$z$ estimates and the reference redshifts in the COSMOS calibration field. Over the full redshift range, the photo-$z$'s broadly follow the reference redshifts, with the tightest constraints in the redshift ranges where strong emission lines are captured by the medium-band filters. The right panels zoom in on the Merian target redshift range, marked by the red box.

For the full calibration sample at $18<i<23$, the Merian photo-$z$ precision in the target redshift range is $\sigma_{\Delta z/(1+z)}=0.018$, with an outlier fraction of $\eta=8.3\%$, completeness of $C=61.2\%$, and purity of $P=60.4\%$. When restricting to the spec-$z$ sample, the performance improves to $\sigma_{\Delta z/(1+z)}=0.013$, $\eta=1.9\%$, $C=78.2\%$, and $P=68.6\%$. The better performance in the spec-$z$ sample likely reflects both the higher accuracy of the reference redshifts and the fact that spectroscopic targets are biased toward brighter and stronger-emission-line galaxies. To separate the two effects, we evaluate the spec-$z$ sample with the COSMOS2020 30-band photo-$z$'s as the reference redshifts. This gives $\sigma_{\Delta z/(1+z)}=0.019$, nearly the same as the 0.018 of the full calibration sample, so the smaller scatter of the spec-$z$ sample comes from its more accurate reference redshifts. The completeness of 75.5\% in this test remains well above that of the full sample, which reflects the brighter galaxies in the spec-$z$ sample. The full calibration sample, on the other hand, better represents the photometric population but inherits uncertainties and occasional failures from the COSMOS 30-band photo-$z$'s. The true performance for the full Merian target population is therefore expected to lie between these two estimates.

In the full calibration sample, 145 of the 366 galaxies selected with $0.06<z_{\rm phot}<0.1$ lie outside the target range. Of these contaminants, 80 (55\%) are outliers, most of them at $z_{\rm ref}>0.9$, while the other 65 have $|\Delta z|/(1+z_{\rm ref})\leq0.15$ and lie on either side of the target range, almost all at $z_{\rm ref}<0.25$. The photo-$z$ quality cut of Section~\ref{sec:qcut} removes about half of the outliers.

Figure~\ref{fig:photoz_imag_all} shows the Merian photo-$z$ performance as a function of $i$-band magnitude for the full calibration sample, Figure~\ref{fig:photoz_imag_specz} in Appendix~\ref{app:specz_perf} shows it for the spec-$z$ sample, and Table~\ref{table:performance} lists the numbers. For objects brighter than $i\sim22$ mag, the photo-$z$ precision is close to $\sigma_{\Delta z/(1+z)}\sim0.01$, the precision expected from the Merian filter design for low-redshift star-forming galaxies in the Merian target redshift range \citep{Luo:2024}.

The completeness is also high at bright magnitudes, above 90\% at $i<21$ in both samples, and decreases to 71\% in the full calibration sample and 82\% in the spec-$z$ sample at $21<i<22$. The purity for $i<22$ is 65-77\%, with slightly higher values in the spectroscopic sample.

The photo-$z$ performance degrades substantially in the faintest bin, $22<i<23$, where the precision of the full calibration sample worsens to $\sigma_{\Delta z/(1+z)}=0.079$ and the completeness falls to 28\%. The spec-$z$ sample gives better values, but this bin is also the most affected by spectroscopic incompleteness. As shown in Section~\ref{truth_table}, about 90\% of the Merian target dwarf galaxies ($8<\log(M_*/M_\odot)<9$ at $0.06<z<0.1$) are expected to be brighter than $i\sim22$ mag, and only a small fraction extend to $i\sim23$ mag. The degraded performance at the faintest magnitudes is therefore important for characterizing the full selection function, but it does not dominate the primary Merian dwarf sample.

Figure~\ref{fig:photoz_mass_all} shows the photo-$z$ performance as a function of stellar mass for the full calibration sample, and Figure~\ref{fig:photoz_mass_specz} in Appendix~\ref{app:specz_perf} shows it for the spec-$z$ sample. The best performance is obtained for galaxies in the main Merian dwarf-galaxy mass range, $8<\log(M_*/M_\odot)<9$. In this bin, the full calibration sample gives $\sigma_{\Delta z/(1+z)}=0.011$, $C=78.8\%$, and $P=80.6\%$, while the spec-$z$ sample gives $\sigma_{\Delta z/(1+z)}=0.010$, $C=89.5\%$, and $P=85.0\%$. This confirms that the Merian medium-band filter design is particularly effective for the target dwarf-galaxy population.

At lower stellar masses, $7<\log(M_*/M_\odot)<8$, the full calibration sample gives a worse precision of $\sigma_{\Delta z/(1+z)}=0.037$ and a completeness of $C=46.2\%$. The spec-$z$ sample gives a better value of $\sigma_{\Delta z/(1+z)}=0.014$ and $C=72.6\%$, suggesting that part of the apparent degradation in the full sample may be driven by uncertainties in the COSMOS 30-band photo-$z$ reference redshifts for the faintest and lowest-mass galaxies. We quantify this effect as a function of magnitude below. At higher masses, $\log(M_*/M_\odot)>9.0$, the photo-$z$ precision remains good, but the purity decreases. This is expected because the Merian target selection is optimized for low-mass star-forming galaxies, while more massive galaxies include a broader mix of SED types and redshift degeneracies.

Figure~\ref{fig:sigma_z} shows the photo-$z$ precision as a function of reference redshift for galaxies with $18<i<23$. The precision improves significantly in the Merian target redshift range, where $\rm H\alpha$ and $\rm [OIII]$ are sampled by the N708 and N540 medium-band filters. The full calibration sample reaches $\sigma_{\Delta z/(1+z)}\sim0.02$ in this redshift range, while the spec-$z$ sample reaches $\sigma_{\Delta z/(1+z)}\sim0.01$. Outside the Merian target window, the precision is generally worse. The degradation is strongest below $z\approx0.06$, where $\rm H\alpha$ and $\rm [OIII]$ fall blueward of the N708 and N540 filters. The medium bands then add no redshift information, and the spectral features of such nearby galaxies are not shifted far enough to be constrained by the broad bands. Even the relatively bright galaxies with spec-$z$'s reach only $\sigma_{\Delta z/(1+z)}\approx0.02$ at $z<0.06$, compared with $\sim$0.01 in the target range. For the full calibration sample, which is dominated at these redshifts by fainter galaxies, $\sigma_{\Delta z/(1+z)}$ rises to 0.1-0.3, because many of their photo-$z$'s are systematically too high. This behavior demonstrates that the improvement in the Merian photo-$z$ performance is directly tied to the medium-band filter design.

Figure~\ref{fig:sigma_imag} summarizes the magnitude dependence of the Merian selection performance in the target redshift range. For galaxies brighter than $i\sim22$ mag, the photo-$z$ precision is stable at $\sigma_{\Delta z/(1+z)}\sim0.01$-0.02, and the completeness and purity remain relatively high. At fainter magnitudes, the performance declines rapidly in the full calibration sample. This decline is expected because the medium-band fluxes become noisier, making the emission line flux excesses harder to distinguish from photometric scatter. To quantify this, we measure the $i-$N708 excess of galaxies in the target redshift range relative to the median color of galaxies at $0.12<z<0.35$ in the same magnitude bin, where no strong emission line falls in N708, and compare it with the formal GAaP color uncertainty. The median excess is detected at $\sim$57, 21, and 10$\sigma$ for $18<i<20$, $20<i<21$, and $21<i<22$, respectively, but only at $\sim3\sigma$ for $22<i<23$, where about half of the galaxies have an excess below $3\sigma$.

Part of the decline also comes from the reference redshifts themselves. The fraction of galaxies in the target redshift range with spec-$z$'s drops from 100\% at $18<i<20$ to 51\% at $22<i<23$, so half of the reference redshifts in the faintest bin are COSMOS 30-band photo-$z$'s. For galaxies with spec-$z$'s at $22<i<23$, the 30-band photo-$z$'s recover only 66\% of those in the target redshift range, with a purity of 70\%. This is consistent with \citet{Weaver:2022}, who find that the scatter and outlier fraction of the COSMOS2020 photo-$z$'s rise from 0.008 and 0.6\% at $17<i<22.5$ to 0.015 and 3.2\% at $22.5<i<24$. Errors in the reference redshifts therefore also lower the measured completeness and purity at the faint end. The spec-$z$ sample shows a similar trend but a less severe degradation, again reflecting the fact that spectroscopic samples preferentially include objects with higher signal-to-noise spectra and stronger emission features. At $22<i<23$, the galaxies with spec-$z$'s still have a median excess of 0.16 mag, detected at $\sim6\sigma$, compared with only 0.04 mag ($\sim1\sigma$) for galaxies with only COSMOS 30-band photo-$z$'s.

Finally, Figure~\ref{fig:sigmaz_ha} shows how the Merian photo-$z$ precision depends on $\rm H\alpha$ emission line strength. For this test, we use the $\sim$250 Merian galaxies in the COSMOS field with $i<23$ at $0.06<z<0.1$ that have DESI spectra, and take their $\rm H\alpha$ fluxes and equivalent widths from the DESI \textsc{FastSpecFit} measurements \citep{Moustakas:2023,Moustakas:2026} rather than from the best-fit \textsc{EAZY} SEDs. The precision is worse for galaxies with weak $\rm H\alpha$ emission, where the N708 flux excess is small and the redshift constraints rely more heavily on the broad-band SED shape. The precision improves substantially for galaxies with larger $\rm H\alpha$ equivalent widths and stronger $\rm H\alpha$ fluxes, reaching $\sigma_{\Delta z/(1+z)}\sim0.01$ for strong emitters. This trend confirms that the Merian photo-$z$ performance is driven by the medium-band detection of strong nebular emission lines, as intended by the survey and filter design. 

Galaxies with weak $\rm H\alpha$ emission are missed more often. Among the DESI galaxies at $0.06<z<0.1$ with $i<23$, the selection $0.06<z_{\rm phot}<0.1$ recovers 28\% of those with $\rm EW(H\alpha)<10$~\AA, 85\% at 10-20~\AA, and more than 95\% above 20~\AA. Because the equivalent width of star-forming galaxies rises toward lower stellar masses, this dependence mainly removes massive galaxies. In this spectroscopic sample the median equivalent width is 9~\AA\ above $10^{10}~M_\odot$ and 30~\AA\ at $8<\log(M_*/M_\odot)<9$, where only 1\% of the galaxies have $\rm EW(H\alpha)<10$~\AA. Quiescent dwarf galaxies are missed in the same way. The completeness as a function of magnitude, which includes the mix of galaxy types, is calibrated in Section~\ref{sec:lf_weights}.

\section{Beyond Photo-\texorpdfstring{$z$}{z} Point Estimates}
\label{sec:pz}

\begin{figure}
\includegraphics[width=\columnwidth]{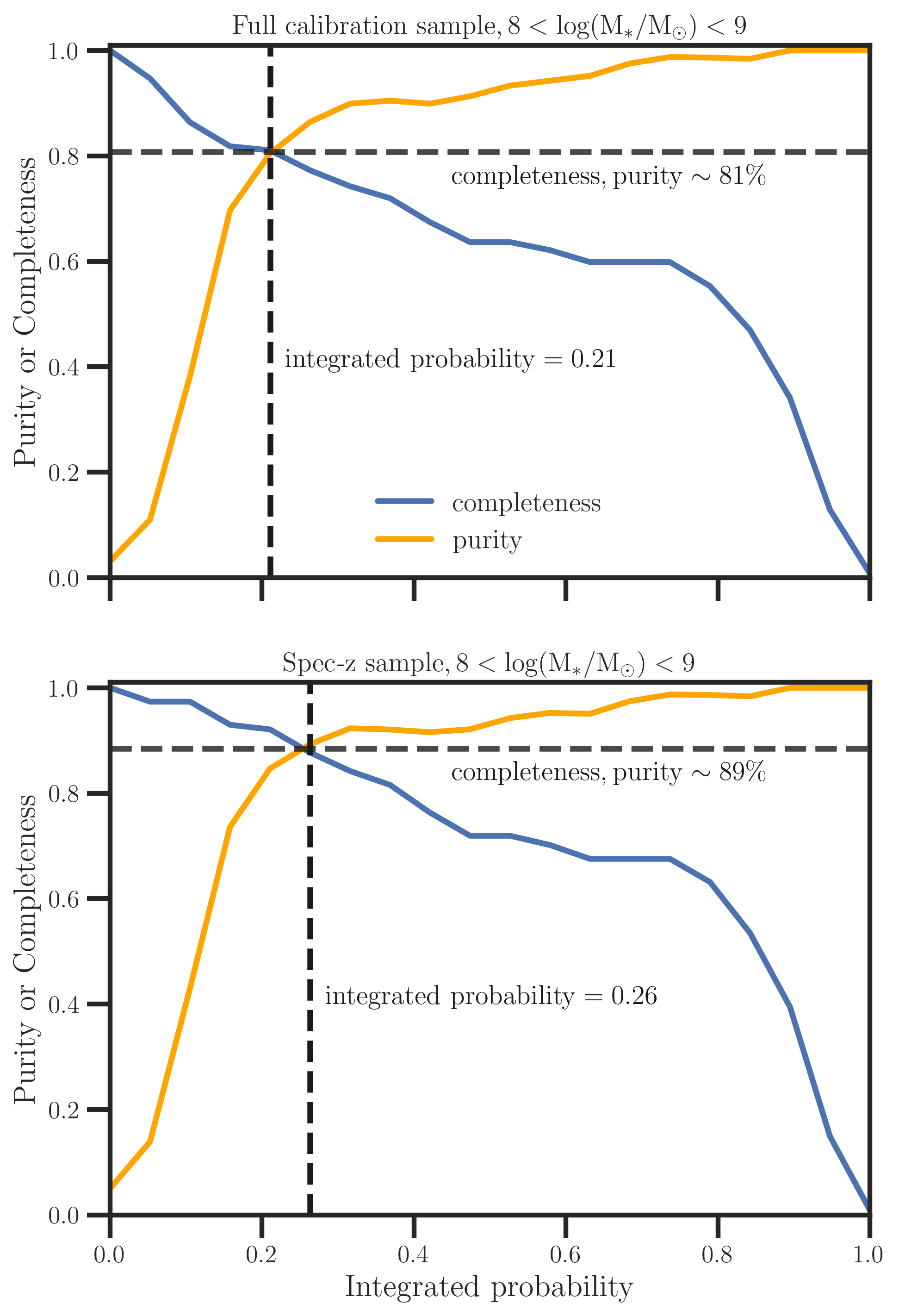}
\caption{Completeness and purity as a function of the integrated probability threshold for galaxies with $8<\log(M_*/M_\odot)<9$. The top panel shows results using the full calibration sample, while the bottom panel shows results using only galaxies with spectroscopic reference redshifts. The vertical dashed line marks the threshold at which the completeness and purity are approximately equal.}
\label{pz_performance}
\end{figure}

The photo-$z$ performance discussed so far is based on a single point estimate, $z_{\rm phot}$, defined as the median of the probability density function across the redshift grid returned by \textsc{EAZY} \citep{Brammer:2008}. However, the full redshift probability density function, hereafter $p(z)$, contains more information than any single point estimate. The example fits shown in Figure~\ref{eazy_pz} illustrate this point. In five of the six examples, the primary peak of $p(z)$ is narrow and close to the spectroscopic redshift, demonstrating that the Merian medium-band photometry provides strong redshift constraints for galaxies in the target redshift range. At the same time, some objects show secondary peaks or extended probability tails, indicating possible alternative redshift solutions. These features of the full $p(z)$ are important for assessing the reliability of individual photo-$z$ measurements and for constructing galaxy samples with well-understood selection functions.

We now explore two ways of using the full redshift PDF. First, we use the width of $p(z)$ as an object-by-object estimate of the photo-$z$ uncertainty. Second, we integrate $p(z)$ over the Merian target redshift range to define a probabilistic selection of galaxies at $0.06<z<0.1$.

\subsection{Photo-\texorpdfstring{$z$}{z} Uncertainty from the Redshift PDF}\label{sec:pz_width}

When fitting the observed fluxes with the template library, \textsc{EAZY} computes the $\chi^2$ value at each point on the redshift grid. The redshift PDF is then computed from this $\chi^2$ distribution with a flat prior in redshift, $p(z)\propto \exp[-\chi^2(z)/2]$, and normalized such that the integral over the full redshift range is unity. The median of this PDF is used as the photo-$z$ point estimate, while the width of the PDF provides a natural estimate of the photo-$z$ uncertainty.

We quantify the PDF width using the normalized 68\% interval,
\begin{equation}
    \sigma_{\rm PDF} = \frac{z_{84}-z_{16}}{1+z_{\rm phot}},
\end{equation}
where $z_{16}$ and $z_{84}$ are the 16th and 84th percentiles of the redshift PDF. A small value of $\sigma_{\rm PDF}$ indicates that the redshift PDF is narrow and that the point estimate is well constrained, while a large value indicates a broader or more ambiguous redshift solution.

Figure~\ref{eazy_width} shows the Merian photo-$z$ estimates compared to the reference redshifts, color-coded by the median $\sigma_{\rm PDF}$ in each bin. Objects along the main one-to-one relation generally have narrower PDFs, especially in the Merian target redshift range. In contrast, objects with large discrepancies between $z_{\rm phot}$ and the reference redshift tend to have broader PDFs, indicating that the redshift solution is less secure. The PDF width therefore provides useful information for identifying uncertain photo-$z$ estimates, although it does not fully capture all failure modes, especially for objects with narrow but incorrect secondary solutions.

\subsection{Integrated \texorpdfstring{$p(z)$}{p(z)}}\label{sec:pmerian}

The full redshift PDF can also be used to define a probabilistic selection of galaxies in the Merian target redshift range. Instead of selecting objects only by the point estimate $z_{\rm phot}$, we compute the integrated probability that each object lies within the target redshift range,
\begin{equation}
    P_{\rm Merian} =
    \int_{0.06}^{0.1} p(z)\,dz .
\end{equation}
This quantity can be interpreted as the probability, based on the \textsc{EAZY} PDF, that an object lies within the Merian redshift window. The Merian satellite studies of \citet{Pan:2026} and \citet{MandacaruGuerra:2026} selected galaxies in the target redshift range with $P_{\rm Merian}>0.26$. Appendix~\ref{app:pmerian} compares this selection with the fiducial sample of Section~\ref{sec:fiducial}.

The integrated probability provides a flexible alternative to a hard cut on $z_{\rm phot}$. A low threshold on $P_{\rm Merian}$ selects a more complete sample but includes more contaminants, while a high threshold produces a purer sample at the cost of lower completeness. This trade-off is especially useful for science analyses that require different balances between completeness and purity.

Figure~\ref{pz_performance} shows the completeness and purity as a function of the threshold applied to $P_{\rm Merian}$ for galaxies with $8<\log(M_*/M_\odot)<9$. As expected, the completeness decreases, and the purity increases as the threshold becomes more stringent. For the full calibration sample, the completeness and purity become approximately balanced at $P_{\rm Merian}\simeq0.21$, where both are $\sim81\%$. For the spec-$z$ sample, the corresponding threshold is $P_{\rm Merian}\simeq0.26$, where both completeness and purity are $\sim89\%$.

The integrated-$p(z)$ selection therefore provides a simple way to tune the Merian redshift selection for different science applications. In the released catalog, we provide both the photo-$z$ point estimates and the full redshift PDFs, enabling users to either adopt the default point-estimate selection or construct customized probabilistic selections based on their science requirements.

The catalog also includes existing spectroscopic redshifts for 515,220 objects, from public surveys and our own follow-up, as \texttt{z\_spec}, and a best available redshift, \texttt{z\_best}, which is the spectroscopic redshift when there is one and \texttt{z500} otherwise. Appendix~\ref{sec:dr1_specz} describes the cross-match and the spectroscopic coverage of the catalog.

\begin{figure*}
\includegraphics[width=\textwidth]{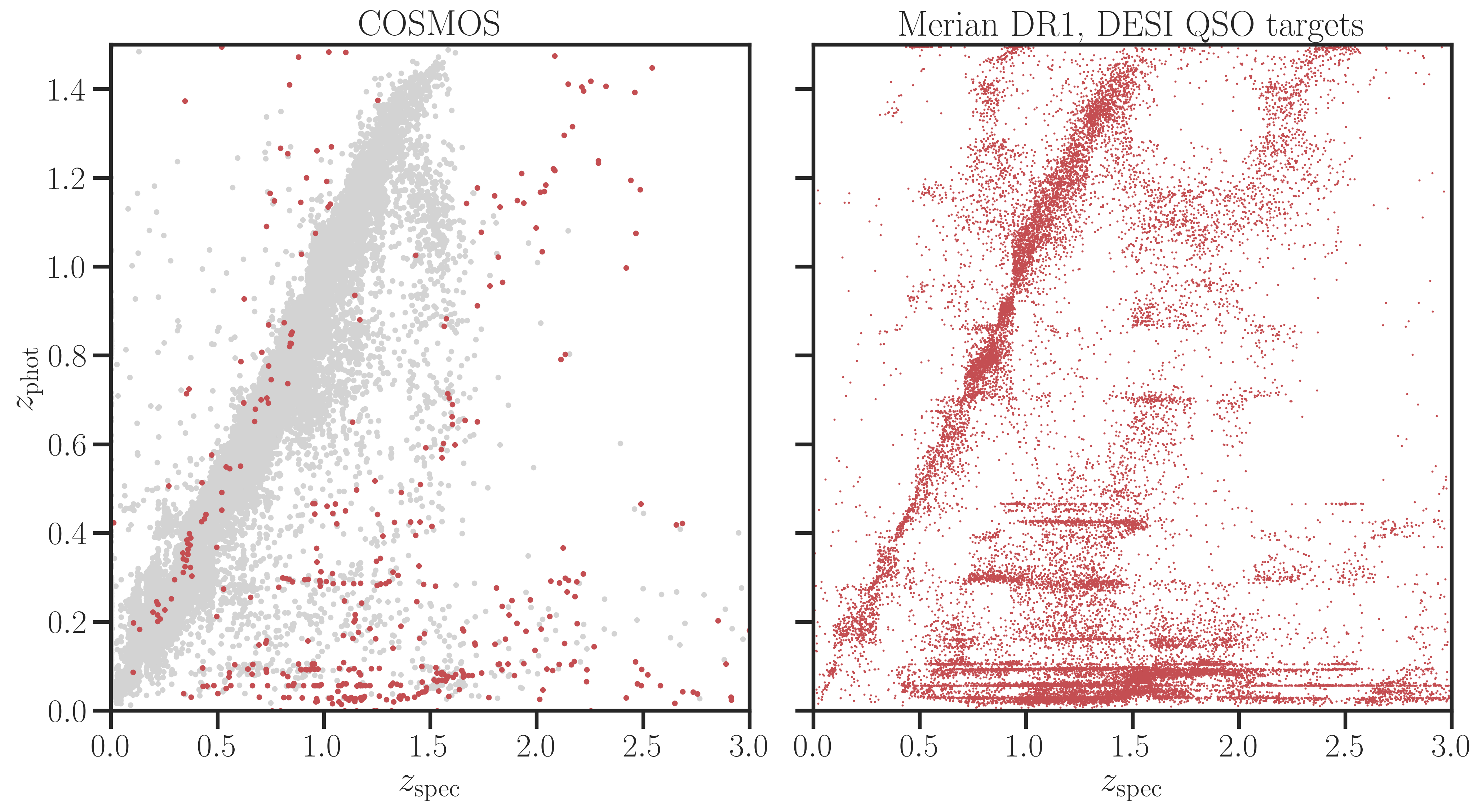}
\caption{Merian photo-$z$ versus spectroscopic redshift. The left panel shows COSMOS objects. Gray points show all objects with spectroscopic redshifts, while red points highlight objects classified as QSOs by DESI spectral fitting (\texttt{SPECTYPE = QSO}). QSOs constitute a significant fraction of the high-redshift contaminants that are assigned Merian photo-$z$'s in the target redshift range, $0.06<z_{\rm phot}<0.1$. The right panel shows objects in the Merian DR1 photo-$z$ catalog that have \texttt{DESI\_QSO\_TARGETS = 1} and DESI spectroscopic redshifts. The DESI QSO target flag efficiently identifies high-redshift QSO contaminants that can otherwise be assigned low Merian photo-$z$ values.}
\label{zphot_zspec_qso}
\end{figure*}

\begin{figure*}
\begin{center}
\includegraphics[width=2\columnwidth]{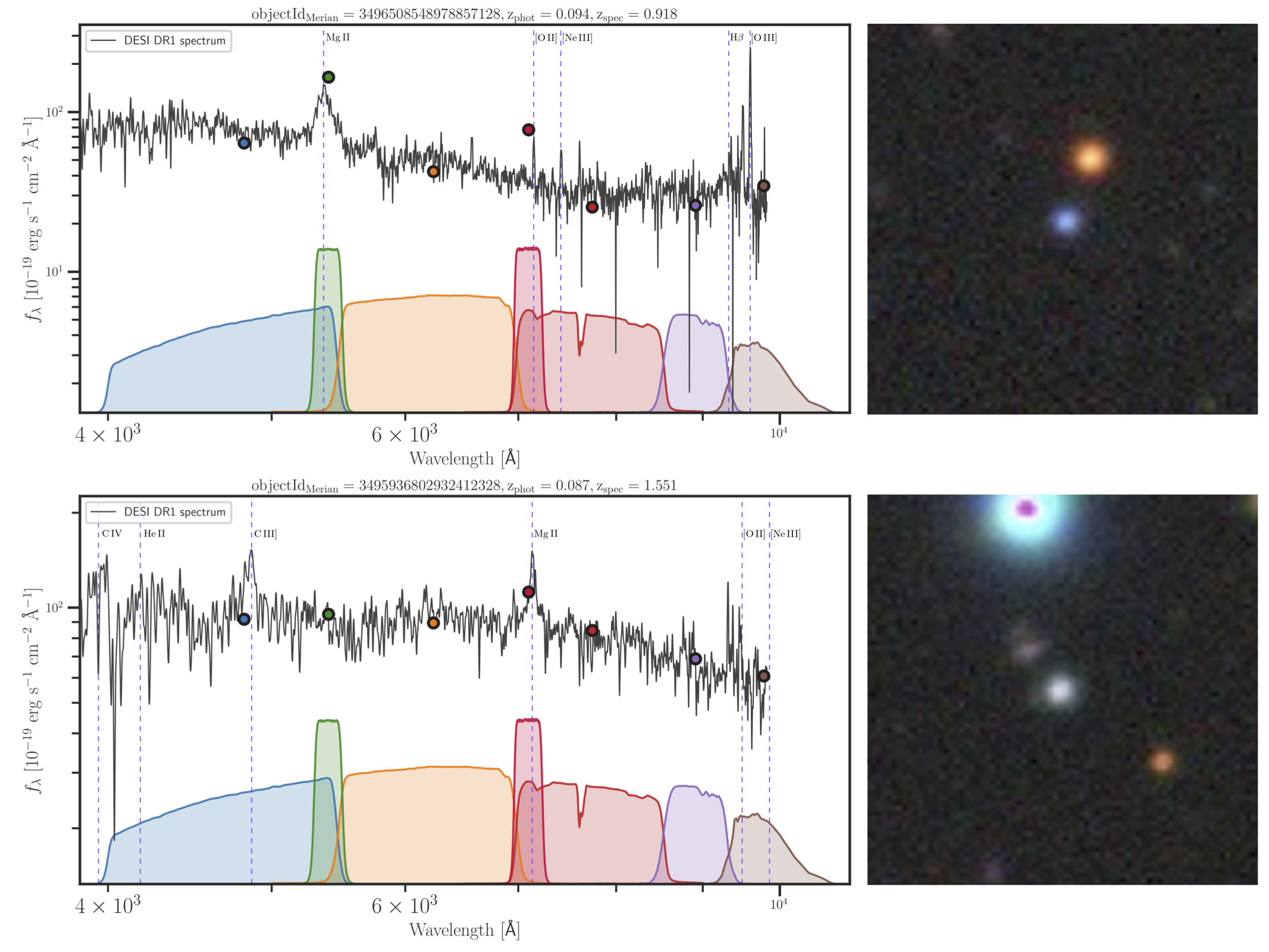}
\caption{Two examples of QSOs with Merian photo-$z$ estimates in the target redshift range but with a spectroscopic redshift  $z_{\rm spec}>0.9$. In each row, the left panel shows the DESI spectrum in black, the seven-band Merian+HSC photometry as colored points, and the Merian+HSC filter curves as shaded regions. The right panel shows the corresponding HSC color image. In both cases, a strong QSO emission line falls into one of the Merian medium bands, producing a flux excess that mimics the signal expected from low-redshift star-forming galaxies.}
\label{QSO_example}
\end{center}
\end{figure*}

\section{Quality Cuts}\label{sec:failures}

When selecting dwarf galaxies in the Merian target redshift range using the DR1 photo-$z$ catalog, the main contaminants are objects whose SEDs or photometry mimic low-redshift emission-line galaxies. In this section, we describe the quality flags and cuts provided in the catalog to identify potential contaminants. We first describe the flag for high-redshift quasars, which are an important high-redshift failure mode for the Merian photo-$z$ selection. We then describe the flag for shredded objects and the photo-$z$ quality cut based on the redshift PDF.

\subsection{Quasar Contamination}

One important source of contamination in the Merian dwarf galaxy selection is high-redshift quasars. The left panel of Figure~\ref{zphot_zspec_qso} shows the Merian photo-$z$ estimates compared to spectroscopic redshifts for COSMOS objects. Objects classified as QSOs by the DESI spectral pipeline are highlighted in red. A significant number of these QSOs have true redshifts $z_{\rm spec}\gtrsim1$ but are assigned Merian photo-$z$ values within or near the target redshift range. These objects therefore represent an important source of contamination for a photo-$z$ selected low-redshift dwarf galaxy sample. Among the 915 COSMOS objects with spectroscopic redshifts and $0.06<z_{\rm phot}<0.1$, 349 have spectroscopic redshifts outside the target range, and 63 of these contaminants (18\%) are QSOs at higher redshifts.

The physical origin of this failure mode is illustrated in Figure~\ref{QSO_example}, which shows two example QSOs with $0.06<z_{\rm phot}<0.1$ but $z_{\rm spec}>0.9$. In both cases, a strong QSO emission line, such as Mg~II, falls into one of the Merian medium-band filters. This produces a medium-band flux excess that resembles the $\rm H\alpha$ or $\rm [OIII]$ excess expected for a low-redshift star-forming dwarf galaxy. In addition, the optical broad-band SEDs of high-redshift QSOs are often blue, similar to those of low-redshift star-forming galaxies. With only the seven Merian+HSC bands, these objects can therefore have a plausible low-redshift solution in \textsc{EAZY}.

Additional information outside the Merian+HSC photometry can be used to identify many of these contaminants. QSOs are one of the main target classes of DESI, and DESI QSO target selection uses optical photometry from the DESI Legacy Imaging Surveys together with infrared photometry from WISE to efficiently identify QSO candidates \citep{Yeche:2020,Chaussidon:2023}. We therefore cross-match the Merian DR1 photo-$z$ catalog with the DESI QSO target catalog and provide a catalog flag, \texttt{DESI\_QSO\_TARGETS}, indicating whether an object satisfies the DESI QSO target selection criteria.

The right panel of Figure~\ref{zphot_zspec_qso} shows the Merian photo-$z$ estimates versus spectroscopic redshifts for objects in the Merian DR1 photo-$z$ catalog with \texttt{DESI\_QSO\_TARGETS = 1} and available DESI spectroscopic redshifts. Many of these objects lie at high spectroscopic redshift, including a population scattered into low Merian photo-$z$ values. Across the full Merian DR1 photo-$z$ catalog, 4,547 of the 86,585 objects with $0.06<z_{\rm phot}<0.1$ (5.3\%) satisfy the DESI QSO target-selection criteria. Of those with spectroscopic redshifts, 85\% lie at $z_{\rm spec}>0.9$ and only 1\% lie in the target redshift range. Of the 63 QSO contaminants in COSMOS, the flag identifies 41 (65\%), and it flags none of the 566 galaxies in the target range. The \texttt{DESI\_QSO\_TARGETS} flag therefore provides an efficient way to identify potential high-redshift QSO contamination in the Merian dwarf galaxy selection.

We emphasize that \texttt{DESI\_QSO\_TARGETS} is an imaging-based target-selection flag, not a spectroscopic confirmation flag. It identifies objects that satisfy the DESI QSO targeting criteria based on Legacy Surveys and WISE photometry, regardless of whether they were observed by DESI or successfully assigned a spectroscopic redshift. We therefore recommend using this flag as an efficient but incomplete indicator of possible QSO contamination when constructing clean low-redshift dwarf-galaxy samples from the Merian DR1 photo-$z$ catalog.

\begin{figure*}
\begin{center}
\includegraphics[width=2\columnwidth]{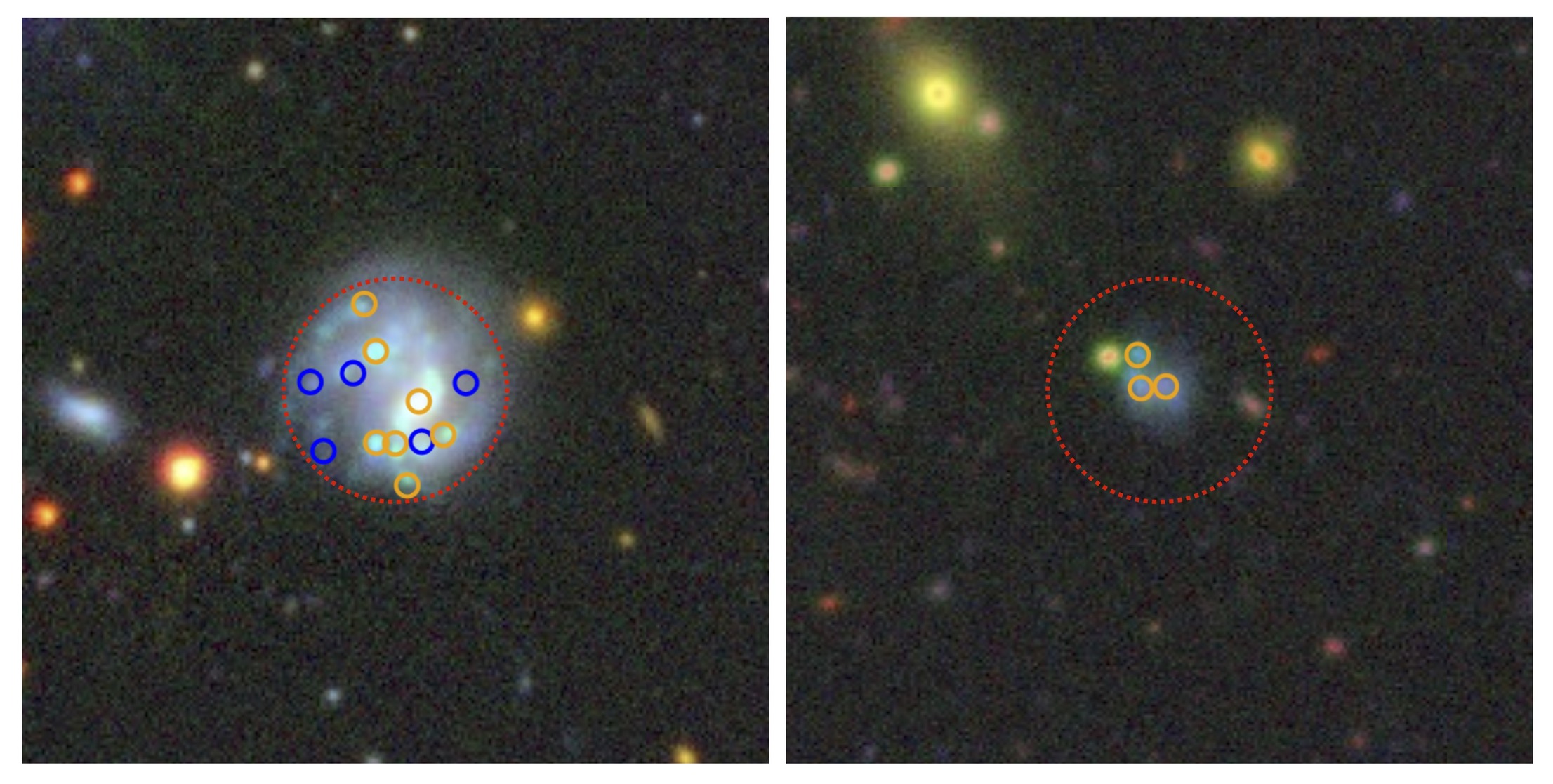}
\caption{Two examples of shredded galaxies, a bright star-forming galaxy at $z=0.074$ (left) and a dwarf galaxy at $z_{\rm phot}=0.091$ (right). Circles mark the members of each candidate group (Appendix~\ref{app:shreds_groups}) with a shred probability above 0.6. Orange circles are candidate low-redshift galaxies, selected by redshift before any shred flag is applied, and blue circles are neighbors from the deeper photometric sample. The brightest member of each group is the parent galaxy, and the other circled objects are its fragments. The red dashed circles indicate the region around the parent galaxy. The fragments are substructure within the parent galaxy rather than distinct galaxies, and the orange ones can contaminate the Merian dwarf-galaxy sample. The color images are from the Merian viewer (\url{https://meriansurvey.github.io/viewer.html}) and combine the HSC $g$ and $z$ bands with the Merian N708 band. Each panel is about 1 arcmin on a side.}
\label{shredding_example}
\end{center}
\end{figure*}

\subsection{Shredded Objects}

Another important source of contamination in the Merian dwarf galaxy selection comes from shredded objects. These are spurious catalog entries produced when the deblender separates substructure within a bright extended galaxy, such as spiral arms, star-forming clumps, or HII regions, into multiple individual sources. Since these regions can be blue and have strong emission line flux excesses, they may be assigned Merian photo-$z$ estimates within the target redshift range and be incorrectly selected as low-mass galaxies. This failure mode is most common around bright, nearby galaxies with complex morphology.

Figure~\ref{shredding_example} shows examples of this failure mode. In these cases, multiple photometric detections are associated with a single galaxy, even a dwarf. Some of these detections correspond to real substructure within the galaxy rather than to separate galaxies. These objects are difficult to remove using photo-$z$ information alone, because their colors and medium-band flux excesses can resemble those of genuine low-redshift star-forming dwarf galaxies.

We identify shredded objects with a random forest classifier \citep{Breiman:2001} applied to groups of nearby detections with similar colors around each candidate low-redshift galaxy. The classifier is trained on 15,224 labeled objects in 5,199 candidate groups. It uses the deblending properties of each object and of its group, the magnitude and color of the object, and its distance and magnitude difference from the brightest member of the group. In five-fold cross-validation, the classifier reaches an average precision of 90.2\%. At a probability threshold of 0.6, 83.0\% of the flagged objects are visually identified shreds, and 82.7\% of the visually identified shreds are flagged. Appendix~\ref{app:shreds} describes the group construction, the training sample, the classifier, and its performance.

We then correct the photometry of each group as a whole. The brightest member of a group is taken to be the parent galaxy, and the other members with a shred probability above 0.6 are taken to be its fragments. We remove the fragments and add their $g$, $r$, and $i$ cModel fluxes to the parent, so that the parent recovers the light that the deblender assigned to its substructure. Among the objects in the Merian DR1 photo-$z$ catalog, 12,642 are identified as fragments and 10,461 as parents. The fraction of fragments among the candidate low-redshift galaxies decreases with photo-$z$, from 11\% at $0.06<z_{\rm phot}<0.07$ to 6-8\% at $0.07<z_{\rm phot}<0.1$, consistent with nearby galaxies being larger on the sky and more easily shredded.

The catalog provides the shred probability (\texttt{rf\_prob\_shreds}), the role of each object in its group (\texttt{shreds\_type}), and the corrected fluxes and absolute magnitudes (Appendix~\ref{app:shreds_fix}). To construct a clean dwarf-galaxy sample, users should remove the fragments (\texttt{shreds\_type = 1}) and use the corrected quantities for the parents. We do not recommend a cut on the shred probability alone, because the parent galaxy of a shredded group usually has a high shred probability as well and would be removed together with its fragments.

Shredding has a noticeable effect on dwarf-galaxy statistics. Without this shred treatment, fragments would make up 7.1\% of the weighted galaxy counts in the luminosity-function sample of Section~\ref{sec:LF}, and the luminosity function would be 8-16\% higher between $M_r=-15.5$ and $-18.8$ (Appendix~\ref{app:shreds_lf}).

\begin{figure*}
\includegraphics[width=2\columnwidth]{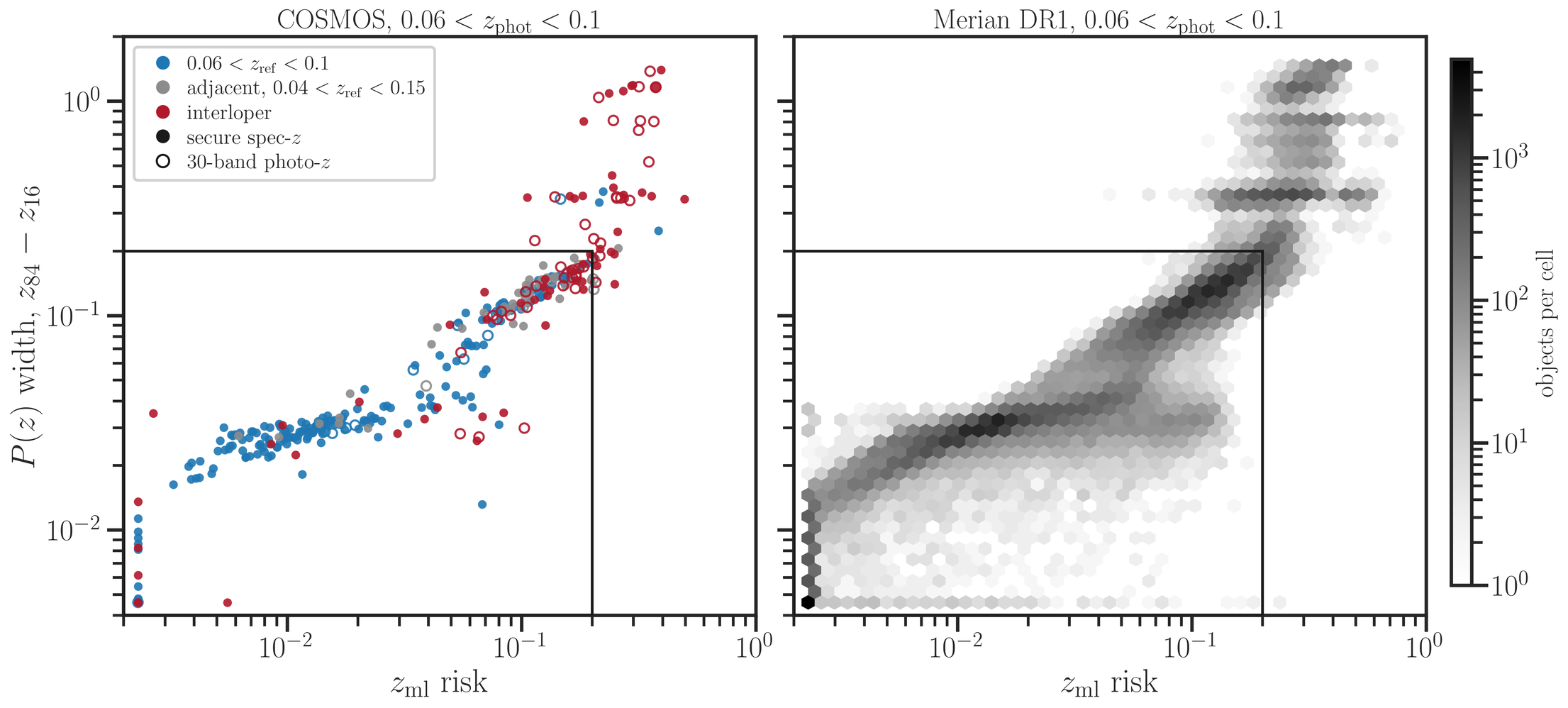}
\caption{Comparison between the photo-$z$ risk parameter $R$ and the 68\% width of the redshift PDF for objects with $0.06<z_{\rm phot}<0.1$. The left panel shows the full COSMOS calibration sample, colored by the reference redshift. Blue points lie in the target range, $0.06<z<0.1$, gray points lie at $0.04<z<0.15$ outside this range, and red points are interlopers at other redshifts. Filled and open circles mark secure spectroscopic and COSMOS 30-band photo-$z$ reference redshifts, respectively. The right panel shows the density of Merian DR1 objects. The box marks the quality cut, a risk parameter $R<0.2$ and a 68\% PDF width $z_{84}-z_{16}<0.2$.}
\label{fig:qcut_plane}
\end{figure*}

\subsection{Photo-\texorpdfstring{$z$}{z} Quality Cut}\label{sec:qcut}

\begin{figure*}
\includegraphics[width=2\columnwidth]{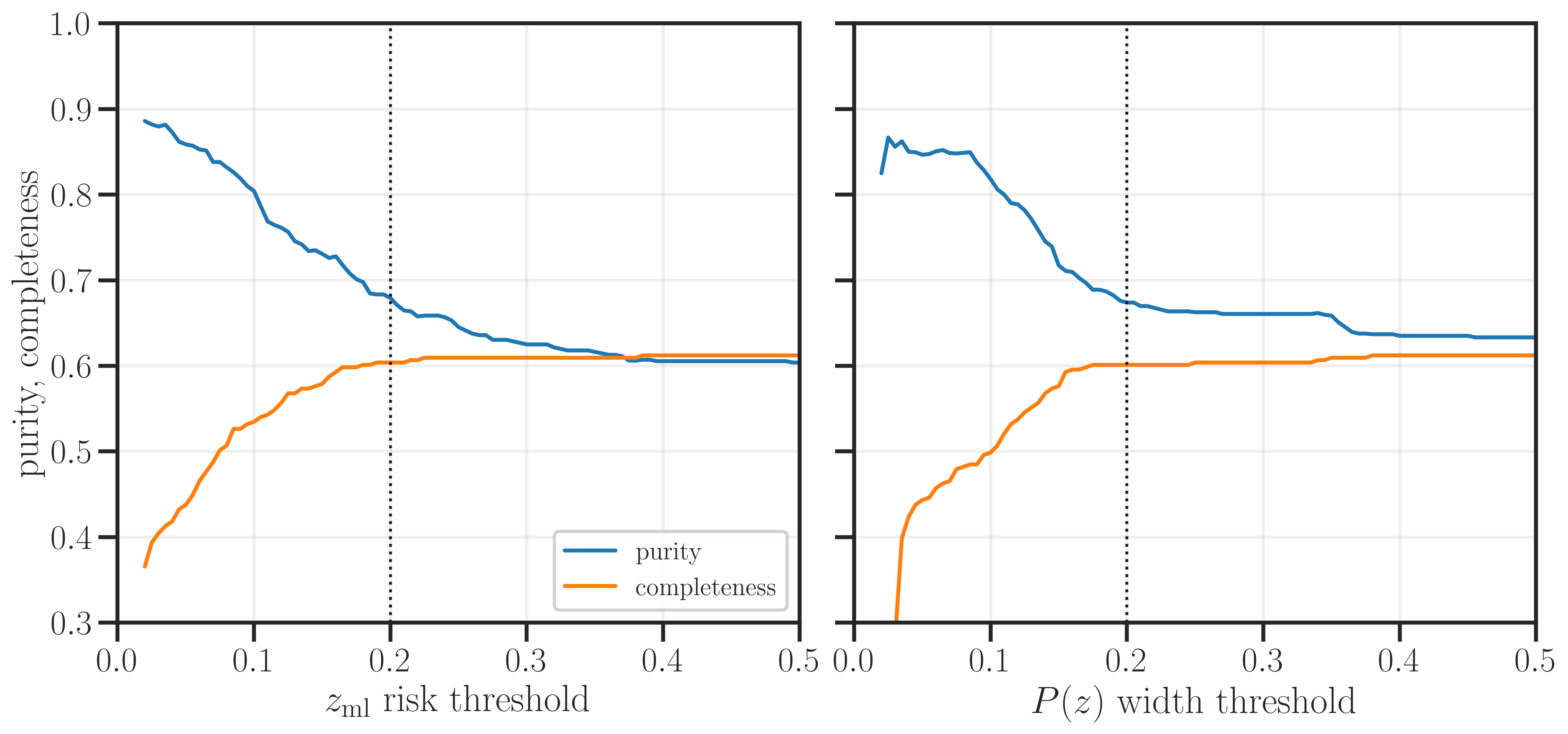}
\caption{Purity (blue) and completeness (orange) of the selection $0.06<z_{\rm phot}<0.1$ in the full COSMOS calibration sample, as a function of the threshold on the photo-$z$ risk parameter (left) and the 68\% width of the redshift PDF (right), each applied alone. Dotted lines mark the adopted threshold of 0.2.}
\label{fig:qcut_cp}
\end{figure*}

A selection based on $z_{\rm phot}$ alone also includes objects whose redshift PDFs are broad or have several peaks, and interlopers at other redshifts are common among them (Figure~\ref{eazy_width}). We therefore define a simple photo-$z$ quality cut based on two quantities derived from the PDF. The first is the 68\% width of the PDF, $z_{84}-z_{16}$, which we do not normalize by $1+z_{\rm phot}$ as in $\sigma_{\rm PDF}$ (Section~\ref{sec:pz_width}). Since all objects in this selection have $0.06<z_{\rm phot}<0.1$, applying the $1+z_{\rm phot}$ normalization makes very little difference for this task. The second is the risk parameter of \citet{Tanaka:2018}, the expected loss of the redshift at which the PDF peaks, $z_{\rm ml}$,
\begin{equation}
    R = \int p(z) \left[1-\frac{1}{1+(\delta z/\gamma)^2}\right] dz , \quad \delta z=\frac{z_{\rm ml}-z}{1+z} ,
\end{equation}
with $\gamma=0.15$. A small $R$ means that most of the probability lies close to $z_{\rm ml}$. The catalog provides both quantities for every object, with the risk parameter given as \texttt{z\_ml\_risk}.

Figure~\ref{fig:qcut_plane} shows the objects with $0.06<z_{\rm phot}<0.1$ in the plane of these two quantities. In the full calibration sample, the galaxies with reference redshifts in the target range concentrate at small risk and narrow PDFs, with median values of $R=0.014$ and $z_{84}-z_{16}=0.031$. The interlopers have median values of 0.17 and 0.16. We adopt the quality cut $R<0.2$ and $z_{84}-z_{16}<0.2$, shown as the box in Figure~\ref{fig:qcut_plane}. It removes 54 of the 366 selected objects in the full calibration sample. Of these, 46 are interlopers, 4 lie near the target range at $0.04<z<0.15$, and only 4 lie in it. In Merian DR1, the same cut removes 14.8\% of the 86,585 objects with $0.06<z_{\rm phot}<0.1$.

Figure~\ref{fig:qcut_cp} shows how the completeness and purity of the selection change with the threshold on each quantity. Without the quality cut, the full calibration sample has $C=61.2\%$ and $P=60.4\%$ (Section~\ref{sec:performance}). Lowering the threshold on either quantity to 0.2 raises the purity to 67.9\% for the risk parameter and to 67.4\% for the PDF width, while the completeness stays above 60\%. Tighter thresholds start to remove galaxies in the target range, and the completeness falls quickly. With both thresholds at 0.2, the purity reaches 69.6\% at a completeness of 60.1\%. For the spec-$z$ sample, the same cut changes the completeness from 78.2\% to 77.1\% and the purity from 68.6\% to 74.8\%. We adopt 0.2 for both thresholds because it is the tightest value that leaves the completeness at its level without the cut. Users who need a purer sample can tighten the cut at the cost of completeness. With both thresholds at 0.15, for example, the purity of the full calibration sample rises to 74.6\% at a completeness of 57.1\%. The interlopers that remain after the cut, 18\% of the selection, have narrow PDFs at the wrong redshift and cannot be identified in this way, as noted in Section~\ref{sec:pz_width}. The luminosity function of Section~\ref{sec:LF} uses this cut for the galaxies without spectroscopic redshifts. The quality cut and the integrated-probability selection of Section~\ref{sec:pmerian} trade completeness for purity along the same curve. A threshold of $P_{\rm Merian}>0.26$ gives $C=59.8\%$ and $P=68.8\%$ in the full calibration sample, nearly identical to the quality cut.

\subsection{Fiducial Dwarf Galaxy Sample}\label{sec:fiducial}

We combine the cuts of this section into a fiducial sample of galaxies in the Merian target redshift range. The sample covers the 208.8 deg$^2$ area where the N708 and N540 effective exposure times (\texttt{teff\_N708} and \texttt{teff\_N540}) reach at least half of their nominal values, 1200 s and 1800 s, and it excludes DESI QSO targets (\texttt{DESI\_QSO\_TARGETS = 1}) and shred fragments (\texttt{shreds\_type = 1}). A galaxy with a spectroscopic redshift enters the sample if $0.06<z_{\rm spec}<0.1$. A galaxy without one enters if $0.06<z_{\rm phot}<0.1$ (\texttt{z500}) and it passes the quality cut of Section~\ref{sec:qcut}. The cut requires a risk parameter $R<0.2$ and a 68\% PDF width $z_{84}-z_{16}<0.2$, where a small $R$ means that most of the probability lies close to the peak of the PDF. In Merian DR1, the fiducial sample contains 54,367 galaxies, 14,335 with spectroscopic redshifts and 40,032 with photo-$z$'s only. About 41,000 of them, three quarters of the sample, have $\log(M_*/M_\odot)<9$. We use this sample for the luminosity function in Section~\ref{sec:LF}. Selecting galaxies with $P_{\rm Merian}>0.26$ (Section~\ref{sec:pmerian}), as earlier Merian studies did \citep{Pan:2026, MandacaruGuerra:2026}, gives nearly the same galaxies, completeness, purity, and luminosity function (Appendix~\ref{app:pmerian}).

\section{Merian Luminosity Function}\label{sec:LF}

As a first science application of the Merian DR1 photo-$z$ catalog, we measure the $r$-band luminosity function of galaxies in the Merian target redshift range. The purpose of this measurement is twofold. It calibrates the completeness and purity of the photo-$z$ selection as functions of magnitude (Section~\ref{sec:lf_weights}), which any statistical use of the catalog needs, and it tests the resulting galaxy number densities against existing deep photometric and wide area spectroscopic measurements.

\subsection{Completeness and Purity Weights}\label{sec:lf_weights}

We measure the luminosity function from the fiducial sample of Section~\ref{sec:fiducial}, with the shred-corrected fluxes of the parent galaxies (Section~\ref{sec:failures}). Its 208.8 deg$^2$ area contains the COSMOS calibration field (Appendix~\ref{app:lf_weights}).

Galaxies with spectroscopic redshifts have $w_i=1$. For galaxies selected by their photo-$z$'s, the weight accounts for both incompleteness and contamination in the photo-$z$ selection. Using the COSMOS calibration sample as the reference truth table, we estimate the completeness, $C$, as the fraction of true galaxies in the redshift range that are selected by the photometric criteria of Section~\ref{sec:fiducial}, and the purity, $P$, as the fraction of selected galaxies that are truly in the redshift range. Both are measured as functions of $i$-band magnitude. We weight these galaxies by
\begin{equation}
    w_i = \frac{P}{C}.
\end{equation}
This correction converts the observed number of photo-$z$ selected galaxies into an estimate of the underlying number of galaxies in the redshift shell. Spectroscopic redshifts exist for only a small and largely targeted fraction of the faint candidates, so the purity of the galaxies without spectra remains close to the COSMOS value (Appendix~\ref{app:lf_weights}).

\begin{figure}
\includegraphics[width=\columnwidth]{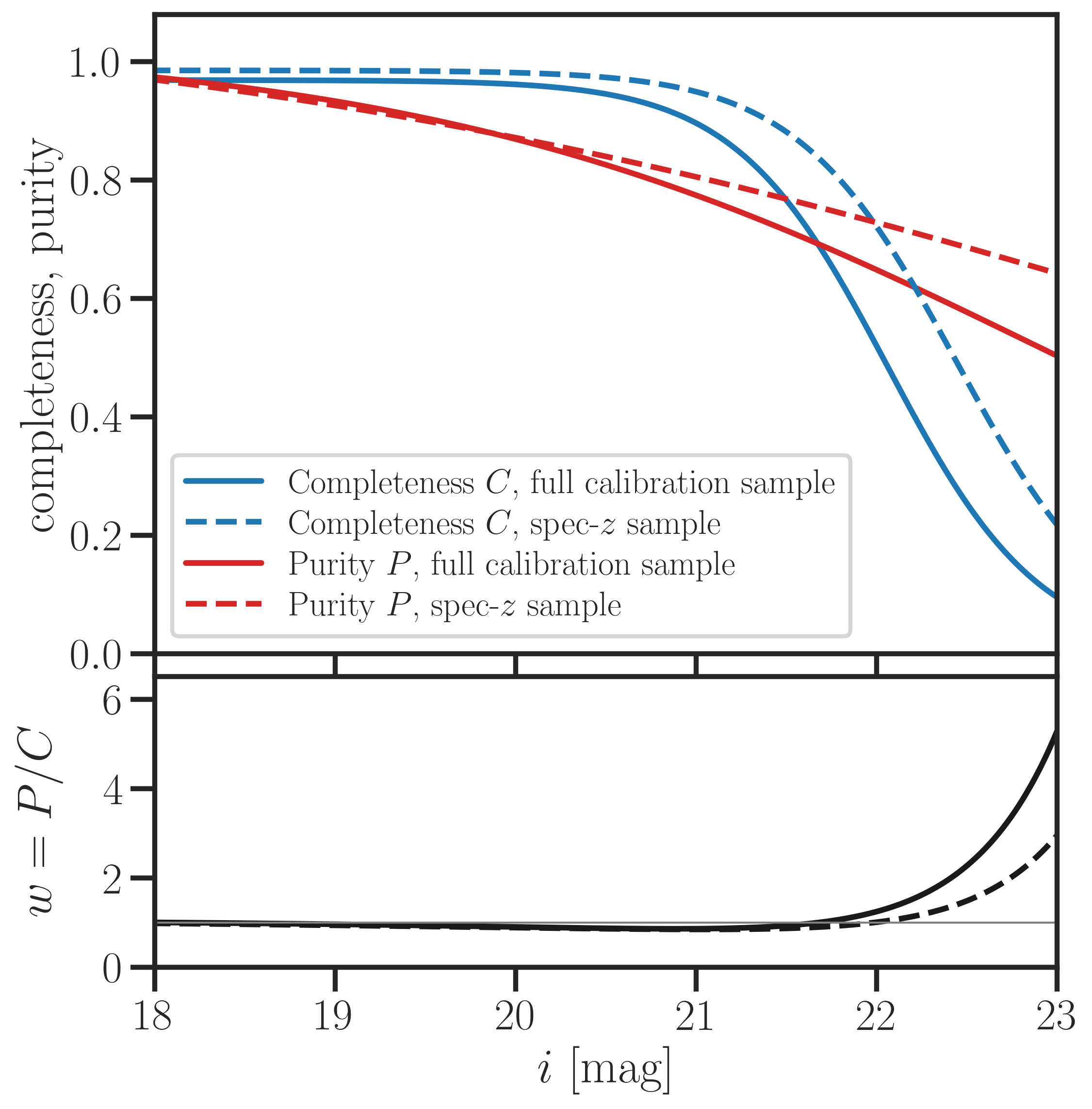}
\caption{Completeness (blue) and purity (red) of the photometric selection given in Section~\ref{sec:LF} in the COSMOS calibration sample, as a function of the shred-corrected $i$-band cModel magnitude. The curves show logistic fits to the completeness and purity measured in 0.4-mag bins. Solid curves use the reference redshifts of all calibration galaxies as the truth and give the luminosity-function weights. Dashed curves are measured from the calibration galaxies with secure spectroscopic redshifts alone. The lower panel shows the resulting weight $w=P/C$.}
\label{fig:lf_pc_calib}
\end{figure}

To measure the completeness and purity of this selection as functions of magnitude, we use COSMOS2020 galaxies in the area with clean photometry (\texttt{FLAG\_COMBINED = 0}) that are classified as galaxies in the ACS imaging, are matched to the Merian DR1 photo-$z$ catalog with $i<23$ mag, and are not DESI QSO targets. Their reference redshifts (Section~\ref{calibration}) serve as the truth. In bins of 0.4 mag in the shred-corrected $i$-band cModel magnitude between $i=18$ and 23, we measure the completeness $C$, the fraction of the 348 calibration galaxies with reference redshifts in the target range, regardless of stellar mass, that pass the photometric selection, and the purity $P$, the fraction of the 291 calibration galaxies that pass the photometric selection whose reference redshifts lie in the target range. Figure~\ref{fig:lf_pc_calib} shows both quantities. We fit each with a logistic function, $A/\{1+\exp[(i-i_0)/\Delta]\}$, which gives $(A, i_0, \Delta)=(0.969, 22.06, 0.42)$ for $C$ and $(1.031, 22.91, 1.74)$ for $P$, with $P$ capped at unity. The calibration bins start at $i=18$, and the fits are extrapolated to brighter magnitudes. Figure~\ref{fig:lf_pc_calib} also shows the completeness and purity measured from the calibration galaxies with secure spectroscopic redshifts alone. This subsample gives a higher completeness at $i>21$ and smaller weights at $i>22$. Table~\ref{table:lf_pc} lists the fitted completeness, purity, and weight of both samples in steps of 0.25 mag.

\begin{table}
\centering
\caption{Completeness, purity, and weight of the photometric selection of Section~\ref{sec:LF}, evaluated from the logistic fits of Figure~\ref{fig:lf_pc_calib} at the shred-corrected $i$-band cModel magnitude $i$. The subscript ``all'' refers to all galaxies in the COSMOS calibration sample, with their reference redshifts as the truth, and ``spec'' refers to calibration galaxies with secure spectroscopic redshifts. The weight is $w=P/C$, and $w_{\rm all}$ is the weight used for the luminosity function.}
\label{table:lf_pc}
\begin{tabular}{ccccccc}
\hline
$i$ & $C_{\rm all}$ & $P_{\rm all}$ & $C_{\rm spec}$ & $P_{\rm spec}$ & $w_{\rm all}$ & $w_{\rm spec}$ \\
\hline
18.00 & 0.97 & 0.97 & 0.99 & 0.97 & 1.00 & 0.98 \\
18.25 & 0.97 & 0.97 & 0.99 & 0.96 & 1.00 & 0.97 \\
18.50 & 0.97 & 0.96 & 0.99 & 0.95 & 0.99 & 0.96 \\
18.75 & 0.97 & 0.95 & 0.99 & 0.94 & 0.98 & 0.95 \\
19.00 & 0.97 & 0.93 & 0.98 & 0.93 & 0.96 & 0.94 \\
19.25 & 0.97 & 0.92 & 0.98 & 0.91 & 0.95 & 0.93 \\
19.50 & 0.97 & 0.90 & 0.98 & 0.90 & 0.94 & 0.91 \\
19.75 & 0.96 & 0.89 & 0.98 & 0.89 & 0.92 & 0.90 \\
20.00 & 0.96 & 0.87 & 0.98 & 0.87 & 0.90 & 0.89 \\
20.25 & 0.96 & 0.85 & 0.98 & 0.86 & 0.89 & 0.87 \\
20.50 & 0.95 & 0.83 & 0.97 & 0.84 & 0.87 & 0.86 \\
20.75 & 0.93 & 0.80 & 0.96 & 0.82 & 0.86 & 0.85 \\
21.00 & 0.90 & 0.77 & 0.95 & 0.81 & 0.86 & 0.85 \\
21.25 & 0.84 & 0.75 & 0.92 & 0.79 & 0.88 & 0.85 \\
21.50 & 0.77 & 0.71 & 0.88 & 0.77 & 0.93 & 0.87 \\
21.75 & 0.65 & 0.68 & 0.82 & 0.75 & 1.04 & 0.92 \\
22.00 & 0.52 & 0.65 & 0.72 & 0.73 & 1.25 & 1.01 \\
22.25 & 0.38 & 0.61 & 0.60 & 0.71 & 1.62 & 1.18 \\
22.50 & 0.25 & 0.58 & 0.46 & 0.69 & 2.28 & 1.49 \\
22.75 & 0.16 & 0.54 & 0.33 & 0.66 & 3.40 & 2.03 \\
23.00 & 0.09 & 0.50 & 0.22 & 0.64 & 5.30 & 2.96 \\
\hline
\end{tabular}
\end{table}

\subsection{Luminosity Function}\label{sec:lf_measure}

We use the best available redshift, $z_{\rm best}$, defined in Appendix~\ref{sec:dr1_specz}, to compute luminosities and absolute magnitudes. For objects with reliable spectroscopic redshifts, $z_{\rm best}$ is set to the spectroscopic redshift. Otherwise, it is set to the Merian photo-$z$ estimate. Because existing spectroscopic redshifts are concentrated among bright galaxies with $i\lesssim20$ mag, the use of spectroscopic redshifts primarily improves the luminosity estimates at the bright end. In the luminosity-function sample, 90\% of the galaxies brighter than $M_r=-19.5$ have spectroscopic redshifts, compared with 12\% at $-18.5<M_r<-15.5$. At fainter magnitudes, including the dwarf-galaxy regime targeted by Merian, the luminosity function is therefore largely based on the Merian photo-$z$ estimates.

We compute the absolute magnitude $M_r$ from the shred-corrected $r$-band cModel magnitude and the distance modulus at $z_{\rm best}$, without $K$-corrections. We correct the $r$-band magnitudes for Galactic extinction with $A_r=2.285\,E(B-V)$, using the reddening map of \citet{Schlegel:1998} and the extinction coefficient of \citet{Schlafly:2011}. The completeness and purity weights are evaluated at the $i$-band magnitudes before this correction, as in the COSMOS calibration. Because the redshift range is narrow, we compute a volume-averaged luminosity function in this redshift shell,
\begin{equation}
    \Phi(M_r) =
    \frac{1}{\Delta M_r V_{\rm shell}}
    \sum_i w_i ,
\end{equation}
where $\Delta M_r=0.4$ mag is the magnitude-bin width, $V_{\rm shell}$ is the comoving volume of the 208.8 deg$^2$ area between $z=0.06$ and $z=0.1$, and $w_i$ is the weight of each galaxy (Section~\ref{sec:lf_weights}). This volume is $(107.5~{\rm Mpc})^3$, or $1.2\times10^{6}$ Mpc$^3$. We estimate the uncertainties with a jackknife over 47 sky regions defined by HEALPix pixels with $N_{\rm side}=16$ \citep{Gorski:2005}.

To show what the photo-$z$'s alone provide, we also measure the luminosity function without any spectroscopic information. In this version, every galaxy is selected by $0.06<z_{\rm phot}<0.1$ and the quality cut, its absolute magnitude is computed at $z_{\rm phot}$, and it is weighted by $P/C$.

\begin{figure*}
\includegraphics[width=\textwidth]{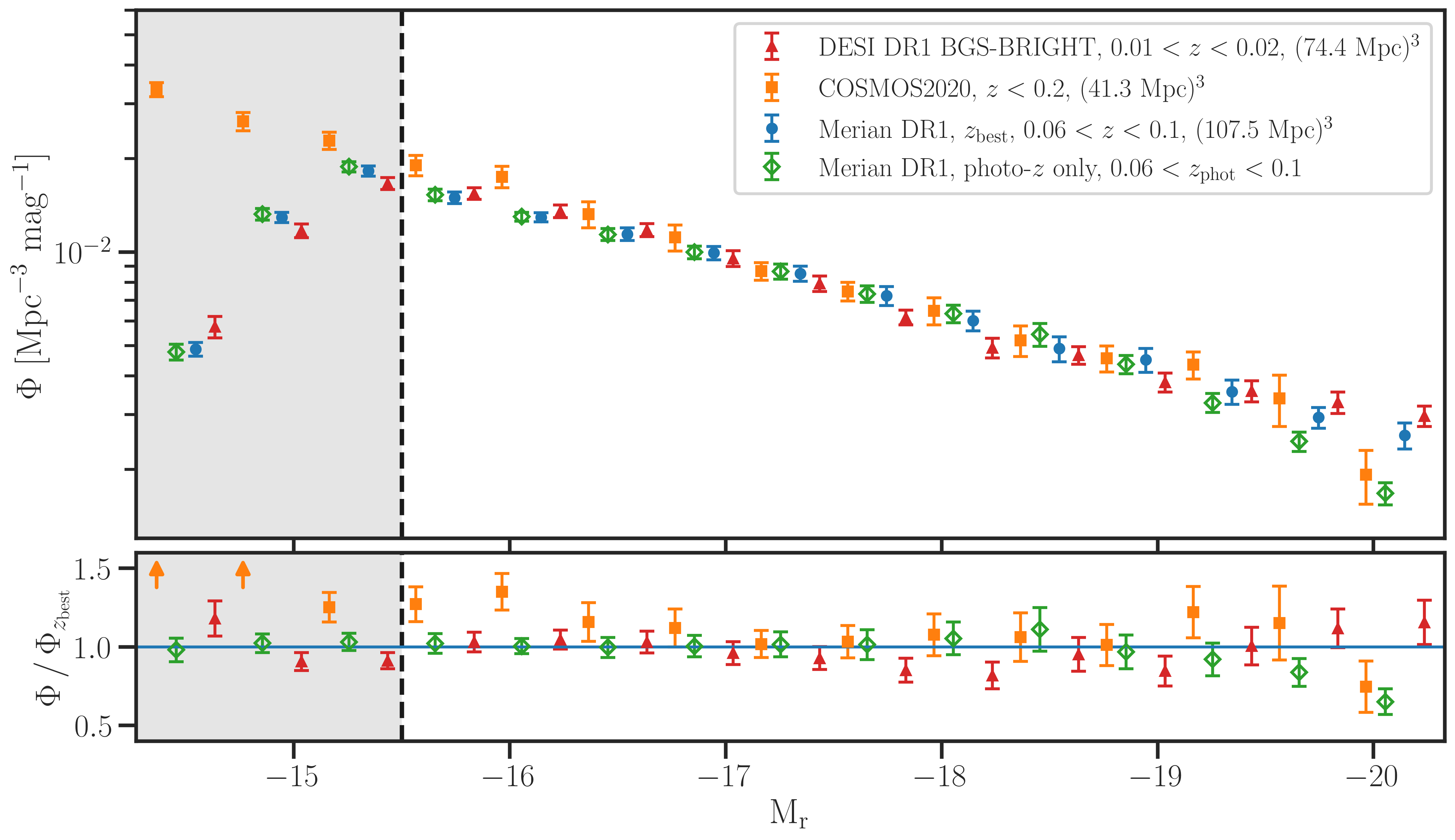}
\caption{$r$-band luminosity function of Merian DR1 at $0.06<z<0.1$. Blue circles show the measurement with $z_{\rm best}$, in which galaxies with spectroscopic redshifts have unit weight while other galaxies are weighted by $P/C$. Green open diamonds show measurements with photo-$z$'s alone. Here, every galaxy is selected by the photometric criteria and weighted by $P/C$. Red triangles show DESI DR1 BGS-BRIGHT at $0.01<z<0.02$, and orange squares show COSMOS2020 at $z<0.2$. Error bars show jackknife uncertainties. The volumes in the legend are expressed as equivalent cubic side lengths, and the points are offset horizontally for clarity. The lower panel shows each luminosity function divided by the Merian $z_{\rm best}$ measurement, with arrows marking values above the plotted range. The gray shaded region marks the faint-magnitude regime where the Merian measurement is strongly affected by the apparent-magnitude limit $i\sim23$.}
\label{fig:lf_rband}
\end{figure*}

Figure~\ref{fig:lf_rband} shows the Merian DR1 $r$-band luminosity function, compared with measurements from DESI DR1 BGS-BRIGHT and COSMOS2020. These comparison samples illustrate the different trade-offs between depth and survey volume. DESI BGS-BRIGHT is a magnitude-limited spectroscopic sample with $r<19.5$ mag \citep{Hahn:2023}. We use the BGS-BRIGHT large-scale-structure catalogs of DESI DR1 \citep{DESI:2024ii, Ross:2025, DESI:2026} with their completeness weights, and we restrict the comparison to $0.01<z<0.02$ in order to reach luminosities comparable to the Merian dwarf-galaxy sample. The lower limit is the minimum redshift of these catalogs. Despite this very low redshift range, the wide DESI DR1 footprint of 7473 deg$^2$ still corresponds to a substantial volume, $(74.4~{\rm Mpc})^3$. COSMOS2020, in contrast, covers a much smaller area of 1.27 deg$^2$, but is much deeper, reaching $r\sim27$ mag \citep{Weaver:2022}. We therefore measure the COSMOS2020 luminosity function over $z<0.2$, a volume of $(41.3~{\rm Mpc})^3$, using the reference redshifts (Section~\ref{calibration}) and the HSC $r$-band magnitudes. All three luminosity functions are corrected for Galactic extinction, and none includes $K$-corrections.

Over the magnitude range where the Merian sample is well constrained, the corrected Merian luminosity function agrees well with both comparison samples. The ratio of the DESI BGS-BRIGHT to the Merian $z_{\rm best}$ luminosity function is between 0.96 and 1.05 at $-17.1<M_r<-15.5$, and between 0.82 and 1.16 at all brighter magnitudes shown. COSMOS2020 agrees with Merian within 8\% at $-19.1<M_r<-17.1$, but is 12-35\% higher at $-17.1<M_r<-15.5$. Because DESI agrees with Merian at these faint magnitudes, this excess more likely reflects cosmic variance in the small COSMOS2020 volume, together with the larger effect of the missing $K$-corrections over its wider redshift range, than an incompleteness in Merian. In linear theory with a galaxy bias of unity, the expected rms density fluctuation is 25\% for the COSMOS2020 volume, 12\% for the Merian DR1 area, and 24\% for the DESI BGS-BRIGHT volume at $0.01<z<0.02$, whose shallow depth offsets its large area. The Merian photo-$z$ selection, after the completeness and purity correction of Section~\ref{sec:lf_weights} (Table~\ref{table:lf_pc}), therefore recovers the galaxy number density over the luminosity range probed by the DR1 sample.

The luminosity function measured with photo-$z$'s alone agrees with the $z_{\rm best}$ measurement within 11\% at $M_r>-19.1$, which shows that the Merian photo-$z$'s by themselves recover the galaxy number density in the dwarf-galaxy regime. At brighter magnitudes, it falls below the $z_{\rm best}$ measurement, reaching 65\% of it at $M_r\approx-20$. Among the galaxies brighter than $M_r=-19.5$ with spectroscopic redshifts in the target range, 44\% have $z_{\rm phot}$ outside this range, while only 2\% fail the quality cut. The completeness calibration is measured in COSMOS at $i>18$ mag, whereas these galaxies have a median magnitude of $i=17.1$, so the weights do not capture this incompleteness. The $z_{\rm best}$ measurement is much less affected, because 90\% of the galaxies at these magnitudes have spectroscopic redshifts.

At the faint end, the Merian luminosity function turns over in the shaded region. This turnover is not physical. It is driven by the $i<23$ mag cut applied when constructing the Merian DR1 photo-$z$ catalog, which was chosen to include the majority of the Merian target dwarf galaxies with $8<\log(M_*/M_\odot)<9$ at $0.06<z<0.1$ (Section~\ref{truth_table}). The Merian photometric catalog itself reaches fainter than $i\sim23$ mag, but photo-$z$'s are not derived for these fainter objects in DR1, and the completeness and purity corrections do not account for galaxies fainter than this limit. At $z\sim0.1$, the $i=23$ mag cut corresponds roughly to $M_r\sim-15.3$, depending on galaxy color and $K$-correction. We note that the parent photo-$z$ catalog is defined with an $i$-band magnitude cut, while the luminosity function is shown in the $r$ band to enable comparison with DESI BGS, since the DESI Legacy Imaging Surveys DR9 photometry used for DESI target selection does not include the $i$ band as a standard output \citep{Dey:2019}.

The comparison in Figure~\ref{fig:lf_rband} demonstrates that Merian occupies a complementary regime between deep pencil-beam photometric surveys and wide-area spectroscopic surveys. COSMOS2020 reaches very faint luminosities but covers a small volume, while DESI BGS provides spectroscopic redshifts over a wide area but becomes incomplete for low-luminosity galaxies beyond the very local Universe. Merian combines medium-band redshift information with a much larger volume than COSMOS2020, enabling statistical measurements of low-redshift dwarf galaxies over a wide luminosity range. The full Merian footprint covers $\sim$750 deg$^2$ \citep{Luo:2024}. Assuming the depth cut applied to the full Merian footprint retains the same fraction of the area as in DR1, the final luminosity-function sample will cover $\sim$550 deg$^2$, a comoving volume of $(148~{\rm Mpc})^3$ over the Merian target redshift range, compared with $(107.5~{\rm Mpc})^3$ for the DR1 area used here. The next Merian data release will therefore provide improved statistics for luminosity-function measurements. A more detailed analysis of the luminosity function and stellar mass function, including full selection function estimates and model fitting, will be presented in future work.

\section{Summary and Conclusions}\label{conclusions}

We present the first data release of the Merian photo-$z$ catalog. The catalog is based on the Merian DR1 photometric catalog and combines the two Merian medium bands, N708 and N540, with the five HSC broad bands, $grizy$. The primary goal of this work is to derive and validate photometric redshifts for low-redshift star-forming dwarf galaxies in the Merian target redshift range ($0.06<z<0.1$) where the medium-band filters capture $\rm H\alpha$ and $\rm [OIII]$ emission-line information.

Our main results are summarized as follows.

\begin{itemize}

    \item We construct a calibration sample in the COSMOS field using both high-precision COSMOS2020 30-band photo-$z$'s and a large compilation of spectroscopic redshifts. The spectroscopic data include public COSMOS redshift compilations, DESI-COSMOS redshifts, and Merian follow-up observations from Magellan/IMACS, Keck/DEIMOS, and the DESI-Merian ancillary program. After applying the same photometric quality cuts and the $i<23$ mag limit used for the photo-$z$ validation, the final calibration sample contains 40,013 objects, of which 22,875 have spectroscopic redshifts.

    \item We derive Merian photo-$z$'s using the template-fitting code \textsc{EAZY}. The input photometry is the Merian GAaP photometry measured with a 1.0 arcsec Gaussian aperture, which provides robust colors across the Merian medium bands and HSC broad bands. We use a template library consisting of the default FSPS-based \textsc{EAZY} templates, an additional dwarf-galaxy template optimized for the Merian low-redshift dwarf-galaxy sample, and an AGN template to help identify high-redshift quasar contaminants. We also apply iterative photometric corrections using the spectroscopic calibration sample.

    \item We characterize the Merian photo-$z$ performance using the photo-$z$ precision, outlier fraction, completeness, and purity of the selection in the Merian target redshift range. The performance is strongest for the primary dwarf-galaxy mass range, $8<\log(M_*/M_\odot)<9$. In this mass range, the full calibration sample gives $\sigma_{\Delta z/(1+z)}=0.011$, $C=78.8\%$, and $P=80.6\%$, while the spec-$z$ sample gives $\sigma_{\Delta z/(1+z)}=0.010$, $C=89.5\%$, and $P=85.0\%$. The photo-$z$ precision is also stable for galaxies brighter than $i\sim22$ mag without a cut on stellar mass, with typical values of $\sigma_{\Delta z/(1+z)}\sim0.01$-0.02. These results demonstrate that the Merian medium-band filter design provides robust redshift constraints for the low-redshift star-forming dwarf galaxies that are the primary targets of the survey.

    \item We characterize how Merian photo-$z$ performance depends on galaxy magnitude and emission-line strength. At fainter magnitudes, the medium-band flux excesses become more difficult to measure with high signal-to-noise, leading to lower completeness and purity. The photo-$z$ precision improves for galaxies with stronger $\rm H\alpha$ emission, as expected given that redshift constraints are driven by the medium-band detection of nebular emission lines. The full calibration sample and the spec-$z$ subsample provide complementary views of the performance. The full sample better represents the photometric population but includes uncertainties from COSMOS 30-band photo-$z$ reference redshifts, while the spec-$z$ sample has more secure reference redshifts but is affected by spectroscopic selection effects.
    
    \item We show that the full redshift PDF contains useful information beyond the photo-$z$ point estimate. The PDF width provides an object-by-object estimate of the photo-$z$ uncertainty, and objects with broad PDFs are more likely to have uncertain or catastrophic redshift solutions. We also define an integrated probability, $P_{\rm Merian}$, by integrating the redshift PDF over $0.06<z<0.1$. This provides a flexible probabilistic selection, in which lower thresholds produce more complete samples and higher thresholds produce cleaner samples. In the released catalog, we provide both the point estimates and the full redshift PDFs, enabling users to define selections appropriate for their science goals.

    \item We include existing spectroscopic redshifts for objects in the Merian DR1 photo-$z$ catalog when available. After cross-matching with public spectroscopic surveys and Merian follow-up observations, the catalog contains 515,220 unique objects with spectroscopic redshifts. These matches provide secure redshifts for many bright galaxies, but the spectroscopic fraction decreases rapidly toward fainter magnitudes, highlighting the need for medium-band photo-$z$'s to study faint low-redshift dwarf galaxies over wide areas.

    \item We identify two important failure modes for the Merian dwarf-galaxy selection. The first is contamination from high-redshift QSOs, whose strong emission lines and blue optical SEDs can mimic low-redshift star-forming galaxies in the seven-band Merian+HSC photometry. We provide a \texttt{DESI\_QSO\_TARGETS} flag to identify objects that satisfy the DESI QSO target-selection criteria. The second failure mode is contamination from shredded objects around bright nearby galaxies. We identify them with a random forest classifier based on catalog level deblending, magnitude, color, and group information. Shredded objects are removed and their flux is added back to their parent galaxy. The catalog provides the shred probability, the role of each object in its group, and corrected fluxes.

    \item We define a photo-$z$ quality cut based on the redshift PDF, which requires a risk parameter $R<0.2$ and a 68\% PDF width $z_{84}-z_{16}<0.2$. Over $18<i<23$, this cut raises the purity of the selection in the full calibration sample from 60.4\% to 69.6\%, while the completeness changes only from 61.2\% to 60.1\%. In Merian DR1, it removes 14.8\% of objects with $0.06<z_{\rm phot}<0.1$. Together with the depth, QSO, and shred cuts, it defines our fiducial sample of $\sim$54,000 galaxies at $0.06<z<0.1$ over 208.8 deg$^2$, $\sim$41,000 of which have $\log(M_*/M_\odot)<9$. A selection with $P_{\rm Merian}>0.26$, as used in earlier Merian studies, gives nearly the same sample.

    \item We measure the $r$-band luminosity function of galaxies selected from the Merian DR1 photo-$z$ catalog with $0.06<z<0.1$. The Merian luminosity function is broadly consistent with COSMOS2020 and DESI BGS measurements over the magnitude range where the samples overlap. The luminosity functions measured with photo-$z$'s alone and with spec-$z$'s where available agree to within 11\% at $M_r>-19.1$. The comparison demonstrates that Merian occupies a complementary regime between deep pencil-beam photometric surveys and wide-area spectroscopic surveys. 

\end{itemize}

The Merian DR1 photo-$z$ catalog provides a large and well characterized sample of low-redshift star-forming dwarf galaxies selected from medium-band imaging. This sample will enable statistical studies of dwarf galaxies in the nearby Universe, including measurements of halo masses through weak lensing, the galaxy luminosity and stellar mass functions, the low-mass star-forming main sequence, and the roles of environment and feedback in shaping dwarf galaxy evolution. 

\section*{Data Availability}

The Merian DR1 photo-$z$ catalog presented in this paper, including the photometric redshifts, the quality and shred flags, and the matched spectroscopic redshifts, will be released together with the other Merian data products through the Merian Survey website, \url{https://meriansurvey.github.io}.

\section*{Acknowledgments}

This material is based upon work supported by the National Science Foundation under Grant Nos. 2106839 and 2510898. SD acknowledges funding and support from the European Research Council (ERC) under the European Union’s Horizon 2020 and Horizon Europe research and innovation programme (grant agreement number 101165294: HiddenUniverse), the Azrieli Foundation, and the Israel Science Foundation (ISF) under grant number 0603224992.

This project used data obtained with the Dark Energy Camera (DECam), which was constructed by the Dark Energy Survey (DES) collaboration. Funding for the DES Projects has been provided by the US Department of Energy, the US National Science Foundation, the Ministry of Science and Education of Spain, the Science and Technology Facilities Council of the United Kingdom, the Higher Education Funding Council for England, the National Center for Supercomputing Applications at the University of Illinois at Urbana-Champaign, the Kavli Institute for Cosmological Physics at the University of Chicago, Center for Cosmology and Astro-Particle Physics at the Ohio State University, the Mitchell Institute for Fundamental Physics and Astronomy at Texas A\&M University, Financiadora de Estudos e Projetos, Funda\c{c}\~ao Carlos Chagas Filho de Amparo \`a Pesquisa do Estado do Rio de Janeiro, Conselho Nacional de Desenvolvimento Cient\'ifico e Tecnol\'ogico and the Minist\'erio da Ci\^encia, Tecnologia e Inova\c{c}\~ao, the Deutsche Forschungsgemeinschaft and the Collaborating Institutions in the Dark Energy Survey.

The Collaborating Institutions are Argonne National Laboratory, the University of California at Santa Cruz, the University of Cambridge, Centro de Investigaciones En\'ergeticas, Medioambientales y Tecnol\'ogicas--Madrid, the University of Chicago, University College London, the DES-Brazil Consortium, the University of Edinburgh, the Eidgen\"ossische Technische Hochschule (ETH) Z\"urich, Fermi National Accelerator Laboratory, the University of Illinois at Urbana-Champaign, the Institut de Ci\`encies de l'Espai (IEEC/CSIC), the Institut de F\'isica d'Altes Energies, Lawrence Berkeley National Laboratory, the Ludwig-Maximilians Universit\"at M\"unchen and the associated Excellence Cluster Universe, the University of Michigan, NSF's NOIRLab, the University of Nottingham, the Ohio State University, the OzDES Membership Consortium, the University of Pennsylvania, the University of Portsmouth, SLAC National Accelerator Laboratory, Stanford University, the University of Sussex, and Texas A\&M University.

Based on observations at Cerro Tololo Inter-American Observatory, NSF's NOIRLab (NOIRLab Prop. ID 2020B-0288; PI: A. Leauthaud), which is managed by the Association of Universities for Research in Astronomy (AURA) under a cooperative agreement with the National Science Foundation.

This paper includes data gathered with the 6.5 meter Magellan Telescopes located at Las Campanas Observatory, Chile.

Some of the data presented herein were obtained at Keck Observatory, which is a private 501(c)3 non-profit organization operated as a scientific partnership among the California Institute of Technology, the University of California, and the National Aeronautics and Space Administration. The Observatory was made possible by the generous financial support of the W. M. Keck Foundation. The authors wish to recognize and acknowledge the very significant cultural role and reverence that the summit of Maunakea has always had within the Native Hawaiian community. We are most fortunate to have the opportunity to conduct observations from this mountain.

This research used data obtained with the Dark Energy Spectroscopic Instrument (DESI). DESI construction and operations is managed by the Lawrence Berkeley National Laboratory. This material is based upon work supported by the U.S. Department of Energy, Office of Science, Office of High-Energy Physics, under Contract No. DE-AC02-05CH11231, and by the National Energy Research Scientific Computing Center, a DOE Office of Science User Facility under the same contract. Additional support for DESI was provided by the U.S. National Science Foundation (NSF), Division of Astronomical Sciences under Contract No. AST-0950945 to the NSF's National Optical-Infrared Astronomy Research Laboratory; the Science and Technology Facilities Council of the United Kingdom; the Gordon and Betty Moore Foundation; the Heising-Simons Foundation; the French Alternative Energies and Atomic Energy Commission (CEA); the National Council of Humanities, Science and Technology of Mexico (CONAHCYT); the Ministry of Science and Innovation of Spain (MICINN), and by the DESI Member Institutions: \url{https://www.desi.lbl.gov/collaborating-institutions}. The DESI collaboration is honored to be permitted to conduct scientific research on I'oligam Du'ag (Kitt Peak), a mountain with particular significance to the Tohono O'odham Nation. Any opinions, findings, and conclusions or recommendations expressed in this material are those of the author(s) and do not necessarily reflect the views of the U.S. National Science Foundation, the U.S. Department of Energy, or any of the listed funding agencies.

The DESI Legacy Imaging Surveys consist of three individual and complementary projects: the Dark Energy Camera Legacy Survey (DECaLS), the Beijing-Arizona Sky Survey (BASS), and the Mayall z-band Legacy Survey (MzLS). DECaLS, BASS and MzLS together include data obtained, respectively, at the Blanco telescope, Cerro Tololo Inter-American Observatory, NSF’s NOIRLab; the Bok telescope, Steward Observatory, University of Arizona; and the Mayall telescope, Kitt Peak National Observatory, NOIRLab. NOIRLab is operated by the Association of Universities for Research in Astronomy (AURA) under a cooperative agreement with the National Science Foundation. Pipeline processing and analyses of the data were supported by NOIRLab and the Lawrence Berkeley National Laboratory (LBNL). Legacy Surveys also uses data products from the Near-Earth Object Wide-field Infrared Survey Explorer (NEOWISE), a project of the Jet Propulsion Laboratory/California Institute of Technology, funded by the National Aeronautics and Space Administration. Legacy Surveys was supported by: the Director, Office of Science, Office of High Energy Physics of the U.S. Department of Energy; the National Energy Research Scientific Computing Center, a DOE Office of Science User Facility; the U.S. National Science Foundation, Division of Astronomical Sciences; the National Astronomical Observatories of China, the Chinese Academy of Sciences and the Chinese National Natural Science Foundation. LBNL is managed by the Regents of the University of California under contract to the U.S. Department of Energy. The complete acknowledgments can be found at \url{https://www.legacysurvey.org/acknowledgment/}.

We acknowledge use of the lux supercomputer at UC Santa Cruz, funded by NSF MRI grant AST 1828315. The authors are pleased to acknowledge that the work reported on in this paper was substantially performed using the Princeton Research Computing resources at Princeton University which is a consortium of groups led by the Princeton Institute for Computational Science and Engineering (PICSciE) and Office of Information Technology's Research Computing.

This research uses services or data provided by the Astro Data Lab at NSF’s National Optical-Infrared Astronomy
Research Laboratory. NOIRLab is operated by the Association of Universities for Research in Astronomy (AURA), Inc. under a cooperative agreement with the National Science Foundation.

This research makes use of software developed for the Vera C. Rubin Observatory. We thank the Vera C. Rubin Observatory for making their code available as free software at \url{http://dm.lsstcorp.org}.

The Hyper Suprime-Cam (HSC) collaboration includes the astronomical communities of Japan and Taiwan, and Princeton University. The HSC instrumentation and software were developed by National Astronomical Observatory of Japan (NAOJ), Kavli Institute for the Physics and Mathematics of the Universe (Kavli IPMU), University of Tokyo, High Energy Accelerator Research Organization (KEK), Academia Sinica Institute for Astronomy and Astrophysics in Taiwan (ASIAA), and Princeton University. Funding was contributed by the FIRST program from Japanese Cabinet Office, Ministry of Education, Culture, Sports, Science and Technology (MEXT), Japan Society for the Promotion of Science (JSPS), Japan Science and Technology Agency (JST), Toray Science Foundation, NAOJ, Kavli IPMU, KEK, ASIAA, and Princeton University.

This paper is based on data collected at the Subaru Telescope and retrieved from the HSC data archive system, which is operated by the Subaru Telescope and Astronomy Data Center (ADC) at NAOJ. Data analysis was in part carried out with the cooperation of Center for Computational Astrophysics (CfCA), NAOJ. We are honored and grateful for the opportunity of observing the Universe from Maunakea, which has the cultural, historical and natural significance in Hawaii.

This research made use of:
  \href{http://www.scipy.org/}{\texttt{SciPy}},
      an open source scientific tool for Python (\citealt{SciPy});
  \href{http://www.numpy.org/}{\texttt{NumPy}},
      a fundamental package for scientific computing with Python (\citealt{NumPy});
  \href{http://matplotlib.org/}{\texttt{Matplotlib}},
      a 2-D plotting library for Python (\citealt{Matplotlib});
  \href{http://www.astropy.org/}{\texttt{Astropy}}, a community-developed
      core Python package for astronomy (\citealt{astropy:2013, astropy:2018, astropy:2022});
  \href{https://www.star.bris.ac.uk/~mbt/topcat/}{\texttt{TOPCAT}},
      a user-friendly graphical program for viewing, analysis and editing of tables (\citealt{topcat}).

\facilities{Blanco (DECam), Subaru (HSC), Mayall (DESI), Magellan:Baade (IMACS), Keck:II (DEIMOS)}
      
\appendix

\begin{figure*}
\begin{center}
\includegraphics[width=2\columnwidth]{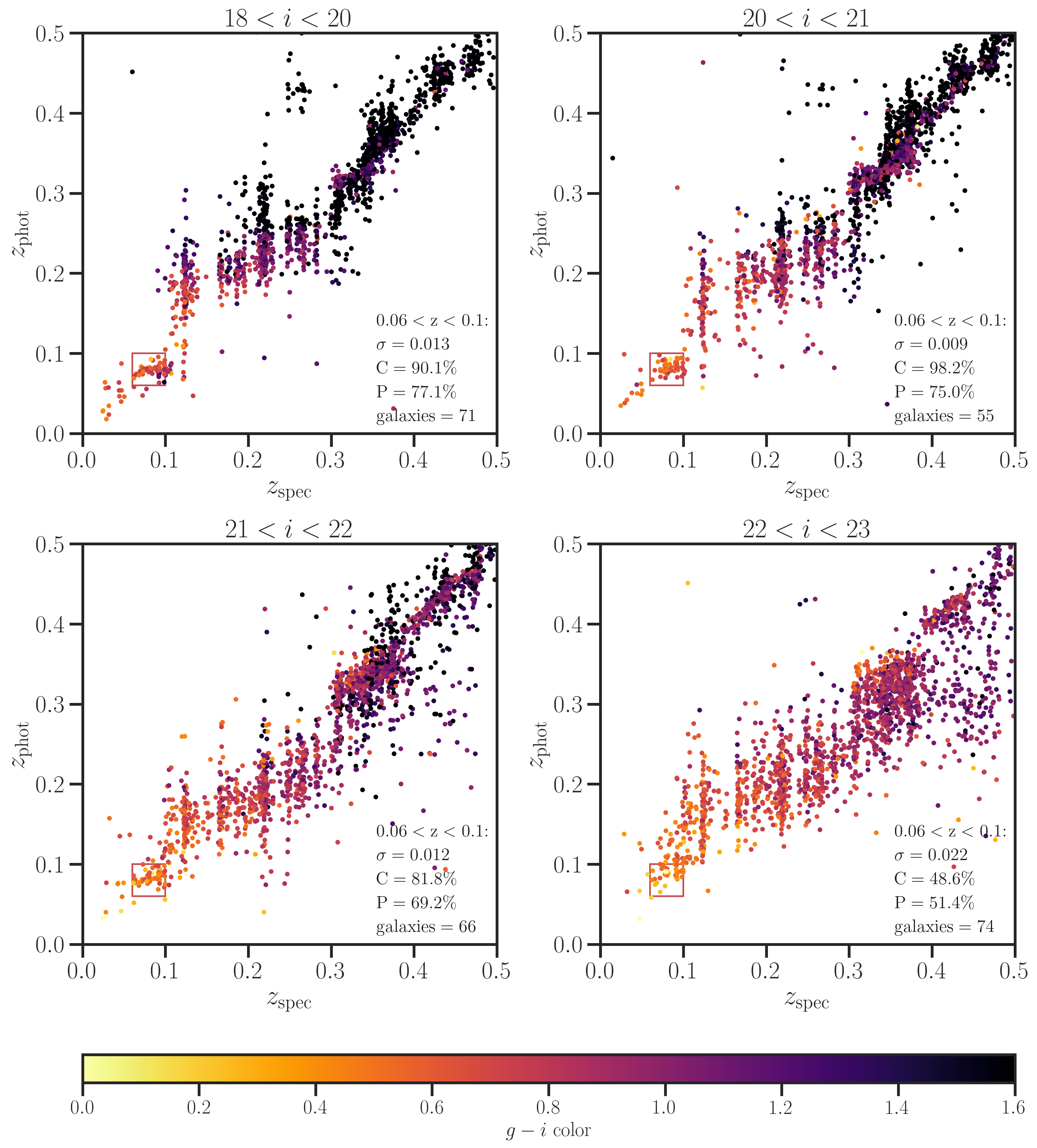}
\caption{Same as Figure~\ref{fig:photoz_imag_all}, but using only galaxies with spectroscopic reference redshifts.}
\label{fig:photoz_imag_specz}
\end{center}
\end{figure*}

\section{Photo-\texorpdfstring{$z$}{z} Performance for the Spec-\texorpdfstring{$z$}{z} Sample}\label{app:specz_perf}

\begin{figure*}
\begin{center}
\includegraphics[width=2\columnwidth]{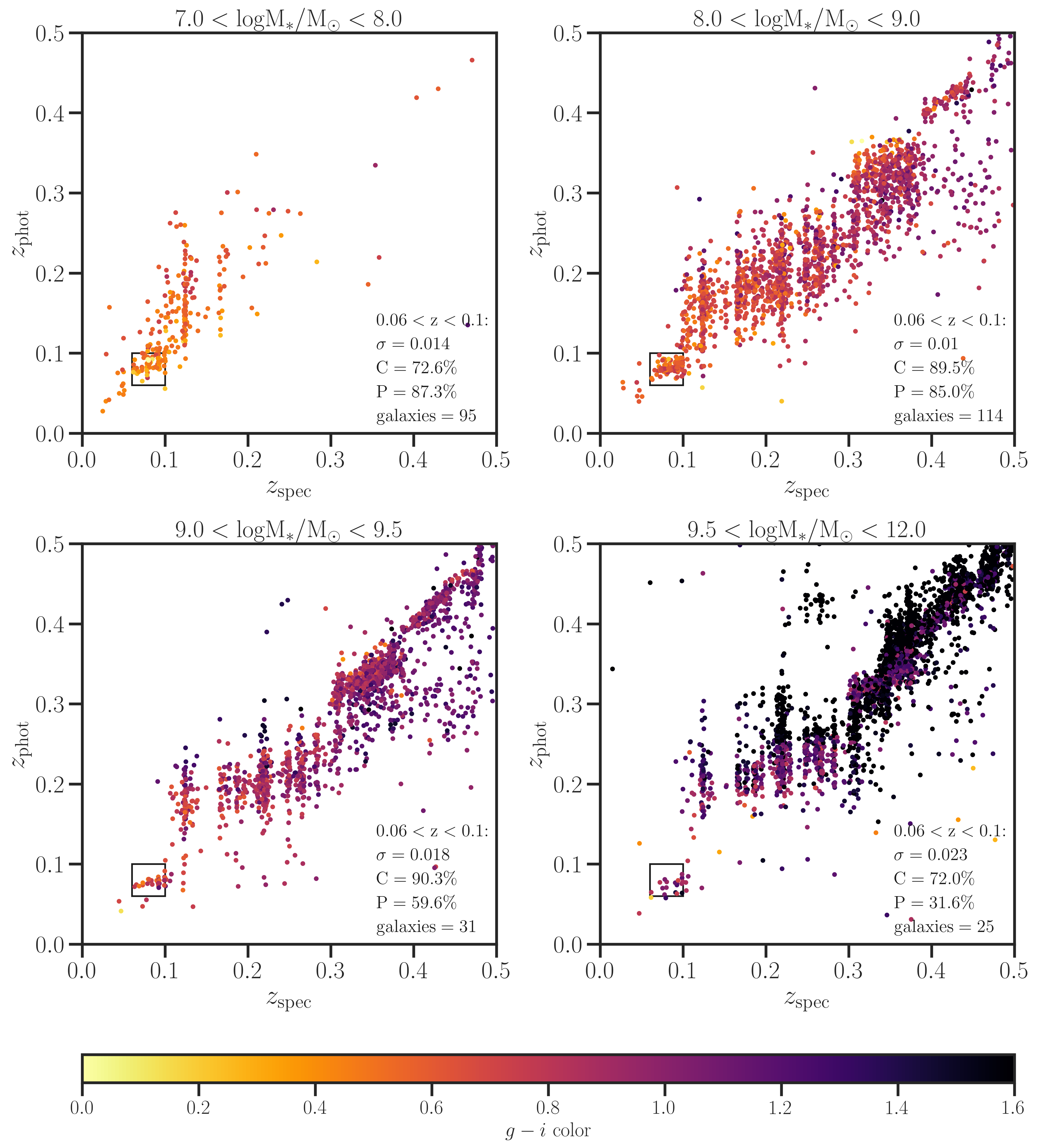}
\caption{Same as Figure~\ref{fig:photoz_mass_all}, but using only galaxies with spectroscopic reference redshifts.}
\label{fig:photoz_mass_specz}
\end{center}
\end{figure*}

Figures~\ref{fig:photoz_imag_specz} and \ref{fig:photoz_mass_specz} show the Merian photo-$z$ performance for the spec-$z$ sample as functions of $i$-band magnitude and stellar mass, respectively. They complement Figures~\ref{fig:photoz_imag_all} and \ref{fig:photoz_mass_all}, which show the full calibration sample, and the results are discussed in Section~\ref{sec:performance}.

\section{Spectroscopic Redshifts in the Catalog}
\label{sec:dr1_specz}

In addition to the \textsc{EAZY} photo-$z$ outputs, we include existing spectroscopic redshifts for objects in the Merian DR1 photo-$z$ catalog when available. We cross-match the Merian DR1 catalog with a compilation of publicly available spectroscopic redshift catalogs over the Merian footprint, including DESI DR1, SDSS DR18, PRIMUS, VIPERS, GAMA DR4, WiggleZ, $z$COSMOS, 3D-HST, VVDS, DEIMOS10K, C3R2, UDSz, LEGA-C, DEEP2/DEEP3, FMOS-COSMOS, 6dFGRS, VANDELS, and 2dFGRS \citep{DESI:2026,Almeida:2023,Coil:2011,Scodeggio:2018,Driver:2022,Drinkwater:2010,Lilly:2007,Brammer:2012,LeFevre:2013,Hasinger:2018,Masters:2019,McLure:2013,vanderWel:2016,Newman:2013,Cooper:2012,Kashino:2019,Jones:2009,McLure:2018,Colless:2001}. We also include spectroscopic redshifts obtained by the Merian team from Magellan/IMACS, Keck/DEIMOS, and DESI follow-up observations. After resolving duplicate matches across catalogs, the Merian DR1 photo-$z$ catalog contains 515,220 unique objects with spectroscopic redshifts. The number of unique spectroscopic redshifts contributed by each source is summarized in Table~\ref{DR1_specz}.

\begin{table}
\caption{Unique spectroscopic redshifts matched to the Merian DR1 photo-$z$ catalog. Sources are ranked by the priority order used to choose the adopted spec-$z$ when duplicate measurements are available.}
\label{DR1_specz}
\begin{tabular}{p{5cm}r}
\hline
Source & Spec-$z$'s \\
\hline
DESI DR1 & 433,770 \\
SDSS DR18 & 21,535 \\
PRIMUS & 19,008 \\
VIPERS & 15,130 \\
GAMA DR4 & 9,129 \\
WiggleZ & 5,362 \\
$z$COSMOS & 4,238 \\
3D-HST & 2,074 \\
VVDS & 1,351 \\
DEIMOS10K & 882 \\
C3R2 DR2 & 685 \\
UDSz & 436 \\
Merian-Magellan & 355 \\
Merian-DESI & 348 \\
LEGA-C DR2 & 293 \\
DEEP2 \& DEEP3 & 227 \\
FMOS-COSMOS & 222 \\
Merian-DEIMOS & 147 \\
6dFGRS & 17 \\
VANDELS DR1 & 9 \\
2dFGRS & 2 \\
\hline
Total & 515,220 \\
\hline
\end{tabular}
\end{table}

\begin{figure}
\includegraphics[width=\columnwidth]{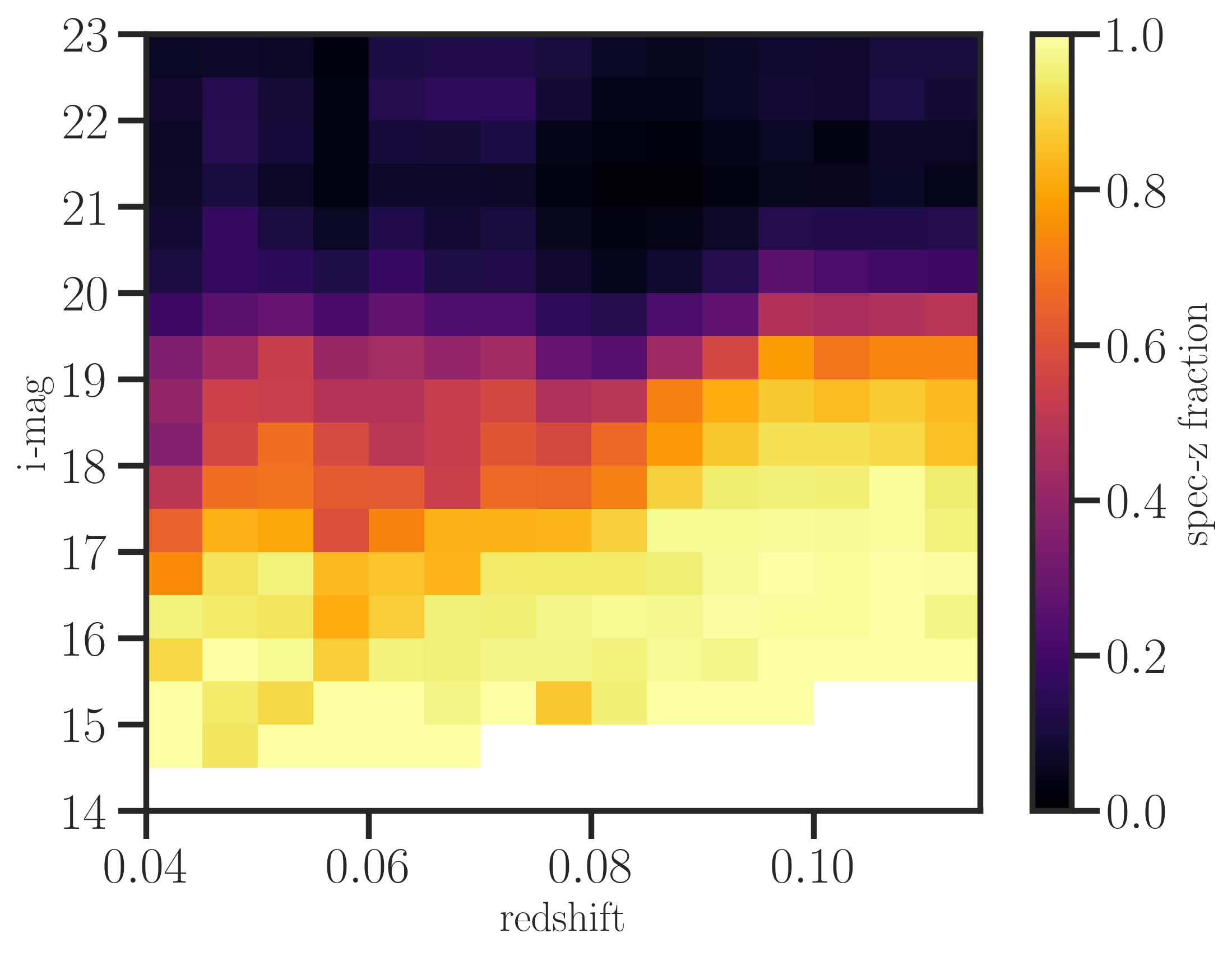}
\caption{Fraction of objects in the Merian DR1 photo-$z$ catalog with a spectroscopic redshift as a function of redshift and $i$-band magnitude. The spectroscopic fraction is high for bright galaxies, but decreases rapidly toward fainter magnitudes. This highlights the incompleteness of existing spectroscopic samples for faint dwarf galaxies and motivates the use of Merian medium-band photo-$z$'s for statistical studies of low-redshift dwarf populations.}
\label{fig:dr1_specz_fraction}
\end{figure}

Figure~\ref{fig:dr1_specz_fraction} shows where the existing spectroscopic redshifts lie in redshift-magnitude space. The spectroscopic coverage is nearly complete for bright galaxies, but decreases rapidly toward fainter magnitudes. At $i\gtrsim20$ mag, only a small fraction of objects have spectroscopic redshifts over most of the redshift range. This trend is expected because most wide-area spectroscopic surveys such as DESI and SDSS are limited by target selection, and faint low-redshift dwarf galaxies are particularly difficult to observe spectroscopically. Dwarf galaxies are also far more numerous than massive galaxies, making complete spectroscopic coverage even harder to achieve.

The matched spectroscopic redshifts are included in the Merian DR1 photo-$z$ catalog as \texttt{z\_spec} when available. We also provide a best available redshift, \texttt{z\_best}, for each object. If a reliable spectroscopic redshift is available, \texttt{z\_best} is set to \texttt{z\_spec}. Otherwise, it is set to the Merian photo-$z$ point estimate, \texttt{z500}, defined as the median of the \textsc{EAZY} redshift PDF. This column provides a convenient single redshift estimate for each object, while the original photo-$z$ estimate and full redshift PDF remain available for analyses requiring homogeneous photo-$z$ selection or probabilistic redshift information.

\section{Identification and Correction of Shredded Objects}\label{app:shreds}

This appendix describes the identification of shredded objects summarized in Section~\ref{sec:failures}, the correction of their photometry, and the effect of the correction on the luminosity function.

\subsection{Candidate Groups}\label{app:shreds_groups}

We first select candidate low-redshift galaxies from the Merian DR1 photo-$z$ catalog. A candidate has $0.05<z_{\rm phot}<0.12$ or $0.05<z_{\rm best}<0.12$ (Appendix~\ref{sec:dr1_specz}), is not flagged by the DESI QSO target-selection criteria, and has finite 1.0 arcsec GAaP fluxes in the $g$, $r$, $i$, and $z$ bands. This range is intentionally broader than the Merian target redshift range. Shredded objects have less reliable photo-$z$'s than whole galaxies, because their photometry includes light from the parent galaxy, so shreds of galaxies near the target range can scatter just outside $0.06<z_{\rm phot}<0.1$. The broader range also allows the classifier to be applied to objects selected with $P_{\rm Merian}$, which can have $z_{\rm phot}$ slightly outside the target range. The $z_{\rm best}$ criterion adds objects whose spectroscopic redshifts place them in this range when their photo-$z$'s do not. This selection gives 128,129 candidates, 13,110 of which enter through the $z_{\rm best}$ criterion.

Around each candidate, we search for neighboring sources in a deeper sample of the Merian DR1 photometric catalog, which contains the objects with $i<24.5$ mag that pass the science-use flag (\texttt{SciUse = 1}). We link two candidates, or a candidate and a neighbor, when they are separated by less than 10 arcsec and their 1.0 arcsec GAaP $g-i$ and $r-z$ colors both differ by less than 1 mag. Neighbors are not linked to each other. We then combine these pairwise links into connected components, so that each group represents a local set of photometric detections that are close on the sky and have broadly similar colors. This procedure yields 118,600 groups with 354,688 members in total, of which 226,559 are neighbors. Of these groups, 97,059 have two or more members, with a median of three members and a maximum of 26.

For each group, we take the member that is brightest in the 1.0 arcsec GAaP $i$-band photometry as the brightest member of the group. We use the GAaP photometry for this purpose because it is more reliable than the cModel photometry for shredded objects. We then compute group-level and relative quantities, including the group size, the mean blendedness of the group members, and the distance and magnitude difference of each member relative to the brightest member. These quantities are designed to capture the typical morphology of shredded systems, in which multiple nearby detections are associated with a single bright galaxy or with substructure inside its extended light profile.

\subsection{Training Sample}\label{app:shreds_vi}

The training sample consists of 15,361 objects in 5,199 candidate groups. We visually inspected the members of each group with two or more members and labeled each object as a shred, not a shred, or uncertain. The 1,012 objects that form single-member groups are labeled as not shreds without inspection. We exclude the 137 objects that are labeled as uncertain or are not assigned to either class. The final training sample contains 15,224 objects, of which 1,622 are shreds and 13,602 are not shreds.

\subsection{Random Forest Classifier}\label{app:shreds_rf}

To identify likely shredded objects, we train a random forest classifier \citep{Breiman:2001} implemented in scikit-learn \citep{Pedregosa:2011}. The classifier uses eight features that capture both the deblending properties of each object and its relation to the other members of its group. The features are the group size, the HSC $i$-band blendedness of the object, the mean HSC $i$-band blendedness of the group members, the distance to the brightest member, the 1.0 arcsec GAaP $i$-band magnitude, the $i$-band magnitude difference relative to the brightest member, the 1.0 arcsec GAaP $g-i$ color, and a local surface-brightness gradient. The group size counts all members of the group, including the neighbors, and the magnitude difference is computed from the 1.0 arcsec GAaP $i$-band magnitudes of the object and of the brightest member. The blendedness, $b=1-F_{\rm child}/F_{\rm parent}$, compares the Gaussian-weighted flux of the deblended object, $F_{\rm child}$, with the flux measured with the same weight on the original image, $F_{\rm parent}$ \citep{Bosch:2018}. It is zero for isolated objects and approaches unity for a faint object close to a much brighter one. We use the absolute blendedness, which is computed from the absolute pixel values with a correction for the resulting noise bias. We define the gradient as $-2.5\log_{10}(F_{\rm ap}/F_{\rm cModel})$, where $F_{\rm ap}$ is the HSC $i$-band flux within the 1.0 arcsec aperture and $F_{\rm cModel}$ is the Merian $i$-band cModel flux. The blendedness and aperture fluxes come from the HSC-SSP S20A catalog. For objects without an S20A counterpart, these features are replaced by their median values in the training sample. The forest consists of 500 trees, each grown on a bootstrap sample with class weights that balance shreds and non-shreds. Each split considers a random subset of two features, and each leaf contains at least five objects. The final classifier is trained on the full training sample.

\begin{figure}
\includegraphics[width=\columnwidth]{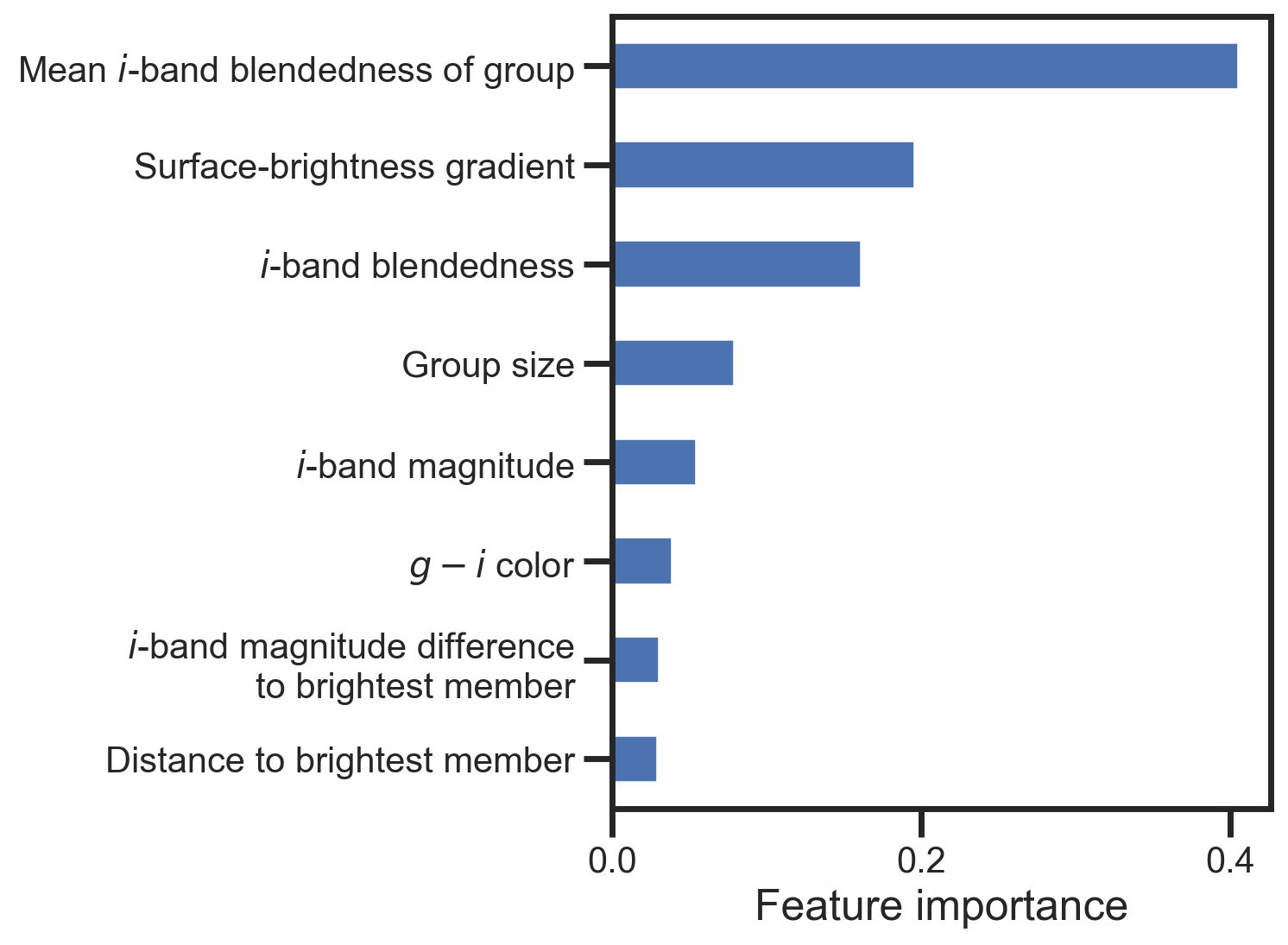}
\caption{Feature importance of the random forest classifier used to identify shredded objects. The most important features are the mean $i$-band blendedness of the group members, the local surface brightness gradient, and the $i$-band blendedness of the object.}
\label{shredding_RF_importance}
\end{figure}

Figure~\ref{shredding_RF_importance} shows the feature importance of the final classifier. The importance of each feature is its mean decrease in impurity, which is the total reduction in the Gini impurity from all tree splits on that feature, averaged over the trees in the forest and normalized so that the importances of all features sum to one \citep{Breiman:2001}. The most important feature is the mean $i$-band blendedness of the group members (0.41), followed by the local surface-brightness gradient (0.20) and the $i$-band blendedness of the object (0.16). This indicates that the classifier primarily identifies shredded objects through deblending-related information and local galaxy structure, rather than through simple photometric properties such as magnitude or color.

We estimate the performance of the classifier with five-fold cross-validation. The labeled objects are divided into five subsets with similar fractions of shreds, and all members of a group are placed in the same subset, so that no group contributes to both the training and the evaluation of a model. Each subset is classified by a model trained on the other four. The catalog reports these out-of-fold probabilities for the objects in the training sample (\texttt{rf\_prob\_out\_of\_fold = True}), and the final classifier provides the probabilities of all other objects.

\begin{figure*}
\includegraphics[width=\textwidth]{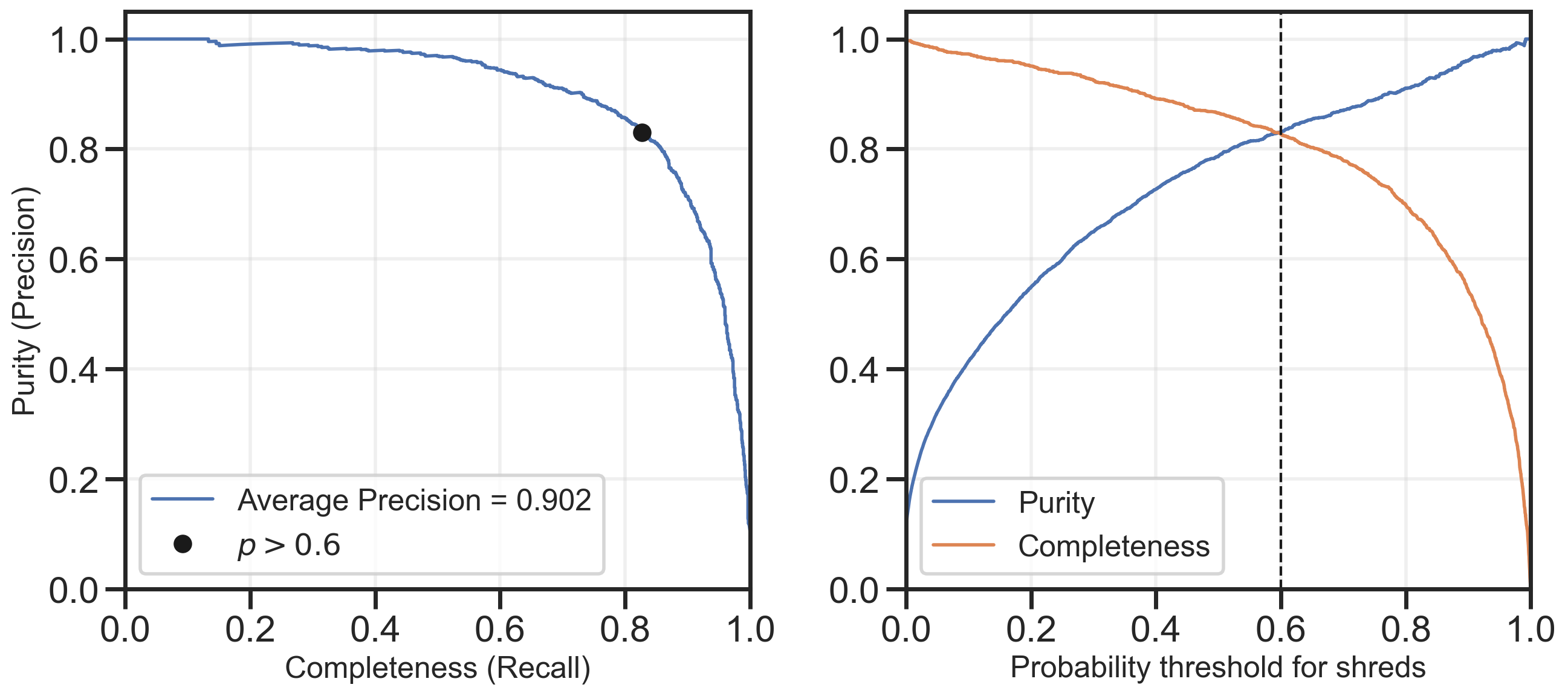}
\caption{Performance of the shredded-object classifier evaluated based on five-fold cross-validation. The left panel shows the precision-recall curve. For this binary classification problem, the purity corresponds to the precision of the shredded-object classification, while the completeness corresponds to the recall. The classifier reaches an average precision of 90.2\%, and the black point marks the adopted probability threshold of 0.6. The right panel shows the purity and completeness as a function of the probability threshold. Increasing the threshold produces a cleaner sample of shredded objects but misses a larger fraction of visually identified shreds. The dashed line marks the adopted threshold of 0.6.}
\label{shredding_RF_perf}
\end{figure*}

For this binary classification problem, we define the completeness as the fraction of visually identified shreds recovered by the classifier, and the purity as the fraction of objects classified as shreds that are visually identified as shreds. Figure~\ref{shredding_RF_perf} shows the cross-validated performance. The average precision, which is the area under the precision-recall curve, is 90.2\%, with a scatter of 1.7 percentage points among the five subsets. As expected, the probability threshold controls the trade-off between completeness and purity. A lower threshold removes more shredded objects but may also flag genuine galaxies, while a higher threshold gives a cleaner shredded-object sample but leaves more residual contamination in the dwarf-galaxy selection. We adopt a threshold of 0.6, where the purity and completeness curves cross. At this threshold, the purity is 83.0\% and the completeness is 82.7\%, so the number of flagged objects in the training sample (1,616) matches the number of visually identified shreds (1,622). This balance between false positives and false negatives is desirable for statistical corrections such as the luminosity function. The harmonic mean of purity and completeness varies only between 0.824 and 0.830 for thresholds between 0.5 and 0.65, so the classification performance is insensitive to the exact choice.

\begin{table*}
\centering
\caption{Catalog columns related to the shred classification and correction. Objects outside the candidate groups have corrected quantities equal to the original ones and no shred probability, type, or group.}
\label{table:shred_columns}
\begin{tabular}{p{6cm}p{10.5cm}}
\hline
Column & Description \\
\hline
\texttt{rf\_prob\_shreds} & Shred probability, out-of-fold for the objects in the training sample \\
\texttt{rf\_prob\_out\_of\_fold} & True if \texttt{rf\_prob\_shreds} is an out-of-fold probability \\
\texttt{shreds\_type} & 0 unaffected, 1 fragment, 2 parent, 3 brightest member with a shred probability above 0.6 in a group without fragments \\
\texttt{shred\_group\_id} & Identifier of the candidate group \\
\texttt{shred\_seed} & True if the object is a candidate (Appendix~\ref{app:shreds_groups}) \\
\texttt{\{g,r,i\}\_cModelFlux\_Merian\_corr} & Corrected cModel flux, which includes the fragment flux for parents and is NaN for fragments \\
\texttt{\{g,r,i\}\_cModelFlux\_Merian\_added} & cModel flux of the fragments added to a parent \\
\texttt{n\_shred\_members\_added} & Number of fragments whose flux is added to a parent \\
\texttt{abs\_\{g,i\}mag\_\{z500,zbest\}\_corr} & Corrected absolute magnitudes at $z_{\rm phot}$ and $z_{\rm best}$ \\
\hline
\end{tabular}
\end{table*}

\begin{figure*}
\begin{center}
\includegraphics[width=2\columnwidth]{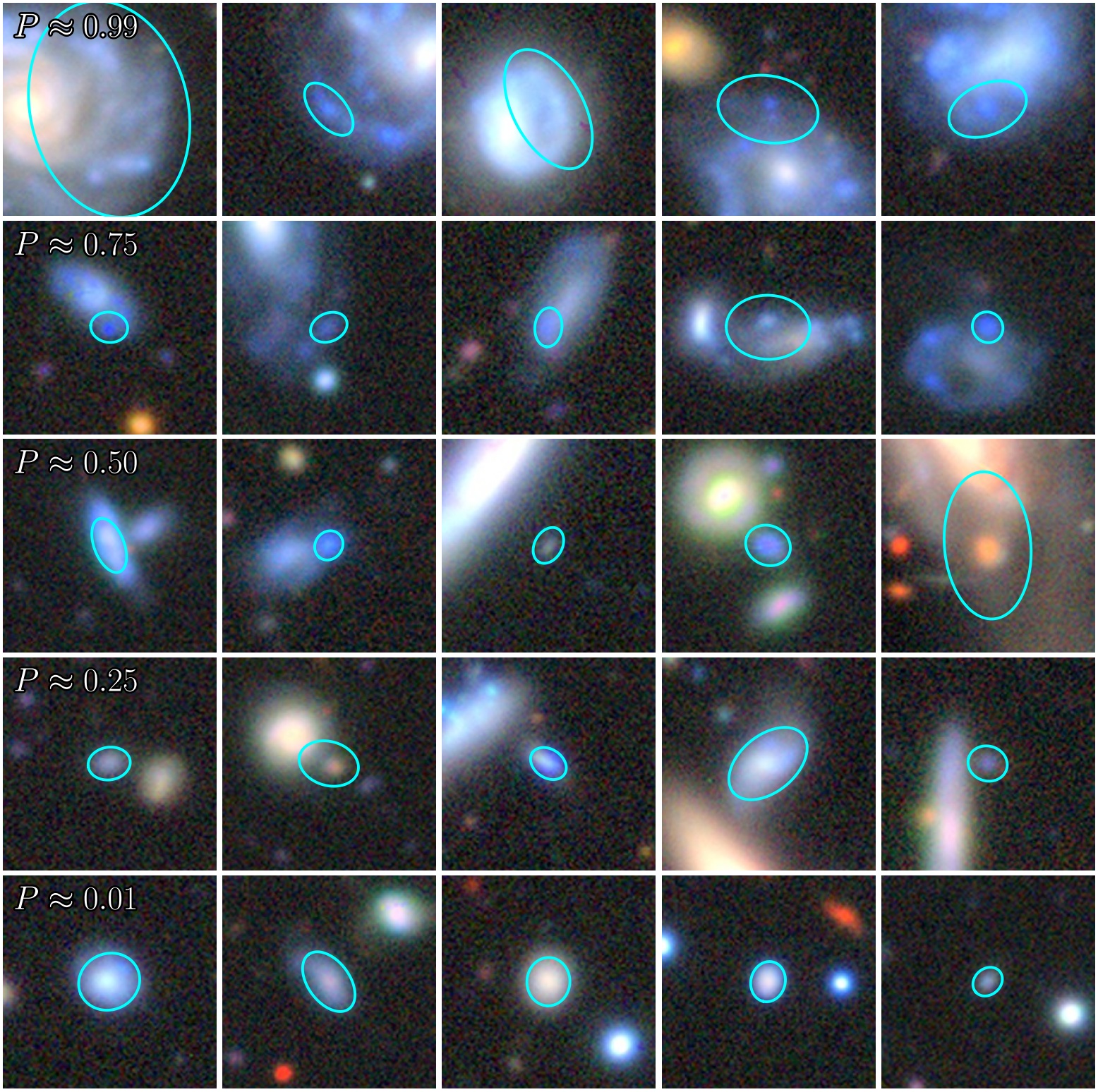}
\caption{Gallery of objects with different random forest shredded object probabilities. Each row shows five objects with similar predicted probability, from high probability shredded objects at the top to low probability objects at the bottom. The label in each row gives the approximate probability. The cyan ellipse marks the object at the center of each image and shows its shape measured by the pipeline on its deblended image. Objects with high predicted probabilities are typically located within or near bright extended galaxies, while objects with low probabilities are more likely to be isolated sources. The images are HSC-SSP PDR3 color images \citep{Aihara:2022}, 15 arcsec on a side.}
\label{shredding_prob_gallery}
\end{center}
\end{figure*}

Figure~\ref{shredding_prob_gallery} shows a gallery of objects as a function of the random forest shredded object probability. Objects with high probabilities are frequently associated with bright extended galaxies or visible substructure, while objects with low probabilities are generally more isolated and less likely to be deblending artifacts.

\subsection{Shred Correction and Catalog Columns}\label{app:shreds_fix}

We apply the shred correction to each group separately. In a group in which at least one member other than the brightest member has a shred probability above 0.6, we take the brightest member to be the parent and the other members above this threshold to be its fragments. The fragments can be candidates or neighbors, and the parent is corrected regardless of its own shred probability. We add the $g$, $r$, and $i$ cModel fluxes of the fragments to those of the parent, using the same fragments in all three bands, and set the corrected fluxes of the fragments to NaN. The 86 fragments without finite cModel fluxes in all three bands are removed without adding their flux to the parent. A brightest member with a shred probability above 0.6 in a group without fragments is kept unchanged. We also correct the absolute magnitudes of the parents as $M_{\rm corr}=M-2.5\log_{10}(F_{\rm corr}/F)$, where $F$ and $F_{\rm corr}$ are the original and corrected cModel fluxes. The GAaP photometry and the photo-$z$'s are not affected by the correction.

Of the 193,960 objects in the Merian DR1 photo-$z$ catalog that are members of candidate groups, 12,642 are fragments and 10,461 are parents. Another 1,769 are brightest members with shred probabilities above 0.6 in groups without fragments, and the remaining 169,088 are unaffected. The correction increases the $r$-band flux of the parents by a median factor of 1.14, with 16th and 84th percentiles of 1.02 and 1.71. Because 82\% of the parents have shred probabilities above 0.6 themselves, a cut on the shred probability would remove most of the parent galaxies together with their fragments. Table~\ref{table:shred_columns} lists the catalog columns related to the shred classification and correction. Selections that require a finite corrected flux remove the fragments automatically.

\subsection{Effect on the Luminosity Function}\label{app:shreds_lf}

\begin{figure}
\includegraphics[width=\columnwidth]{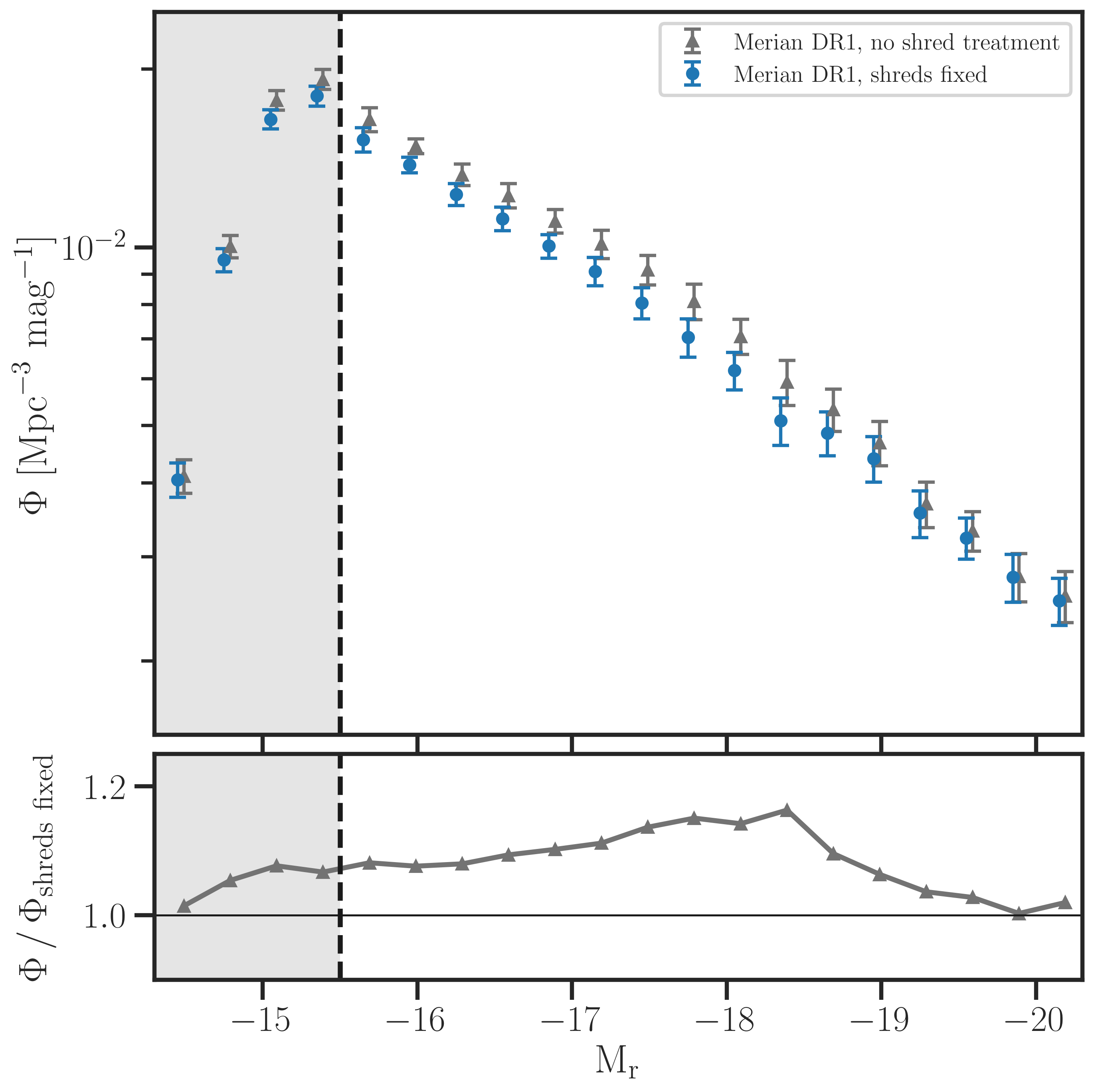}
\caption{Effect of the shred correction on the Merian DR1 $r$-band luminosity function. Gray triangles show the luminosity function without any shred treatment, and blue circles show it after the fragments are removed and their flux is added back to their parents, which is the measurement in Section~\ref{sec:LF}. The lower panel shows the ratio of the two. The gray shaded region marks the regime affected by the $i<23$ mag limit of the DR1 photo-$z$ catalog.}
\label{fig:lf_shreds}
\end{figure}

Figure~\ref{fig:lf_shreds} shows how the shred correction changes the $r$-band luminosity function of Section~\ref{sec:LF}. We compare the luminosity function measured with the shred correction, in which the fragments are removed and their flux is added back to the parents, with the one measured without any shred treatment. Both use the same selection and completeness and purity weights as Section~\ref{sec:LF}, with the weights evaluated at the corrected and the original $i$-band magnitudes, respectively. Without the shred treatment, the fragments make up 7.1\% of the weighted galaxy counts, and the luminosity function is 8-16\% higher between $M_r=-15.5$ and $-18.8$. Almost all of this excess comes from the fragments themselves, which are counted as separate low-luminosity galaxies. Adding the fragment flux back to the parents changes the luminosity function by less than 3\% at $M_r>-20$. At brighter magnitudes, outside the range shown, the uncorrected luminosity function is instead lower by 14-24\% at $-22.1<M_r<-21.2$, because the parents lack the flux of their fragments.

\section{Luminosity-Function Weights}\label{app:lf_weights}

In the $z_{\rm best}$ measurement, galaxies with spectroscopic redshifts are counted with unit weight, and only the galaxies without spectra are weighted by $P/C$. This would over-correct if the spectroscopic redshifts preferentially identified interlopers, which would leave the remaining photometric selection purer than the COSMOS calibration. We test this in each magnitude bin by computing the purity that the galaxies without spectra must have for the total purity of the photometric selection in the DR1 area to equal the COSMOS value, $P_{\rm rem}=(P\,N_{\rm sel}-N_{\rm spec,in})/(N_{\rm sel}-N_{\rm spec})$. Here $N_{\rm sel}$ is the number of galaxies selected by the photometric criteria, $N_{\rm spec}$ is the number of these with spectroscopic redshifts, and $N_{\rm spec,in}$ is the number whose spectroscopic redshifts lie in the target range. At $i>21.4$, where the weights matter most, only 4-8\% of the selected galaxies have spectroscopic redshifts, and $P_{\rm rem}$ differs from the COSMOS purity by at most 0.02. The purity weight therefore applies to the galaxies without spectra, and it does not over-correct the faint end of the luminosity function.

We restrict the luminosity function to the 208.8 deg$^2$ area where the N708 and N540 effective exposure times reach at least half of their nominal values, 1200 s and 1800 s. Outside this area, which contains 22\% of the DR1 photo-$z$ catalog, the median N708 and N540 flux uncertainties of galaxies with $22<i<23$ are 1.4 and 1.5 times larger than inside. Using spectroscopic redshifts as the truth, both the completeness and the purity of the photometric selection are lower outside the area by 0.06-0.09 at $20<i<23$. The COSMOS field lies inside the area, and its N708 and N540 flux uncertainties at $22<i<23$ differ from those of the rest of the area by less than 20\%, so the COSMOS calibration represents the photometric depth of the luminosity-function sample.

\begin{figure*}
\centering
\includegraphics[width=\textwidth]{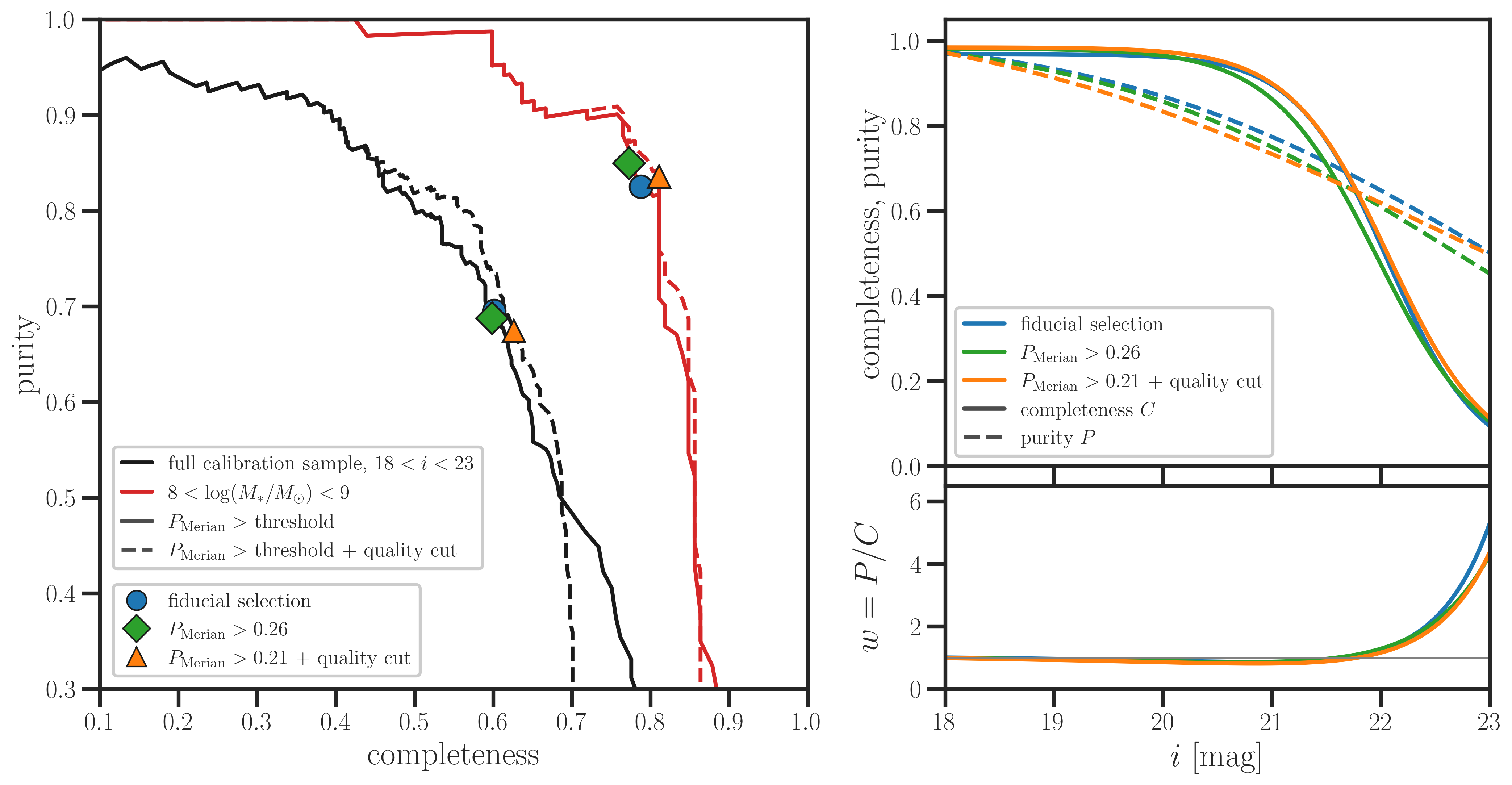}
\caption{Left: purity against completeness of selections by $P_{\rm Merian}$ in the full calibration sample at $18<i<23$ (black) and for galaxies with $8<\log(M_*/M_\odot)<9$ at all magnitudes (red), as in Table~\ref{table:performance}. Solid curves vary the threshold on $P_{\rm Merian}$ alone, and dashed curves add the quality cut, a risk parameter $R<0.2$ and a 68\% PDF width $z_{84}-z_{16}<0.2$. The markers show the fiducial selection, $0.06<z_{\rm phot}<0.1$ with the quality cut (blue circles), $P_{\rm Merian}>0.26$ (green diamonds), and $P_{\rm Merian}>0.21$ with the quality cut (orange triangles). Right: completeness (solid) and purity (dashed) of the same three selections as functions of $i$-band magnitude, from the calibration of Section~\ref{sec:lf_weights}, and the resulting weights, $w=P/C$ (lower panel).}
\label{fig:pmerian_cp}
\end{figure*}

\section{Selection by Integrated Probability}\label{app:pmerian}

Here we compare three selections of galaxies in the Merian target redshift range. They are built from two quantities defined in the main text. The integrated probability, $P_{\rm Merian}$, is the integral of the redshift PDF over $0.06<z<0.1$ (Section~\ref{sec:pmerian}). The photo-$z$ quality cut requires a risk parameter $R<0.2$ and a 68\% PDF width $z_{84}-z_{16}<0.2$ (Section~\ref{sec:qcut}), where $R$ is the expected loss of the redshift at the peak of the PDF \citep{Tanaka:2018} and is small when most of the probability lies close to the peak. The fiducial selection of Section~\ref{sec:fiducial} is $0.06<z_{\rm phot}<0.1$ with the quality cut. Earlier Merian studies \citep{Pan:2026, MandacaruGuerra:2026} selected galaxies with $P_{\rm Merian}>0.26$ instead. We also include a third selection that combines $P_{\rm Merian}>0.21$ with the quality cut.

The left panel of Figure~\ref{fig:pmerian_cp} shows the purity against the completeness of thresholds on $P_{\rm Merian}$, with and without the quality cut. The three selections lie on the same curve. In the full calibration sample at $18<i<23$, $P_{\rm Merian}>0.26$ gives $C=59.8\%$ and $P=68.8\%$, close to $C=60.1\%$ and $P=69.6\%$ for the fiducial selection, and $P_{\rm Merian}>0.21$ with the quality cut gives $C=62.6\%$ and $P=67.5\%$. For $8<\log(M_*/M_\odot)<9$, the completeness is 77.3\%, 78.8\%, and 81.1\% and the purity is 85.0\%, 82.5\%, and 83.6\% for $P_{\rm Merian}>0.26$, the fiducial selection, and $P_{\rm Merian}>0.21$ with the quality cut, respectively.

The right panels of Figure~\ref{fig:pmerian_cp} show the completeness and purity of each selection as functions of $i$-band magnitude, measured as in Section~\ref{sec:lf_weights}, and the resulting weights. The completeness and purity of the three selections differ by less than 0.06 at all magnitudes. Their weights agree to within 11\% at $i<22.5$. At the $i=23$ limit, the weight of the fiducial selection is about 20\% larger than those of the other two.

\begin{figure*}
\centering
\includegraphics[width=\textwidth]{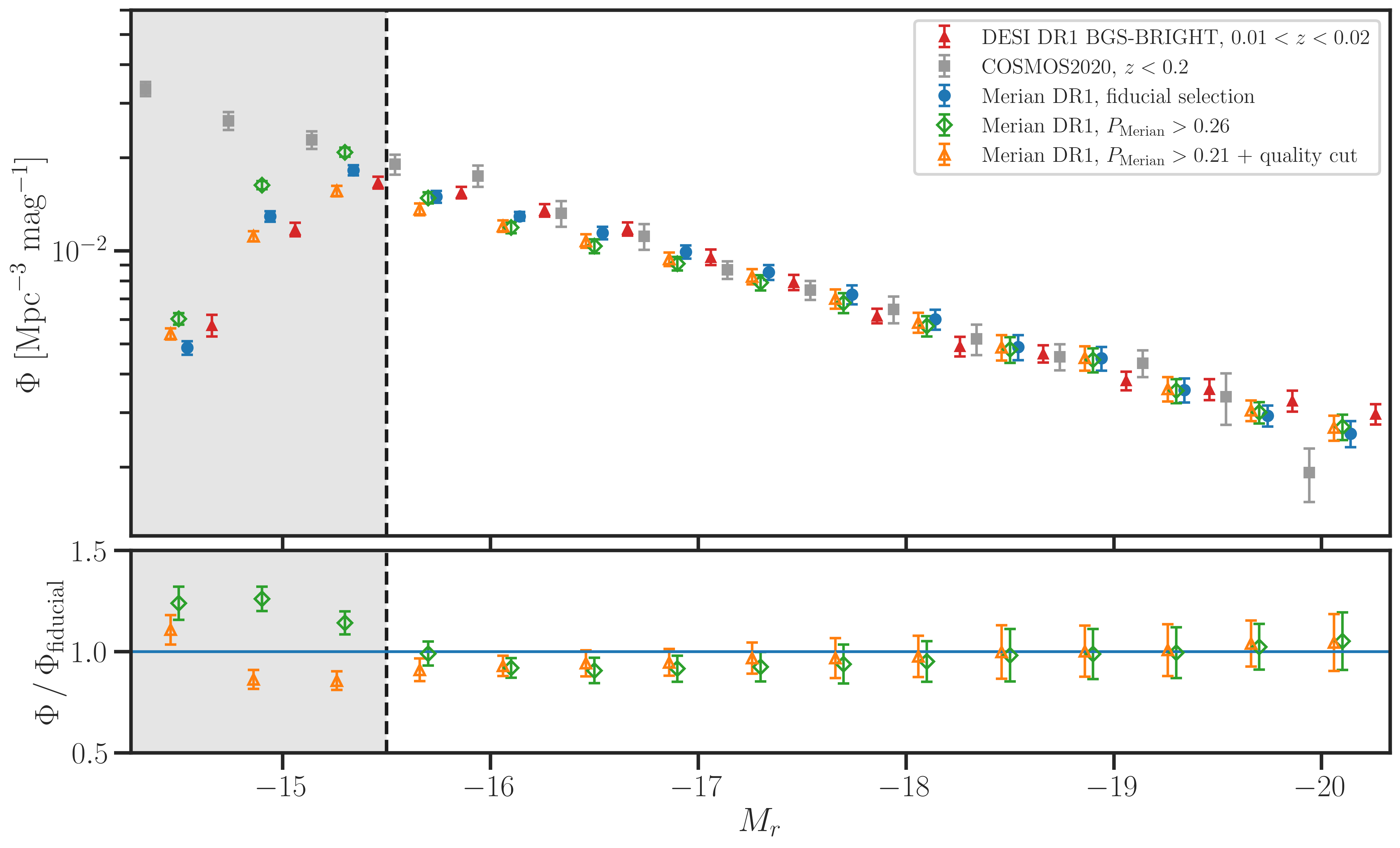}
\caption{The $r$-band luminosity function of Merian DR1 at $0.06<z<0.1$ measured with the fiducial selection (blue circles, the $z_{\rm best}$ measurement of Figure~\ref{fig:lf_rband}), $P_{\rm Merian}>0.26$ (green diamonds), and $P_{\rm Merian}>0.21$ with the quality cut (orange triangles), each with its own weights, compared with DESI DR1 BGS-BRIGHT and COSMOS2020 as in Figure~\ref{fig:lf_rband}. The lower panel shows the ratio to the fiducial selection. The shaded region is the same as in Figure~\ref{fig:lf_rband}.}
\label{fig:pmerian_lf}
\end{figure*}

Figure~\ref{fig:pmerian_lf} shows the luminosity function of Section~\ref{sec:lf_measure} for each selection, each with its own weights. In all three, galaxies with spectroscopic redshifts are selected by $0.06<z_{\rm spec}<0.1$, and the selections differ only for galaxies without them. Some of the galaxies that pass a threshold on $P_{\rm Merian}$ have $z_{\rm phot}$ outside the target range. They make up 11\% of the galaxies without spectroscopic redshifts selected with $P_{\rm Merian}>0.26$, and we place them at the nearest edge of the range to compute their luminosities. At $M_r<-15.5$, both alternative selections agree with the fiducial luminosity function to within 10\%. In the three faintest bins, inside the shaded region where the $i<23$ mag limit makes the sample incomplete, $P_{\rm Merian}>0.26$ gives a 14-26\% higher number density.

In Merian DR1, 79\% of the galaxies without spectroscopic redshifts in the fiducial sample also pass $P_{\rm Merian}>0.26$. The galaxies selected by only one of the two are fainter than those selected by both, with about three quarters at $i>21$ against about half, and most have $z_{\rm phot}$ in the upper half of the target range or outside it. Samples selected with $P_{\rm Merian}>0.26$ therefore contain nearly the same galaxies as the fiducial sample, with nearly the same completeness and purity.

\clearpage  

\bibliography{merian_photoz}{}
\bibliographystyle{aasjournalv7}

\end{document}